\documentclass[11pt]{article}
\pdfoutput=1

\usepackage{jheppub}

\usepackage{amsmath,amssymb,epsfig,amsfonts}
\usepackage{graphicx}
\usepackage{epsf}
\usepackage{makeidx}
\usepackage{multirow}
\usepackage[all]{xy}
\usepackage{xr-hyper}   % must be loaded before hyperref
\usepackage{hyperref}
\usepackage{verbatim} %for comments
\usepackage{rotating}
\usepackage[dvipsnames]{xcolor}
\usepackage{bm}
\usepackage{cleveref}
\usepackage{slashed}
\usepackage[normalem]{ulem}

\usepackage{latexsym,amsmath,amsfonts,amssymb}
\usepackage{mathrsfs}
\usepackage{bbm}
\usepackage{paralist}
\usepackage{bbold}

\usepackage{silence} 
\usepackage{youngtab}
\usepackage{amscd,xspace,mathtools,amsthm}
\usepackage[utf8]{inputenc}
\usepackage{tabu}
\usepackage{wasysym}
\usepackage{stmaryrd}
\usepackage[shortlabels]{enumitem}
\usepackage{array}
\usepackage{tensor}
\usepackage{caption}
\usepackage{subcaption}   % note: replaces the obsolete `subfigure'
\usepackage{booktabs, cellspace, hhline}
\usepackage{longtable}
\usepackage{lscape}
\usepackage{comment}
\usepackage{placeins}
\usepackage{lipsum}
\usepackage{svg}
\usepackage[textsize=tiny]{todonotes}
\usepackage{lineno}
\usepackage{tikz}
\usepackage{tikz-cd}
\usepackage{diagbox}
\usetikzlibrary{positioning}
\usetikzlibrary{calc}
\usetikzlibrary{decorations.pathreplacing,calligraphy}

\usepackage{xstring}
\usetikzlibrary{decorations.pathmorphing}
\usetikzlibrary{decorations.markings}
\usetikzlibrary{arrows}
\usetikzlibrary{shapes}
\usetikzlibrary{matrix}
\usetikzlibrary{positioning}
\usetikzlibrary{fit,backgrounds}
\usetikzlibrary{arrows.meta,shapes.geometric}
\newcommand{\quarkrow}[3]{%
\begin{scope}[scale=0.7]
  \fill[blue!20, smooth] (0,1) to[out=30,in=150] (2,1) to[out=-30,in=30] (2,-1)
    to[out=210,in=-30] (0,-1) to[out=150,in=-150] (0,1);
  \fill[white] (0.5,0) .. controls (0.8,-0.25) and (1.2,-0.25) .. (1.5,0)
                       .. controls (1.2, 0.20) and (0.8, 0.20) .. (0.5,0);
  \draw[thick,smooth] (0,1) to[out=30,in=150] (2,1) to[out=-30,in=30] (2,-1)
    to[out=210,in=-30] (0,-1) to[out=150,in=-150] (0,1);
  \draw[thick,smooth] (0.4,0.1) .. controls (0.8,-0.25) and (1.2,-0.25) .. (1.6,0.1);
  \draw[thick,smooth] (0.5,0)   .. controls (0.8, 0.20) and (1.2, 0.20) .. (1.5,0);
  \ifnum#1=1 % A-cycle, as in 0formA_fig
    \draw[thick,red] (1.0,-0.162) arc(270:90:0.3 and -0.565);
    \draw[thick,red,dashed] (1.0,-0.162) arc(270:450:0.3 and -0.565);
  \fi
  \ifnum#1=2 % B-cycle, as in 0formB_fig
    \draw[thick,red] (0.1,0) arc(180:-180:0.9 and 0.6);
  \fi
  \ifnum#1=3 % AB: once around the hole (front, solid) and once through the tube (back, dashed)
    \draw[thick,red] (0.48,0.02) to[out=35,in=180] (1.2,0.6) to[out=0,in=90] (1.95,-0.1)
      to[out=-90,in=-25,looseness=1.1] (0.02,-0.98);
    \draw[thick,red,dashed] (0.02,-0.98) to[out=145,in=215] (0.48,0.02);
  \fi
\end{scope}
\node at (0.7,-1.25) {$T^2$};
\node at (2.25,0) {$\times$};
\begin{scope}[shift={(3.9,0)}, scale=0.7]
  \draw[thick] (0,0) circle (1.25);
  \draw[thin,gray] (-1.25,0) arc(180:360:1.25 and 0.35);
  \draw[thin,gray,dashed] (1.25,0) arc(0:180:1.25 and 0.35);
  \draw[thick,red] (-0.45,0.62) circle (0.34);
  \fill[blue] (-0.45,0.62) circle (2.5pt);
  \node[red,anchor=west] at (-0.1,0.66) {\scriptsize #2};
\end{scope}
\node at (3.9,-1.25) {$S^2$};
}
\usepackage[english]{babel}
\usepackage[autostyle]{csquotes}

\tikzset{->-/.style={decoration={
  markings,
  mark=at position #1 with {\arrow{>}}},postaction={decorate}}}
\tikzstyle{ligne}=[draw, thick]
\tikzset{doublearrow/.style={ draw=black!75, color=black!75, thick, double distance=3pt, }}

\numberwithin{equation}{section}  % make eq labels (sec.num)
\numberwithin{table}{section}
\graphicspath{ {figs/} }

\theoremstyle{definition}

\newcommand{\be}{\begin{equation}}
\newcommand{\ee}{\end{equation}}
\newcommand{\bes}{\begin{equation*}}
\newcommand{\ees}{\end{equation*}}
\newcommand{\ba}{\begin{aligned}}
\newcommand{\ea}{\end{aligned}}

\DeclarePairedDelimiter{\ket}{\lvert}{\rangle}%
\DeclarePairedDelimiterX\braket[2]{\langle}{\rangle}{#1\delimsize\vert\mathopen{}#2}%

\def\half{{\frac{1}{2}}}

\def\unit{{1\kern-.65ex {\rm l}}}
\def\1{{1\kern-.65ex {\rm l}}}

\def\CA{{\cal A}}

\def\CC{{\cal C}}

\def\CF{{\cal F}}

\def\CH{{\cal H}}
\def\CI{{\cal I}}

\def\CL{{\cal L}}
\def\CM{{\cal M}}
\def\CN{{\cal N}}
\def\CO{{\cal O}}
\def\CP{{\cal P}}
\def\CQ{{\cal Q}}
\def\CR{{\cal R}}
\def\CS{{\cal S}}

\def\CU{{\cal U}}
\def\CV{{\cal V}}
\def\CW{{\cal W}}
\def\CX{{\cal X}}

\newcommand{\BP}{\mathbb{P}}

\newcount\hour \newcount\minute
\hour=\time \divide \hour by 60
\minute=\time
\def\now{%
\ifnum \hour<13
  \ifnum \hour=0 \advance \hour by 12 \number\hour:\else \number\hour:\fi%
     \ifnum \minute<10 0\fi%
     \number\minute%
\ A.M.%
\else \advance \hour by -12 \number\hour:%
  \ifnum \minute<10 0\fi%
  \number\minute%
  \ P.M.%
\fi%
}

\makeatother

\newcommand{\bea}{\begin{equation} \begin{aligned}}
 \newcommand{\eea}{\end{aligned} \end{equation}}
\newcommand{\bit}{\begin{itemize}}
\newcommand{\eit}{\end{itemize}}

\newcommand{\Z}{\mathbb{Z}}
\newcommand{\C}{\mathbb{C}}
\newcommand{\R}{\mathbb{R}}

\renewcommand{\t}{\widetilde }

\newcommand{\m}{\mathfrak{m}}
\newcommand{\n}{\mathfrak{n}}

\newcommand{\fm}{\mathfrak{m}}

\renewcommand{\b}{\overline }

\newcommand{\Hilb}{\mathscr{H}}

\newcommand{\ov}{\over}

\newcommand{\pos}{\text{pos}}

\newcommand{\h}{\hat}

\newcommand{\Tr}{\text{Tr}}

\newcommand{\kron}[2]{\delta_{#1 \text{ mod }#2,0}}

\newcommand{\Srf}{{\mathscr{S}}}
\newcommand{\tflux}{\mathfrak{t}}
\newcommand{\sflux}{\mathfrak{s}}

\newcommand{\Nfus}{\mathscr{N}}           % 3-pt functions / structure constants \Nfus_{IJK}

\begin{document}

% format
\baselineskip=18pt  % a la harvmac
\numberwithin{equation}{section}  % make eq labels (sec.num)
\allowdisplaybreaks  % allow page breaks in displayed eqs

%%%%%%%%%%%%%%%%%%%%%%%%%%%%%%%%%%%%%%%%%%%
%%%        TITLE BEGINS HERE
%%%%%%%%%%%%%%%%%%%%%%%%%%%%%%%%%%%%%%%%%%%

%% ========== title (note version) begins here ==========
%
%\vspace*{-1cm}
%\begin{center}
% {\Large\bf Title of the Document}
%\end{center}
%\vspace*{-.5cm}
%
%% ========== title (note version) ends here ==========

%% ========== title (paper version, a la harvmac) begins here ==========

\thispagestyle{empty}

\vspace*{0.0cm}
\begin{center}
{{\Huge  
Elliptic Bethe vacua and $S$-duality 
}
}

 \vspace*{0.7cm}
 Peng Cheng,$^{a}$ Cyril Closset,$^{b}$ Raquel Izquierdo Garc\'ia,$^{c,d}$ Adam Keyes$^{b}$ \\

 \vspace*{0.5cm}
{\it $^a$ Mainz Institute for Theoretical Physics, Johannes Gutenberg-Universit\"at,\\ Staudinger Weg 7, 55128 Mainz, Germany}\\
\smallskip
{\it $^b$ School of Mathematics, University of Birmingham, \\
Watson Building, Edgbaston, Birmingham B15 2TT, UK}\\
\smallskip
{\it $^c$ Perimeter Institute for Theoretical Physics, \\
Waterloo, Ontario, N2L 2Y5, Canada}\\
\smallskip
{\it $^d$ Department of Physics and Astronomy, University of Waterloo, \\
Waterloo, Ontario, N2L 3G1, Canada}\\

\vspace*{0.1cm}
{\tt pcheng@uni-mainz.de, c.closset@bham.ac.uk, \\
rizquierdogarcia@perimeterinstitute.ca, axk1352@student.bham.ac.uk}

\end{center}
\vspace*{0.4cm}

\noindent
We revisit the elliptic Bethe equations of 4d $\mathcal{N}=4$ super-Yang--Mills theory with gauge group $SU(2)$ and provide new tests of $S$-duality on observables that are independent of the gauge coupling. These elliptic equations determine the Bethe vacua of the 4d $A$-model, which describes the $T^2$ compactification of the theory with flavour holonomies $\nu$ and governs a large class of supersymmetric partition functions, including the superconformal index. We determine all $10=6+4$ Bethe vacua, clarifying previous results, and we show how the vacua are organised by the higher-form symmetries of the $A$-model that descend from the electric one-form symmetry $\mathbb{Z}_2^{(1)}$. Using elementary algebraic geometry to make the Bethe equations linear in Weierstrass coordinates, we then compute in closed form the partition functions $Z_{\mathcal{M}_{g,p}\times S^1}(\nu)$, for $\mathcal{M}_{g,p}$ a principal circle bundle over a genus-$g$ Riemann surface, and study their global structure as sections of line bundles over the flavour parameter space. We also construct the $A$-model of the $SO(3)_\pm$ theories, both by gauging $\mathbb{Z}_2^{(1)}$ and intrinsically as a sum over 't~Hooft flux sectors on $T^2$. Our main result is an isomorphism between the $SU(2)$ and $SO(3)_+$ $A$-models, under which the $6$ flavour-independent $SU(2)$ vacua are mapped to the $SO(3)_+$ vacua with trivial 't~Hooft flux, and the $4$ remaining ones to the vacua with non-trivial 't~Hooft flux. We then prove $S$-duality at the level of the $A$-model observables just mentioned.

\newpage
%%%%%%%%%%%%%%%%%%%%%%%%%%%%%%%%%%%%%%%%%%%
%%%           TITLE ENDS HERE
%%%%%%%%%%%%%%%%%%%%%%%%%%%%%%%%%%%%%%%%%%%

\tableofcontents
%\printindex

%%%%%%%%%%%%%%%%%%%%%%%%%%%%%%%%%%%%%%%%%%%
%%%        MAIN TEXT BEGINS HERE
%%%%%%%%%%%%%%%%%%%%%%%%%%%%%%%%%%%%%%%%%%%

\section{Introduction} 
The $S$-duality of four-dimensional $\CN=4$ super-Yang--Mills (SYM) theory~\cite{Montonen:1977sn,Goddard:1976qe,Witten:1978mh,Osborn:1979tq,Sen:1994yi,Vafa:1994tf,Kapustin:2006pk} 
famously extends the electric-magnetic duality of the free Maxwell theory to an interacting non-abelian gauge theory with maximal supersymmetry. It is a strong-weak duality that exchanges both the coupling constant and the gauge group. For a gauge group $G=SU(2)$, it is the statement that the SYM theory at strong coupling is exactly dual to the SYM theory with gauge group $G^\vee= SO(3)_+$~\cite{Vafa:1994tf,Aharony:2013hda} at weak coupling, and vice versa:
\be\label{Sdual intro}
SU(2) \text{ $\CN=4$ SYM at } \tau_{\rm SYM} \qquad \longleftrightarrow \qquad SO(3)_+ \text{ $\CN=4$ SYM at } \tau^\vee_{\rm SYM}= -{1\ov \tau_{\rm SYM}}~. 
\ee
Supersymmetric partition functions on four-manifolds $\CM_4$ of non-trivial topology depend on the global form of the gauge group non-trivially, and therefore can be used for precision tests of the duality~\eqref{Sdual intro}. The most famous such test is the computation of partition functions with the Vafa--Witten twist~\cite{Vafa:1994tf}, which depend explicitly on the Yang--Mills coupling $\tau_{\rm SYM}$ and therefore can directly check the weak/strong-coupling duality claim. Further tests are obtained from supersymmetric indices such as the lens space indices, which are partition functions on $\CM_4= L(p,1)\times S^1$~\cite{Benini:2011nc,Alday:2013rs,Razamat:2013jxa,Razamat:2013opa} --- those are independent of the gauge coupling but can still depend on the global form of the gauge group, whenever $H^2(\CM_4, \Z_2)$ is non-trivial. In this work, we carry out new precision tests of $S$-duality of this latter type, by matching the full structure of the {\it 4d $A$-model}~\cite{Closset:2017bse} on both sides of the duality~\eqref{Sdual intro}. This includes exact computations of topologically twisted indices for $\CM_4=\Sigma_g\times T^2$~\cite{Closset:2013sxa,Benini:2015noa,Honda:2015yha,Benini:2016hjo,Hong:2018viz}, lens-space indices for $\CM_4=L(p,1)\times S^1$, and more generally partition functions on four-manifolds that are $T^2$ fibrations over a Riemann surface~\cite{Closset:2013vra,Nishioka:2014zpa,Closset:2017bse}:
\be\label{M4 intro}
\CM_4= \CM_{g,p} \times S^1 \longrightarrow \Sigma_g~.
\ee
The simplest such observable is the $T^4$ partition function, which is a flavoured Witten index~\cite{Witten:1982df,Witten:2000nv}. We check explicitly that
\be\label{ZT4 eq 10 intro}
Z_{T^4}[SU(2) \text{ $\CN=4$ SYM}] =
Z_{T^4}[SO(3)_{\pm} \text{ $\CN=4$ SYM}]=10~.
\ee
Here the $SO(3)_-$ theory is related to $SO(3)_+$ by $\theta\rightarrow \theta+2\pi$~\cite{Aharony:2013hda}, and all the observables in this paper are independent of the $\theta$-angle, so that the two $SO(3)$ theories give identical results --- albeit in a non-trivial manner, as we will explain.  
In the 4d $A$-model formalism, the $T^3$ index~\eqref{ZT4 eq 10 intro} is the number of Bethe vacua, corresponding to solutions of elliptic Bethe equations, also known as Bethe ansatz equations~\cite{Nekrasov:2009uh,Nekrasov:2009ui,Nekrasov:2014xaa,Closset:2017bse,Benini:2018mlo}, which have been mainly studied in the context of the superconformal index~\cite{Romelsberger:2005eg,Kinney:2005ej}, {\it i.e.}~when computing partition functions on $\CM_4=S^3\times S^1$~\cite{Benini:2018mlo,Benini:2018ywd,ArabiArdehali:2019orz,Benini:2020gjh,GonzalezLezcano:2020yeb,Lezcano:2021qbj,Benini:2021ano,Aharony:2021zkr,Mamroud:2022msu,Aharony:2024ntg,Cabo-Bizet:2024kfe}.

The number of Bethe vacua~\eqref{ZT4 eq 10 intro} agrees with the expectation from the Witten index of the $\CN=1^\ast$ deformation of 4d $\CN=4$ SYM with $G=SU(2)$~\cite{Witten:1982df,Vafa:1994tf,Dorey:1999sj,Kac:1999gw,Witten:2000nv,Bourget:2015lua}. 
Previous literature focussed on the 3 Hong--Liu solutions~\cite{Hong:2018viz}, also called standard solutions, which were shown by Benini and Rizi~\cite{Benini:2021ano} to be the full set of solutions of a `reduced Bethe equation' allowing one to reconstruct the full superconformal index~\cite{Closset:2017bse,Benini:2018mlo,Benini:2018ywd}. For $SU(2)$, all non-standard solutions, which depend on the flavour parameters, were also found~\cite{ArabiArdehali:2019orz} and shown not to contribute to the superconformal index~\cite{Lezcano:2021qbj}. 
In this paper, we take a fresh look at the elliptic Bethe equation of $SU(2)$ $\CN=4$ SYM. We show that the solutions are naturally organised into $6+4$ Bethe vacua. We call the first $6=3\times 2$ vacua the `{\it easy vacua}', which correspond to the Hong--Liu solutions counted with their multiplicities. The remaining $4$ vacua are called the `{\it hard vacua}', corresponding to the non-standard solutions. 
The latter are solutions of a transcendental equation, and they were previously known explicitly only in some limits~\cite{ArabiArdehali:2019orz}. Remarkably, the transcendental solution drops out of every $A$-model observable that we consider, and the contribution of the hard vacua is given by explicit products of Jacobi theta functions and elliptic gamma functions of the flavour parameters, exactly like the contribution of the easy vacua. This is easily understood once we write the non-standard solutions in the right algebraic variables, as we will explain below. 

The 10 Bethe vacua are also organised into orbits of the zero-form symmetry $\Gamma^{(0)}\cong \Z_2\times \Z_2$ of the $A$-model, which descends from the four-dimensional centre symmetry: the easy vacua form three orbits of two elements, and the hard vacua form a single orbit of four elements. More generally, this work provides a systematic account of the 4d one-form symmetry $\Z_2^{(1)}$~\cite{Gaiotto:2014kfa} of the $SU(2)$ gauge theory, and of its gauging~\cite{Kapustin:2014gua,Hsin:2018vcg}, in the 4d $A$-model language, generalising recent work on the 3d $A$-model for 3d $\CN=2$ supersymmetric gauge theories~\cite{Eckhard:2019jgg,Closset:2024sle,Closset:2025lqt}.

The easy and hard vacua can be put on the same footing by using the right variables and a bit of elementary algebraic geometry. This then allows us to compute all $\CM_{g,p}\times S^1$ partition functions exactly as functions of the $SU(3)_F$ flavour parameters, where $SU(3)_F$ is the flavour symmetry that commutes with a particular $\CN=1$ subalgebra of $\CN=4$ supersymmetry. The formalism also allows us to discuss the $SO(3)$ gauge theory similarly, emphasising the additional structure that comes from the fact that $SO(3)$ is not simply-connected~\cite{Aharony:2013hda}. Our main result is the exact equality
\be\label{Sdual Z intro}
Z_{\CM_{g,p}\times S^1}[SU(2) \text{ $\CN=4$ SYM}] =
Z_{\CM_{g,p}\times S^1}[SO(3)_{\pm} \text{ $\CN=4$ SYM}]~,
\ee
for every genus $g$, every degree $p$ and all background flavour fluxes, which we establish by constructing the explicit one-to-one map between the Bethe vacua of the two theories. This equality holds for a specific choice of local counterterm, as we will explain in section~\ref{T2Sg}. On $\Sigma_g\times T^2$, we also show that the correlation functions of the $\Z_2^{(1)}$ topological surface operators that generate the electric one-form symmetry of the $SU(2)$ theory agree with those of the magnetic one-form symmetry of the $SO(3)_+$ theory, for every choice of insertions of the topological surfaces. Our larger ambition is to fully understand the 4d $A$-model as a theory of supersymmetric surface defects, and to then check $S$-duality at the level of those non-topological defects --- this will be explained in a companion paper which builds on the formalism explained here~\cite{Cheng:partII}. More generally, one can extend the current approach to $\CN=4$ SYM theory and other 4d $\CN=1$ gauge theories with general gauge group $G$ --- this will be discussed elsewhere~\cite{Cheng:toappear}.

\subsection{Summary of results: from elliptic Bethe equations to partition functions}\label{subsec: summary intro}

% --- figure: S-duality map on the ten Bethe vacua (inline TikZ)
% needs: tikz with libraries arrows.meta, shapes.geometric (already loaded in the paper)
\begin{figure}[t]
  \centering
{\resizebox{\linewidth}{!}{%
\definecolor{vacA}{HTML}{AC386A}%  pair above omega_2
\definecolor{vacB}{HTML}{C77B12}%  pair above omega_3
\definecolor{vacC}{HTML}{1F7F86}%  pair above omega_4
\definecolor{hard}{HTML}{66409B}%
\definecolor{frame}{HTML}{797181}%
\definecolor{so3dom}{HTML}{4F8FD0}%
\begin{tikzpicture}[
  ept/.style={circle,draw=white,line width=.45pt,minimum size=7pt,inner sep=0pt},
  hpt/.style={diamond,fill=hard,draw=white,line width=.45pt,minimum size=8.5pt,inner sep=0pt},
  box/.style={draw=frame,rounded corners=3pt,line width=.55pt},
  lab/.style={font=\small},
  corner/.style={font=\footnotesize,text=frame,inner sep=1pt}
]
% ---------------------------------------------------------------
% left panel: SU(2), the Coulomb branch E_tau^(u) with its ten vacua
% ---------------------------------------------------------------
\begin{scope}[x={(4.2cm,0cm)},y={(.60cm,3.6cm)}]
  \node[font=\normalsize] at (.42,1.2) {$SU(2)$};
  \draw[frame,line width=.55pt,fill=frame!4] (0,0)--(1,0)--(1,1)--(0,1)--cycle;
  % the SO(3) domain: fundamental cell of u ~ u+1/2 ~ u+tau/2, i.e. E_tau^(v) with v=2u
  \fill[so3dom!22] (0,0)--(.5,0)--(.5,.5)--(0,.5)--cycle;
  \draw[so3dom!80!black,line width=.7pt] (0,0)--(.5,0)--(.5,.5)--(0,.5)--cycle;
  \node[corner,text=so3dom!60!black,below] at (.5,0) {$\tfrac12$};
  \node[corner,text=so3dom!60!black,left] at (0,.5) {$\tfrac\tau2$};
  \node[corner,text=so3dom!60!black,anchor=south west] at (.5,.44) {$\tfrac{1+\tau}{2}$};
  \node[font=\footnotesize,text=so3dom!60!black,anchor=north east] at (.5,.5) {$E_\tau^{(v)}$};
  \foreach \level in {.25,.5,.75}{
    \draw[frame!30,densely dashed,thin] (0,\level)--(1,\level);
    \draw[frame!30,densely dashed,thin] (\level,0)--(\level,1);
  }
  \node[corner,below left] at (0,0) {$0$};
  \node[corner,below right] at (1,0) {$1$};
  \node[corner,above left] at (0,1) {$\tau$};
  \node[corner,above right] at (1,1) {$1+\tau$};
  \node[corner,frame] at (.86,.9) {$E_\tau^{(u)}$};
  % easy vacua: one representative per Weyl orbit, 2u = omega_a
  \node[ept,fill=vacA] (e10) at (.25,0) {};
  \node[ept,fill=vacA] (e12) at (.25,.5) {};
  \node[ept,fill=vacB] (e11) at (.25,.25) {};
  \node[ept,fill=vacB] (e13) at (.25,.75) {};
  \node[ept,fill=vacC] (e01) at (0,.25) {};
  \node[ept,fill=vacC] (e21) at (.5,.25) {};
  % hard vacua: free Gamma^(0) orbit of v_*/2
  \node[hpt] at (.115,.125) {};
  \node[hpt] at (.615,.125) {};
  \node[hpt] at (.115,.625) {};
  \node[hpt] at (.615,.625) {};
\end{scope}
% legend of the left panel
\node[ept,fill=frame] at (.25,-.75) {};
\node[anchor=west,lab] at (.4,-.75) {$\varepsilon=+1$: six easy vacua, $2\hat u=\omega_a$};
\node[hpt] at (.25,-1.25) {};
\node[anchor=west,lab] at (.4,-1.25) {$\varepsilon=-1$: four hard vacua, $2\hat u=\pm v_\ast$};

% ---------------------------------------------------------------
% the duality arrow
% ---------------------------------------------------------------
\draw[{Stealth[length=2.4mm]}-{Stealth[length=2.4mm]},line width=1pt] (5.75,1.8) -- (7.45,1.8)
   node[midway,above=1pt,font=\small] {$S$-duality};
\node[lab,align=center] at (6.6,1.15) {$E_a\leftrightarrow E_a^\vee$\\[2pt] $H\leftrightarrow H^\vee$};

% ---------------------------------------------------------------
% right panel: SO(3)_+, the two 't Hooft flux sectors
% ---------------------------------------------------------------
\begin{scope}[xshift=8.0cm]
  \node[font=\normalsize] at (2.6,4.32) {$SO(3)_+$};
  % k=0 sector
  \draw[box,fill=frame!4] (0,1.95) rectangle (5.2,3.85);
  \node[lab,anchor=north west] at (.08,3.82) {$\tflux=0$:};
  \draw[frame,line width=.7pt] (.75,2.7) -- (4.95,2.7);
  \node[corner,frame,anchor=east] at (.72,2.7) {$\mathbb{P}^1_v$};
  \foreach \x/\col/\name in {1.5/vacA/2, 2.85/vacB/3, 4.2/vacC/4}{
    \node[ept,fill=\col] at (\x-.13,2.7) {};
    \node[ept,fill=\col] at (\x+.13,2.7) {};
    \node[font=\footnotesize,below=4pt] at (\x,2.7) {$v=\omega_{\name}$};
    \node[font=\scriptsize,above=4pt,text=frame] at (\x,2.7) {$\pm$};
  }
  \node[lab,anchor=north east] at (5.12,3.82) {residual $\mathbb{Z}_2$ gauge theory};
  % k=1 sector
  \draw[box,fill=frame!4] (0,-.25) rectangle (5.2,1.55);
  \node[lab,anchor=north west] at (.08,1.52) {$\tflux=1$:};
  \foreach \x/\n in {1.1/1, 2.1/2, 3.1/3, 4.1/4}{
    \node[hpt] at (\x,.55) {};
    \node[font=\footnotesize,text=hard,below=4pt] at (\x,.55) {$\chi_{\n}$};
  }
  \node[lab,anchor=north east] at (5.12,1.52) {$\mathbb{Z}_2\times\mathbb{Z}_2$ gauge theory};
  % legend of the right panel
  \node[anchor=west,lab] at (0,-.75) {$\tflux=0$: three solutions $v=\omega_a$, two vacua each};
  \node[anchor=west,lab] at (0,-1.25) {$\tflux=1$: no Coulomb branch, four vacua};
\end{scope}
\end{tikzpicture}%
}}
  \caption{The ten Bethe vacua of 4d $\CN=4$ SYM and their map under $S$-duality. \textsc{Left:} The $SU(2)$ vacua are Weyl orbits of solutions of the elliptic Bethe equation on $E_\tau^{(u)}$, and we show one representative of each. The six easy vacua (circles) sit at fixed positions and come in three pairs $E_a$ ($a=2,3,4$), shown in three colours, according to the half-period $2\hat u=\omega_a$. The four hard vacua (diamonds) depend on the flavour parameters $\nu_j$ and form a single orbit $H$ of the zero-form symmetry $\Gamma^{(0)}\cong \Z_2\times\Z_2$, which acts by half-period shifts. The shaded region is a fundamental domain for these shifts, that is, the elliptic curve $E_\tau^{(v)}$ of the $SO(3)$ variable $v=2u$; it contains one easy vacuum of each colour (the Hong--Liu solutions) and one hard vacuum. \textsc{Right:} For $SO(3)_+$, the $A$-model is a direct sum of 2d effective descriptions indexed by the 't~Hooft flux $\tflux \in \Z_2$ through $T^2$. For $\tflux=0$, the Bethe equation has three solutions $v=\omega_a$ (the image under the isogeny $v=2u$ of those shown in the shaded domain on the left panel), each with a residual $\Z_2$ gauge symmetry, thus giving us a pair of vacua $E_a^\vee$ for each $a$. For $\tflux=1$, there is no Coulomb branch, and the four vacua $H^\vee$ are those of a $\Z_2\times\Z_2$ gauge theory. The counting $10=6+4$ then agrees between the two sides, with a non-trivial map that intertwines the discrete global symmetries of the $A$-models.}
  \label{fig:sdual vacua}
\end{figure}
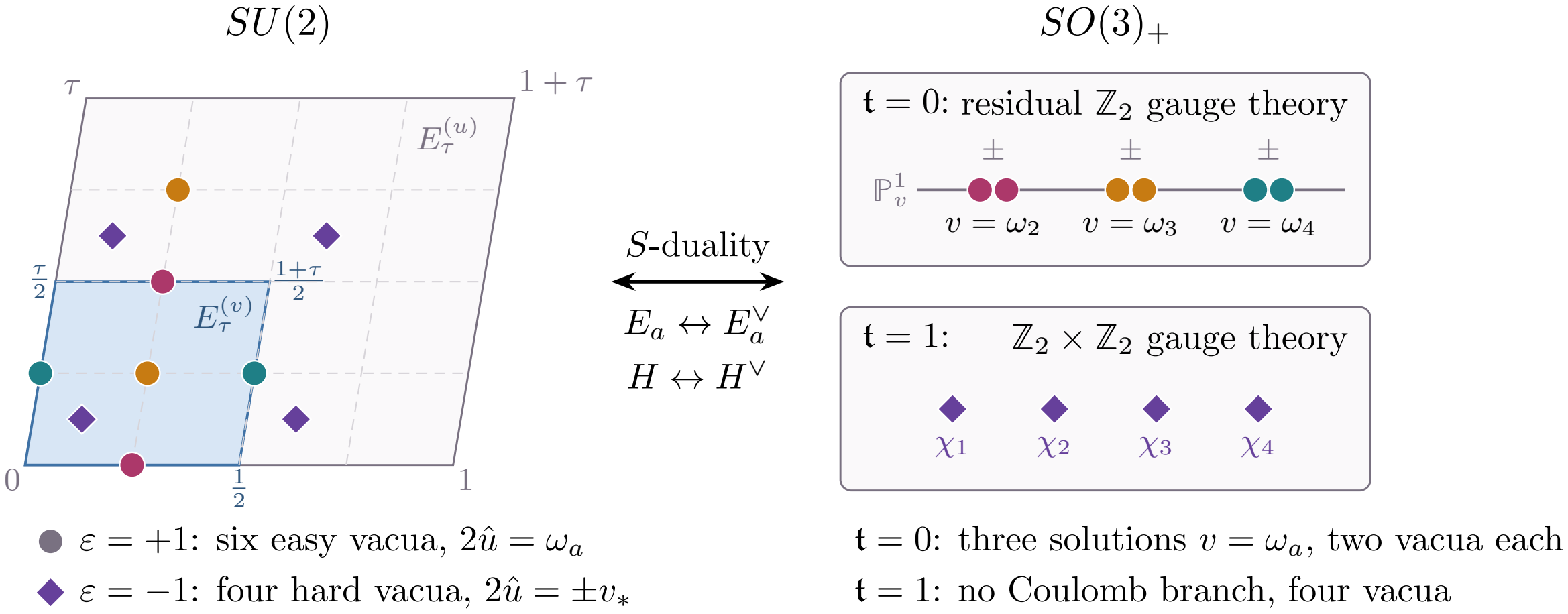
%%%%%%%%%%%%

The 4d $A$-model for 4d $\CN=1$ supersymmetric gauge theories was introduced in~\cite{Closset:2017bse}, building on seminal work of Nekrasov and Shatashvili~\cite{Nekrasov:2009uh,Nekrasov:2009ui,Nekrasov:2014xaa}. It computes supersymmetric partition functions on $T^2$-fibred four-manifolds like~\eqref{M4 intro} as a sum over the solutions of the {\it elliptic Bethe equations} (EBE). This class includes $S^3\times S^1\cong \CM_{0,1}\times S^1$ and the topologically twisted index on $\Sigma_g\times T^2\cong \CM_{g,0}\times S^1$.  While much work was carried out using the EBE formulation of the superconformal index~\cite{Closset:2017bse,Benini:2018mlo,Benini:2018ywd,ArabiArdehali:2019orz,Benini:2020gjh,GonzalezLezcano:2020yeb,Lezcano:2021qbj,Benini:2021ano,Aharony:2021zkr,Mamroud:2022msu,Aharony:2024ntg,Cabo-Bizet:2024kfe}, 
more general progress in the use of the 4d $A$-model has been relatively slow, compared to its 3d counterpart~\cite{Nekrasov:2014xaa,Benini:2015noa,Closset:2016arn,Closset:2017zgf,Closset:2018ghr,Closset:2019hyt}. This is in good part because the EBE are seemingly transcendental equations in elliptic variables.  For $SU(2)$ $\CN=4$ SYM, there is a single such equation, which splits into two sectors:
\be\label{EBE SU2 intro}
\prod_{j=1}^{3}\frac{ \theta_1(2u -\nu_j)}{\theta_1(2u+\nu_j)} = \varepsilon \in \{+1, -1\}~.
\ee
Here $u\sim u+1\sim u+\tau$ is the gauge chemical potential, with $\tau$ the modular parameter of the $T^2$ fibre,%
\footnote{This geometric $\tau$ is not to be confused with the SYM complexified gauge coupling, $\tau_{\rm SYM}$, which does not appear anywhere in this work because all the supersymmetric partition functions we consider are independent of the gauge coupling~\cite{Closset:2013vra,Closset:2014uda,Closset:2017bse}.}
and the $\nu_j$ are $SU(3)_F$ flavour chemical potentials, with $\sum_{j=1}^3\nu_j=0$. These flavour parameters explicitly reduce the supersymmetry from 4d $\CN=4$ to 4d $\CN=1$, which after compactification on $T^2$ gives 2d $\CN=(2,2)$, which allows the existence of massive two-dimensional vacua on $\Sigma_g$ and makes the flavoured supersymmetric indices on $\CM_{g,p}$ well-defined. The 4d $A$-model is the 2d topological field theory description of these 2d $\CN=(2,2)$ vacua, the Bethe vacua~\cite{Nekrasov:2014xaa, Closset:2017bse}. 
The $SU(2)$ SYM supersymmetric partition functions are then computed as sums over all Bethe vacua~\cite{Closset:2017bse,Benini:2018mlo},
\be\label{ZMgp intro}
Z_{\CM_{g,p}\times S^1}(\nu) = \sum_{\h u\in \CS_{\rm BE}} \CH(\h u,\nu)^{g-1}\,\CF(\h u,\nu)^p~,
\ee
where $\CH$ and $\CF$ are the handle-gluing and fibering operators, respectively~\cite{Nekrasov:2014xaa,Closset:2017zgf,Closset:2017bse}, and $\CS_{\rm BE}$ denotes the set of solutions $u=\hat u$ to the Bethe equations with $2\hat u\notin\Z+\tau\Z$, modulo the Weyl group. The partition functions~\eqref{ZMgp intro} also depend on a choice of $R$-charges for the three 4d $\CN=1$ chiral multiplets rotated by $SU(3)_F$ and, relatedly, on $SU(3)_F$ magnetic fluxes encoded in flavour flux operators~\cite{Closset:2017zgf}. 

The sector $\varepsilon=1$ of~\eqref{EBE SU2 intro} is the reduced Bethe equation of the earlier literature~\cite{Hong:2018viz,Benini:2018mlo,Benini:2018ywd,Lezcano:2021qbj,Benini:2021ano}, which is all one needs for the superconformal index --- we will revisit this fact below. On a general $\CM_{g,p}\times S^1$, one must instead sum over all the Bethe vacua, and the equality between the $SU(2)$ and $SO(3)$ partition functions becomes a non-trivial statement. Indeed, a central goal of this work is to first explain how the $A$-model formula~\eqref{ZMgp intro}, which was originally derived for gauge groups $G$ that are simply-connected~\cite{Closset:2017bse}, can be generalised to $G=SO(3)$, which has $\pi_1(SO(3))=\Z_2$.

\medskip
\noindent
The main new results of this paper are listed below, following the order of presentation:

\begin{itemize}

\item {\bf Higher-form symmetries of the 4d $A$-model.}  We pay particular attention to how the global symmetries of the 4d $\CN=4$ SYM theory manifest themselves in the $A$-model on $\Sigma_g$.  In particular, the $\Z_2^{(1)}$ one-form symmetry structures the Bethe equations and their solutions. Dimensional reduction on $T^2$ gives us various higher-form symmetries in 2d:
\be\label{Z21 intro}
 \Z_2^{(1)} \; \text{ in 4d} \quad \longrightarrow \quad \Gamma^{(1)}\cong \Z_2~, \quad \Gamma^{(0)} \cong \Z_2 \times \Z_2~, \quad
\Gamma^{(-1)} \cong \Z_2 \quad \text{ in 2d}~.
\ee
Indeed, the topological surface operators of the four-dimensional $\Z_2^{(1)}$ one-form symmetry can wrap the various two-cycles of $T^2\times\Sigma_g$. In the 2d description on $\Sigma_g$, this gives us a one-form symmetry $\Gamma^{(1)}\cong\Z_2$, a zero-form symmetry $\Gamma^{(0)}\cong\Z_2\times\Z_2$ and a $(-1)$-form symmetry $\Gamma^{(-1)}\cong\Z_2$. 
The one-form symmetry decomposes the $A$-model into the two universes $\varepsilon=\pm1$ of~\eqref{EBE SU2 intro}, in the sense of decomposition~\cite{Hellerman:2006zs,Sharpe:2022ene}. 
The zero-form symmetry acts on the Bethe vacua by half-period shifts of $u$, as $u\rightarrow u+{n+m\tau\ov 2}$ ($n,m\in \Z$). The $(-1)$-form symmetry inserts a 't~Hooft flux through $T^2$, which replaces the $A$-model by a 2d discrete gauge theory. The mixed anomaly between $\Z_2^{(1)}$ and the periodicity of the $\theta$-angle becomes a selection rule for the insertions of these operators. This is discussed in section~\ref{sec: Global symmetries in the 2d description}.

\item {\bf The ten Bethe vacua of $SU(2)$ SYM.} We show that~\eqref{EBE SU2 intro} has exactly 10 physical solutions, in agreement with the $\CN=1^\ast$ Witten index. The six easy vacua come from the $\varepsilon=1$ sector, sit at $2u\in\{\half, \frac{\tau}{2},\frac{1+\tau}{2}\}$ independently of the $\nu_j$, and form three $\Gamma^{(0)}$ orbits of two elements, each with a distinct $\Z_2$ stabiliser. They are the lifts of the three Hong--Liu solutions~\cite{Hong:2018viz}, and the fact that there are six of them is essential to our story. The four hard vacua come from the $\varepsilon=-1$ sector, depend non-trivially on the $\nu_j$, and form a single $\Gamma^{(0)}$ orbit with trivial stabiliser. See section~\ref{subsec: SU2 Bethe vacua}.

\item {\bf Algebraic Bethe equations.} An essential technical step, which underlies all the later results in this paper, is to recast the elliptic Bethe equations in an algebraic form that makes many of their properties elementary. This starts with the observation that the Coulomb branch of the $SU(2)$ $A$-model is an elliptic curve with coordinate $u$, denoted by $E_\tau^{(u)}$, modulo the Weyl group $u\rightarrow -u$, which is a complex projective line with four $\Z_2$ orbifold points:
\be\label{CMSU2 intro}
\CM_{SU(2)} = E_\tau^{(u)}/\Z_2 \cong \mathbb{P}^1~.
\ee
This isomorphism is given explicitly by the Weierstrass function $\wp(u)$, and it implies that the Bethe equations are actually algebraic, since any Weyl-invariant ({\it i.e.}~even) elliptic function of $u$ is a rational function of $\wp(u)$. The Bethe equation~\eqref{EBE SU2 intro} only depends on $v=2u$, and it takes its simplest form on the elliptic curve with coordinate $v$, which the Weierstrass coordinates $(X,Y)=(\wp(v),\wp'(v))$ embed as a cubic curve in $\mathbb{P}^2$. Three points on the cubic sum to zero if and only if they are collinear, hence the three flavour parameters $\nu_j$, with $\sum_j\nu_j=0$, define a line that we call the {\it flavour chord}. We show that the left-hand side of~\eqref{EBE SU2 intro} is the ratio of the linear functions of $(X,Y)$ that define the chord and its reflection under $Y\rightarrow -Y$ --- we call this the {\it chord lemma} --- so that the Bethe equations become linear in $(X,Y)$. 
The easy and hard solutions are then the intersections of the cubic with two lines through a common point, the point where the chord meets its reflection. Going back to the variable $u$, the four hard vacua are the roots of an explicit quartic polynomial in $\wp(u)$. See section~\ref{subsec: SU2 algebraic}.

\item {\bf Exact $SU(2)$ partition functions.} We compute the partition function of $SU(2)$ SYM on $\CM_{g,p}\times S^1$ in closed form, for all $g$, $p$ and background flavour fluxes, together with the correlation functions of all the $\Z_2^{(1)}$ topological surface operators. The transcendental hard solution drops out entirely from the final result, even though it contributes to the Bethe-sum formula~\eqref{ZMgp intro}. For instance, the handle-gluing operator at the four hard vacua is
\be
\CH\big|_{\rm hard}=-\,\frac{8}{\eta(\tau)^3}\,\prod_{j=1}^3\,\prod_{a=2}^4\theta_a(\nu_j)^{1-r_j}~,
\ee
with $r_j$ the $R$-charges. Similarly, the square of the fibering operator at the hard vacua is a product of elliptic gamma functions, a result we call the {\it pencil lemma}. For $p$ odd, the hard vacua cancel in pairs, which explains why the reduced Bethe equations suffice for the superconformal index. The twisted indices ($p=0$) are meromorphic Jacobi forms of weight zero, with a lattice index fixed by the 't~Hooft anomalies. We also obtain the round $S^3$ superconformal index as a sum of three terms, and a new derivation of the closed-form formula for the Schur index~\cite{Bourdier:2015wda,Bourdier:2015sga,Pan:2021mrw,Hatsuda:2022xdv} from the sum over Bethe vacua (see also~\cite{Li:2026bch} for a related but distinct approach). This is discussed in sections~\ref{T2Sg}, \ref{S1Mgp} and~\ref{subsec: index}, respectively. 

\item {\bf $SO(3)$ partition functions from $\Z_2^{(1)}$ gauging.} The $SO(3)_\pm$ theories can be obtained by gauging $\Z_2^{(1)}$ --- that is, by summing the $SU(2)$ correlators over all possible insertions of topological surface operators, which amounts to gauging $\Gamma^{(1)}$, $\Gamma^{(0)}$ and $\Gamma^{(-1)}$ simultaneously in the $A$-model on $\Sigma_g$. (This approach generalises recent work on the 3d $A$-model~\cite{Eckhard:2019jgg,Closset:2024sle,Closset:2025lqt}.) The selection rule for $\Z_2^{(1)}$ background gauge fields implies that the $SO(3)_+$ and $SO(3)_-$ theories give identical results, as expected since they are related by $\theta\rightarrow\theta+2\pi$ and the $A$-model is independent of $\tau_{\rm SYM}$. See section~\ref{subsec: SO3 gauging}.

\item {\bf The intrinsic $SO(3)$ $A$-model.} We can also construct the $SO(3)$ $A$-model in its own terms. It is the direct sum of two 2d theories, indexed by the 't~Hooft flux through $T^2$~\cite{tHooft:1979rtg,Witten:2000nv}:
\be\label{tflux def intro}
\tflux=\int_{T^2}w_2(P)\;\in\;H^2\big(T^2,\pi_1(SO(3))\big)\cong\pi_1(SO(3))\cong\Z_2~,
\ee
with $P$ the $SO(3)$ gauge bundle. The $\tflux=0$ sector is governed by the reduced Bethe equation in the variable $v=2u$. Each of its three solutions has a residual $\Z_2$ gauge symmetry, hence two vacua. In the $\tflux=1$ sector, the holonomies have no continuous moduli, and the $A$-model is a $\Z_2\times\Z_2$ gauge theory with four vacua. This gives $6+4=10$ vacua again, now for a very different reason. The $SO(3)$ $A$-model has magnetic higher-form symmetries $\widehat\Gamma^{(1)}$, $\widehat\Gamma^{(0)}$ and $\widehat\Gamma^{(-1)}$, which descend from the 4d magnetic one-form symmetry similarly to~\eqref{Z21 intro}, and whose topological operators measure the 't~Hooft fluxes through the various two-cycles of $T^2\times\Sigma_g$. In particular, the two sectors~\eqref{tflux def intro} are the two universes of $\widehat\Gamma^{(1)}$. See section~\ref{subsec: SO3 intrinsic} and section~\ref{subsec: SO3 magnetic}.

\item {\bf $S$-duality.} Finally, we construct the one-to-one map between the $SU(2)$ and $SO(3)_+$ Bethe vacua, as sketched in figure~\ref{fig:sdual vacua}.  It maps the easy vacua to the $\tflux=0$ vacua and the hard vacua to the $\tflux=1$ vacua. We show that it preserves the handle-gluing, fibering and flavour flux operators, and it intertwines the electric symmetries of $SU(2)$ with the magnetic symmetries of $SO(3)_+$. This proves the equality~\eqref{Sdual Z intro} for all the $\CM_{g,p}\times S^1$ partition functions. On $\Sigma_g\times T^2$, we further show that
\be
Z^{SO(3)_+}_{\Sigma_g\times T^2}[\widehat B]=Z^{SU(2)}_{\Sigma_g\times T^2}[B]\Big|_{B=\widehat B}~,
\ee
for every background $B\in H^2(\Sigma_g\times T^2,\Z_2)$ of the one-form symmetry --- that is, for every insertion of $\Z_2^{(1)}$ surface defects. See section~\ref{subsec: SO3 Sduality}.

\end{itemize}

\noindent
Ideas similar to our algebraic treatment of the Bethe equations were discussed recently, and independently, in~\cite{Eghrari:2026hhq,DeMarco:2026wud} (see also~\cite{Fazzi:2026fao,Fazzi:2026wkb,Amariti:2026pen}). Our approach is distinct in that it treats the Weyl group intrinsically, as part of the isomorphism~\eqref{CMSU2 intro}, while~\cite{Eghrari:2026hhq,DeMarco:2026wud} impose Weyl invariance after solving the Bethe equations in projective variables. The generalisation of our algebraic approach to any gauge group will be discussed in an upcoming work~\cite{Cheng:toappear}.

\subsection{Outlook: surface operators and general elliptic \texorpdfstring{$A$}{A}-models}

We conclude the introduction with a preview of the companion paper \cite{Cheng:partII}, and some other directions of future work.

\medskip
\noindent {\bf From Bethe vacua to Gukov--Witten surface operators.} One of the main results of our paper is to identify the ten Bethe vacua of both $SU(2)$ and $SO(3)$ $\CN=4$ SYM, and to use them to compute several supersymmetric indices. However, none of the partition functions in this work are able to distinguish each Bethe vacuum individually. For example, in the topologically twisted index $Z_{\Sigma_g \times T^2}$, all the Bethe vacua in a given $\Gamma^{(0)}$ orbit contribute equally for all genera and flavour fugacities. In the more general case $Z_{\CM_{g,p}\times S^1}$, which includes the superconformal index, the fibering operator takes opposite values in the two pairs of hard vacua. As a result, for $p$ even all four vacua contribute equally, while for $p$ odd their contributions cancel, as happens in the superconformal index. It is natural to look for observables that distinguish the Bethe vacua, as well as to look for possible insertions in the superconformal index that will undo the cancellation between the hard vacua. In a companion paper \cite{Cheng:partII}, we show that all ten Bethe vacua can be distinguished by inserting $\half$-BPS surface operators wrapping $T^2$. In particular, in the 4d $A$-model one can define a basis of surface defects whose commutative ring of parallel fusion is isomorphic to the algebra of functions on the Bethe vacua. Remarkably, in the $SU(2)$ and $SO(3)_+$ $\CN=4$ SYM theories, we can show that rigid surface defects discovered by Gukov and Witten~\cite{Gukov:2008sn} generate the twisted chiral ring of the $A$-model. In~\cite{Cheng:partII}, we construct an explicit basis of surface operators which transform naturally under the higher-form symmetries, and compute their fusion rules and correlation functions explicitly both in the $SU(2)$ and $SO(3)_+$ theories. In particular, we provide a non-trivial test of the conjectured $S$-duality of \cite{Gukov:2008sn} for rigid surface operators in rank-$1$ theories. Additionally, we compute the superconformal index in the presence of $\Gamma^{(0)}$-charged surface operators, which shows that the superconformal index with the appropriate insertions can indeed depend on the hard Bethe vacua. 

\medskip
\noindent
{\bf Higher-rank gauge groups.} The formalism we introduce in this paper can be generalised to study the 4d $A$-model of gauge theories with semisimple gauge groups of higher rank. In particular, the algebraic approach to the elliptic Bethe equations can be generalised to higher-rank groups, as we will discuss in future work \cite{Cheng:toappear}. This is an interesting problem that has recently been addressed by other groups~\cite{Eghrari:2026hhq,DeMarco:2026wud, Fazzi:2026fao,Fazzi:2026wkb,Amariti:2026pen}, but our approach differs in working on the Weyl quotient~\eqref{CMSU2 intro} from the beginning. Additional difficulties already arise for $SU(3)$ $\CN=4$ SYM, where continuous families of Bethe vacua contribute to supersymmetric indices \cite{ArabiArdehali:2019orz,Benini:2021ano,Cabo-Bizet:2024kfe}. It is particularly interesting to pursue the surface operator approach to this problem. In particular, we would like to understand how surface operators reproduce the twisted chiral ring, how they transform under $S$-duality, and how they probe the continuous families. 

\medskip
\noindent
{\bf Holography.} One of the main motivations for studying the elliptic Bethe equations of $\CN=4$ SYM has been the counting of supersymmetric AdS$_5$ black hole microstates~\cite{Cabo-Bizet:2018ehj,Choi:2018hmj,Benini:2018ywd} --- see also~\cite{GonzalezLezcano:2019nca,Lanir:2019abx,ArabiArdehali:2019orz,Benini:2020gjh,GonzalezLezcano:2020yeb,Colombo:2021kbb,Mamroud:2022msu,Aharony:2024ntg,Eghrari:2026ehn}. 
In particular, the Hong--Liu solutions have been matched to gravitational saddles in the large $N$ limit~\cite{Aharony:2021zkr,Colombo:2026hyr}. It would be interesting to understand holographically the hard vacua (that is, their analogue at large $N$), which contribute non-trivially to indices such as $Z_{S^2 \times T^2}$ that are also studied holographically in terms of black strings~\cite{Benini:2013cda,Hosseini:2016cyf,Hosseini:2020vgl,Hong:2021bzg,Bobev:2026jqd}. It is especially exciting to study the insertion of surface operators in AdS/CFT, as already explored in recent works~\cite{Chen:2023lzq,Cabo-Bizet:2023ejm,Amariti:2024bsr}.

\medskip
\noindent
{\bf More general 4d $\CN=1$ gauge theories.} The algebraic methods that we develop in~\cite{Cheng:toappear} are well suited to study many 4d $\CN=1$ gauge theories beyond $\CN=4$ SYM --- indeed, theories without $\CN=1$ superpotential, such as 4d $\CN=1$ SQCD, tend to be simpler as they only have discrete Bethe vacua for generic flavour parameters~\cite{Closset:2017bse}. A natural application of our formalism is to understand Seiberg dualities at the level of the 4d $A$-model and of its surface defects, building on the original checks of dualities performed in early work~\cite{Closset:2017bse}. Another application of our formalism is to physical mathematics, more precisely the study of quantum elliptic cohomology, as recently addressed in~\cite{Brunner:2026fxy, Cao:2026qbt} --- indeed, quantum elliptic cohomology classes should be realised by the surface defects in the $\CQ$-cohomology of the $A$-model. We will expound on these important points in future work.

%%%%%%%%%%%%%%%%%%%%%%%%%%%%%%%%%%%%
\section{Bethe equations and one-form symmetry of \texorpdfstring{$SU(2)$}{SU(2)} \texorpdfstring{$\mathcal{N}=4$}{N=4} SYM}\label{sec: SU2 Bethe}

In this section, we revisit the Bethe equation of 4d $\CN=4$ SYM with gauge group $G=SU(2)$. In particular, we show that the seemingly hard problem of solving the elliptic Bethe equation explicitly can be simplified using standard algebraic geometry methods. We also discuss in detail how the four-dimensional $\Z_2^{(1)}$ centre one-form symmetry manifests itself in the 4d $A$-model formalism.

\subsection{A brief review of the 4d \texorpdfstring{$A$}{A}-model formalism}\label{subsec: A-model review}

Given a 4d $\CN=1$ supersymmetric gauge theory with a $U(1)_R$ symmetry, 
its 4d $A$-model~\cite{Closset:2017bse} is the topological $A$-twist of the 2d $\CN=(2,2)$ Kaluza--Klein (KK) theory obtained by compactification on $T^2$. That is, we consider the theory on the Riemannian manifold
\be
\CM_4 =T^2\times \Sigma~,
\ee
and describe the whole theory in terms of the 2d physics on $\Sigma$. Curved-space supersymmetry forces $\CM_4$ to be a complex manifold~\cite{Dumitrescu:2012ha, Closset:2013vra}; we choose the complex structure $z$ on $T^2$ with $\tau$ the modular parameter
\be\label{T2 z coord}
 T^2 \cong \C/(\Z+\tau \Z)~, \qquad z\sim z+1\sim z+\tau~.
\ee
For the rest of this section, we consider the 4d $\CN=4$ SYM theory with gauge group $SU(2)$. When viewed as a 4d $\CN=1$ theory, it consists of one $\CN=1$ vector multiplet and three adjoint chiral multiplets $\Phi_j$ ($j=1,2,3$), with the 4d superpotential $W=\Tr\,  \Phi_1[\Phi_2, \Phi_3]$.

\medskip
\noindent {\bf Gauge and flavour holonomies.} The $SU(2)$ $A$-model is really an effective field theory on the 2d $\CN=(2,2)$ Coulomb branch of the KK theory, whose 2d vector multiplet scalars parameterise the flat $SU(2)$ connections on $T^2$. A flat connection on $T^2$ is determined, up to gauge transformations, by its holonomies $U$ and $V$ along the $A$-cycle $z\sim z+1$ and the $B$-cycle $z\sim z+\tau$, which must commute since $\pi_1(T^2)\cong\Z^2$ is abelian:
\be\label{UV commute}
U, V\in SU(2)~,\qquad\qquad UV=VU~,
\ee
modulo conjugation. Since $SU(2)$ is simply connected, any commuting pair can be simultaneously conjugated into the maximal torus,
\be\label{UV diag}
U= e^{2\pi i a_1 \sigma_3}~, \quad\qquad V= e^{2\pi i a_2 \sigma_3}~,
\ee
where $a_1$ and $a_2$ are the abelianised holonomies along the $A$- and $B$-cycles,
\be \label{eq: holonomies}
a_1 \equiv \frac{1}{2\pi}\oint_{S^1_A} A~, \quad\qquad a_2 \equiv \frac{1}{2\pi}\oint_{S^1_B} A~,
\ee
for the gauge field $A$ in the Cartan subalgebra. In the $A$-model, they combine into the complexified holonomy~\cite{Closset:2017bse}:
\be \label{eq: u def}
u \equiv \tau\, a_1 - a_2~.
\ee
The $SU(2)$ roots $\pm\alpha$ act as $\alpha(u)=2u$. The residual gauge transformations along the $A$- and $B$-cycle imply that $u$ is itself valued in a dual torus, the Jacobian:
\be
u \in E_\tau^{(u)}~, \qquad\qquad u\sim u+1\sim u+\tau~.
\ee
Here $E_\tau^{(u)} \cong \C_u/(\Z+\tau \Z)$ denotes an elliptic curve with flat coordinate $u$. The $\Z_2$ Weyl symmetry also acts on $u$ as a residual gauge symmetry,  $u\sim -u$, so that the $A$-model Coulomb branch is~\eqref{CMSU2 intro}, as we will discuss further in subsection~\ref{subsec: SU2 algebraic}. The $SU(2)$ magnetic fluxes through $\Sigma$ are valued in the coroot lattice, $\fm\in \Lambda_{\rm cr}\cong \Z$.

Similarly to the dynamical vector multiplet, the background $SU(3)_F$ and $U(1)_R$ gauge fields give us the complexified flavour and $R$-symmetry holonomies
\be \label{eq: nu def}
\nu_j\sim \nu_j+1\sim\nu_j+\tau~,\quad \sum_{j=1}^3\nu_j=0~,\qquad\qquad \nu_R\in \Z+\tau\Z~,
\ee
respectively. The $SU(3)_F$ parameters $\nu_j$ act as twisted masses in 2d. In particular, they lift the flat directions for the adjoint chiral multiplets --- the 4d $\CN=4$ Coulomb branch --- by giving a mass to each $\Phi_j$. Indeed, each 4d field of gauge weight $\rho$ and flavour weight $\omega$ gives rise to a tower of 2d KK modes with twisted masses $\rho(u)+\omega(\nu)+m+n\tau$, $m,n\in\Z$~\cite{Closset:2017bse}; integrating out those massive towers generates a twisted superpotential, which we discuss below.  Note that $\nu_R$ is quantised as indicated in~\eqref{eq: nu def}, in order to preserve supersymmetry. Unless otherwise stated, we will work in the `$A$-twist gauge', setting $\nu_R=0$. Whenever we consider a more general 4d background $S^1\times\CM_{g,p}$~\eqref{M4 intro} with $\frac{1-g}{p}\in\Z$, one may instead use the `physical gauge' $\nu_R=\frac{1-g}{p}\tau$, in which non-integer $R$-charges are allowed~\cite{Closset:2017bse} --- this will be of use for computing the superconformal index in section~\ref{subsec: index}.

\medskip
\noindent {\bf Topological twist, twisted chiral ring and surface defects.} Locally, we have $\R^4\cong \C_z\times \C_w$, with the torus \eqref{T2 z coord}, and $w$ a local coordinate on $\Sigma_g$. Upon reduction on $T^2$, the four supercharges $Q_\alpha$, $\t Q_{\dot\alpha}$ of the 4d $\CN=1$ algebra become the supercharges of a 2d $\CN=(2,2)$ algebra on $\C_w$. 
The topological $A$-twist along $\Sigma$ replaces the 2d spin $J_w$ by~\cite{Witten:1988xj}
\be\label{eq: twist}
J_w' = J_w - \half\, R~,
\ee
where the $R$-charge is normalised so that $R(Q_\alpha)=-1$.\footnote{With this sign, and with $L_R\cong K^{\half}$ as below, the coordinate on $\Sigma_g$ that is holomorphic for the $A$-twist is $\b w$, see~\cite{Cheng:partII}. This only matters for the monodromy defects studied in that paper, where the coordinate is renamed.} The twist gives us two scalar supercharges $\CQ_-\cong Q_2$ and $\t \CQ_+\cong \t Q_{\dot1}$. They are nilpotent and anticommute to the complexified momentum along the $T^2$, which enters as a 2d central charge:
\be\label{eq: A model supercharges}
(\CQ_-)^2=0, \qquad (\t{\CQ}_+)^2=0~, \qquad \{\CQ_-, \t \CQ_+\} = P_{\bar z}~.
\ee
Focussing on observables that preserve those supercharges, we have a theory which is topological along $\Sigma$ and holomorphic along $T^2$. 
The local operators of the $A$-model are the twisted chiral operators $\Srf$ of the 2d $\CN=(2,2)$ KK theory, 
\be
[\CQ_-,\Srf]=0, \qquad [\t\CQ_+,\Srf]=0
\ee
modulo $\CQ$-exact terms. These twisted chiral operators $\Srf$ are half-BPS {\it surface defects} wrapping $T^2$ at a point of $\Sigma$~\cite{Closset:2017bse}. 
Their correlation functions do not depend on their positions on $\Sigma$, hence they form a commutative ring. This is the usual twisted chiral ring, in 2d $\CN=(2,2)$ terminology, which is therefore the {\it fusion ring of supersymmetric surface defects}:
\be\label{fusion ring}
\CR_{\rm 4d}= \Big\{ \Srf_I \quad \Big| \quad \Srf_I\,\Srf_J=\sum_K {\Nfus_{IJ}}^K\,\Srf_K\; \Big\}~.
\ee
In the $SU(2)$ $A$-model, the gauge holonomy~\eqref{eq: u def} is itself the bottom component of a twisted chiral multiplet, and every surface defect $\Srf$ will be represented by a Weyl-invariant meromorphic function $\Srf(u)$. The latter is the elliptic genus of the 2d $\CN=(0,2)$ degrees of freedom living on the $T^2$-wrapped defect, coupled to the bulk through the gauge and flavour holonomies $u$ and $\nu$; see~\cite{Cheng:partII} for more details on elliptic genera computations.

\medskip
\noindent {\bf Twisted superpotential.} Integrating out the massive KK modes, we obtain the effective twisted superpotential on the 2d Coulomb branch. In the $A$-twist gauge, it reads~\cite{Closset:2017bse}:
\be\label{W full}
\CW(u,\nu;\tau)=\sum_{j=1}^3\Big[\CW_\Phi(\nu_j)+\CW_\Phi(2u+\nu_j)+\CW_\Phi(-2u+\nu_j)\Big]+\CW_\Phi(2u)+\CW_\Phi(-2u)~.
\ee
The first sum is over three adjoint chiral multiplets, and the last two terms are the contributions of the $W$-bosons, which contribute to the $A$-model like chiral multiplets of $R$-charge $2$. The contribution of a single chiral multiplet of unit charge is the elliptic dilogarithm%
\footnote{The convention of~\cite{Closset:2017bse} is $\CW_\Phi^{\rm CKW}(x)=\psi(x;\tau)-\frac{x^3}{6\tau}$. For the full theory, the two conventions differ by the $u$-independent counterterm $-\frac1\tau\CP(\nu)$, with $\CP$ the anomaly polynomial~\eqref{anomaly polynomial}; on $T^2\times\Sigma_g$, they are related by the modular $S$-transformation of $T^2$. See also section~\ref{subsec: anomalies modularity}.}
\be\label{W Phi}
\CW_\Phi(x)=\psi(x;\tau)\equiv-{1\ov 2\pi i}\int_0^x dx'\,\log\theta(x';\tau)~,
\ee
with $\theta(x;\tau)=\theta(x)$ the theta function defined in appendix~\ref{app: theta}.

\medskip
\noindent {\bf Flux operators and Bethe vacua.} The gauge and flavour {\it flux operators} insert gauge or flavour flux through $\Sigma$ --- using supersymmetry, magnetic flux can be localised at a point on $\Sigma$, which gives us the operators~\cite{Closset:2017zgf}:
\be\label{Pi def}
\Pi(u)^\m \equiv \exp\Big(2\pi i\, \m {\partial \CW\ov \partial u}\Big)~,\qquad\qquad \Pi_j(u)^{\n_j}\equiv \exp\Big(2\pi i\,\n_j {\partial \CW\ov \partial \nu_j}\Big)~,
\ee
with $\m$ and $\n_j$ the gauge and flavour flux, respectively (and with $\sum_{j=1}^3\n_j=0$). The gauge flux operator $\Pi$ and the products $\prod_{j=1}^3\Pi_j^{\n_j}$ allowed by this constraint are elliptic functions of $u$, thanks to the cancellation of gauge anomalies. On the Coulomb branch, the vacuum equations of the 2d theory on a cylinder $\Sigma=\C^\ast$ are the conditions that $\partial_u\CW$ is an integer~\cite{Nekrasov:2009uh}. The supersymmetric vacua --- the {\it Bethe vacua} $\h u\in \CS_{BE}$ --- are therefore the solutions to the {\it elliptic Bethe equation}~\cite{Nekrasov:2009uh,Closset:2017bse}
\be\label{Bethe equation}
\CS_{BE} = \big\{ \h u\; \big|\;  \Pi(\h u)=1~,\;\, 2\h u\notin\Z+\tau\Z\big\}/W_{SU(2)}~,
\ee
where the second condition is the requirement that the $W$-bosons be massive at the would-be solution $u=\h u$; the Bethe vacua are then Weyl orbits $\{\h u, -\h u\}$, which we denote by $\h u$. For generic values of the flavour fugacities $\nu_j$, the Bethe vacua are isolated with non-zero Hessian $\partial_u^2\CW$, hence the 2d theory is gapped in each vacuum. The $A$-model is then a semi-simple 2d TQFT along $\Sigma$. Each Bethe vacuum defines a state 
\be
\ket{\h u}\in \Hilb_{T^3}
\ee
in the Hilbert space of the $A$-model on a circle, which is the space of supersymmetric ground states of the 4d theory on $T^3$. These states form an orthonormal basis that diagonalises all the twisted chiral operators,
\be\label{Srf on vac}
\Srf\ket{\h u}=\Srf(\h u)\ket{\h u}~,
\ee
so that the twisted chiral ring~\eqref{fusion ring} is isomorphic to the algebra of functions on $\CS_{BE}$. In particular, the gauge flux operator acts trivially on Bethe states, $\Pi \ket{\h u}=\ket{\h u}$, by definition. 

\medskip
\noindent {\bf Handle-gluing and fibering operators.} Since the $A$-model is topological along $\Sigma$, local operators can be moved freely, and any allowed topological change of the space-time geometry can be concentrated at a point, corresponding to the insertion of a local twisted chiral operator~\cite{Witten:1988xj,Nekrasov:2014xaa,Closset:2017bse}, similarly to how the flux operators~\eqref{Pi def} insert local flux. The handle-gluing operator $\CH$ inserts a handle on $\Sigma$, allowing us to consider a closed Riemann surface $\Sigma=\Sigma_g$, and the fibering operator $\CF$ fibres one of the $S^1\subset T^2$ over $\Sigma_g$.%
\footnote{There are really two fibering operators for principal circle bundles of both circles, related by modular transformations~\cite{Closset:2017bse}; for our purpose, the one discussed here will suffice.} 
They are given by:
\be\label{H def}
\CH(u)\equiv e^{2\pi i \Omega(u)}\, {\partial^2\CW\ov \partial u^2}~,\qquad\qquad \CF(u)\equiv \exp\Big(2\pi i\, {\partial\CW\ov \partial \tau}\Big)~,
\ee
respectively. Here $\Omega$ is the effective dilaton which governs the coupling of the $A$-model to curvature (its explicit form is given in~\eqref{dilaton def} below), and $\CF$ is completely determined by the twisted superpotential (given explicitly in~\eqref{F def}). 
Any correlation function on $S^1\times \CM_{g,p}$ can be computed as the insertion of $\CH^g \CF^p$ on $S^2\times T^2$,
\be
\Big\langle \prod_{k} \Srf_{k}\Big\rangle_{S^1\times\CM_{g,p}}=\Big\langle \CH^{g}\,\CF^p \prod_{j=1}^3\Pi_j^{\n_j}\prod_{k} \Srf_{k}\Big\rangle_{S^2\times T^2}~,
\ee
with $\n_j$ the background flavour fluxes through $\Sigma_g$, and $p$ the degree of the $S^1$ fibration. This gives us the Bethe sum formula~\cite{Closset:2017bse}:
\be\label{Bethe sum general}
\Big\langle \prod_{k} \Srf_{k}\Big\rangle_{S^1\times\CM_{g,p}}=\sum_{\h u\in \CS_{BE}} \CF(\h u)^p\; \CH(\h u)^{g-1}\; \prod_{j=1}^3 \Pi_j(\h u)^{\n_j}\;\prod_k\Srf_{k}(\h u)~.
\ee
Without defect insertions, this gives us a Bethe-sum formula for the supersymmetric partition function $Z_{S^1\times\CM_{g,p}}$. For $p=0$, we then have the topologically twisted index on $\Sigma_g\times T^2$~\cite{Closset:2013sxa,Benini:2015noa,Honda:2015yha}, and for $(g,p)=(0,1)$ this computes the superconformal index --- that is, the $S^3\times S^1$ partition function --- up to the choice of $U(1)_R$ gauge mentioned above~\cite{Closset:2017bse,Benini:2018mlo}.

\subsection{Global symmetries and selection rules}

Choosing a 4d $\CN=1$ subalgebra of the 4d $\CN=4$ supersymmetry algebra singles out a subgroup of the $R$-symmetry:
\be
 U(3)\cong (U(1)_R \times SU(3)_F)/\Z_3 \subset SU(4)_R~.
\ee
The chiral multiplets $\Phi_j$ transform in the antifundamental of the $SU(3)_F$ flavour symmetry. The flavour holonomies $\nu_j$ along $T^2$, introduced in~\eqref{eq: nu def}, {\it explicitly} break supersymmetry from $\CN=4$ to $\CN=1$, giving elliptic twisted masses to the $\Phi_j$. 
The $U(3)$ background on $T^2\times\Sigma_g$ is then specified as follows. Along $T^2$, given the choice of the 4d $\CN=1$ $R$-symmetry, the $SU(3)_F$ and $U(1)_R$ holonomies combine into the $U(3)$ flat connection with eigenvalues
\be\label{def tnuj}
\tilde \nu_j = (1-r_j)\nu_R -\nu_j~, \qquad\qquad \sum_{j=1}^3 \tilde\nu_j= \nu_R~,
\ee
where $r_j$ is the $U(1)_R$ charge of $\Phi_j$, with $\sum_j r_j=2$ as required by the 4d $\CN=1$ superpotential. Along $\Sigma_g$, we have a principal $U(3)$ bundle $P$, and the topological $A$-twist~\eqref{eq: twist} corresponds to identifying the $U(1)_R$ line bundle $L_R$ with the spin bundle $\sqrt{K}$:
\be\label{Atiwst P}
L_R \equiv \det P \cong \sqrt{K}~,
\ee
which requires a choice of spin structure on $\Sigma_g$. Recall that $K$ is the canonical line bundle and that $c_1(K)= 2g-2$. For our purposes, it is enough to consider the abelianisation of $P$, as:
\be\label{P as split bundle}
P\cong \oplus_{j=1}^3 \tilde L_j~,\qquad   \qquad
c_1(\tilde L_j) = \mathfrak{p}_j \in \Z~,
\ee
so that the $A$-twist~\eqref{Atiwst P} is equivalent to the condition
\be
\sum_{j=1}^3  \mathfrak{p}_j = g-1~.
\ee
We parameterise the global symmetry fluxes as
\be\label{pj def}
\mathfrak{p}_j = (1- r_j)(g-1) - \n_j~, \qquad \text{with} \qquad \sum_{j=1}^3 r_j=2~, \quad  \sum_{j=1}^{3}\n_j =0~,
\ee
in parallel with~\eqref{def tnuj}, where the integers $\n_j$ are the $SU(3)_F$ fluxes as defined previously. The chirals $\Phi_j$ are then sections of non-trivial line bundles,
\be
\Phi_j \in \Gamma(\tilde L_j^{-1} \otimes L_R \cong L_R^{r_j}\otimes L_j)~,
\ee
where $\oplus_{j=1}^3 L_j$ is the abelianised $SU(3)_F$ bundle, with $c_1(L_j)=\n_j$. In the $A$-twist gauge, $\nu_R=0$, the $R$-charges therefore enter only through the fluxes $\mathfrak{p}_j$. Note that $\mathfrak{p}_j$ is minus the index of the $\bar\partial$ operator acting on (each component of) $\Phi_j$; this interpretation will be useful in section~\ref{subsec: anomalies modularity}.

\medskip
\noindent
{\bf Integrality condition.}  Since the $\n_j$ are integers, the integrality of $\mathfrak{p}_j$ requires
\be
r_j(g-1) \in \Z~.
\ee
In particular, the superconformal $R$-charges $r_j={2\ov 3}$ can only be used at genus $g= 1+3n$ ($n\in \Z_{\geq 0}$), or else in the presence of a non-trivial fibration of $T^2$ over $\Sigma_g$~\cite{Closset:2017bse}, to which we come back in section~\ref{S1Mgp}. For future reference, we also introduce
\be\label{def Deltaj}
\Delta_j\equiv\nu_R-\tilde\nu_j=\nu_j+r_j\nu_R~,\qquad \sum_{j=1}^3\Delta_j=2\nu_R~,
\ee
which parameterise the continuous choice of $R$-charges in the superconformal index on $S^3\times S^1$, when computed in the physical gauge $\nu_R=\tau$~\cite{Closset:2017bse}.

\subsubsection{Four-dimensional 't Hooft anomalies}\label{subsec: SU2 anomalies}
In its 4d $\CN=1$ formulation, our theory has the manifest global symmetry $U(3)\times \Z_2^{(1)}$, where $\Z_2^{(1)}$ is the electric one-form symmetry associated with the centre of the $SU(2)$ gauge group. The $U(3)$ background flux~\eqref{pj def} breaks $U(3)$ to the commutant of the flux: $U(3)$ itself if $\mathfrak{p}_1=\mathfrak{p}_2=\mathfrak{p}_3$, $U(2)\times U(1)$ if two of the fluxes are equal, and the maximal torus $U(1)^3$ otherwise.

\medskip
\noindent {\bf $U(3)$ anomalies.} As in any quantum field theory, 't Hooft anomalies further characterise the theory. For the abelianised background~\eqref{P as split bundle}, characterised by the fluxes~\eqref{pj def} and the holonomies~\eqref{def tnuj}, the cubic $U(3)$ 't Hooft anomalies are encoded in the anomaly polynomial~\cite{Closset:2017bse}:
\be\label{anomaly polynomial}
\CP\equiv {1\ov 6}\tilde \CA^{ijk} \tilde{\nu}_i \tilde{\nu}_j \tilde{\nu}_k = {3\ov 2}\Delta_1 \Delta_2 \Delta_3~,
\ee
with $\Delta_j$ as in~\eqref{def Deltaj}, where the gaugini and the fermions in $\Phi_j$ have $U(3)$ fugacities $\nu_R$ and $-\t\nu_j$, respectively. Expanding in terms of the $SU(3)_F\times U(1)_R$ fugacities, we have
\be
\CP(\nu,\nu_R)={1\ov 6}\Big[\CA^{ijk}\nu_i \nu_j\nu_k +3\CA^{ij R}\nu_i \nu_j \nu_R+3\CA^{i RR}\nu_i\nu_R^2+\CA^{RRR}\nu_R^3\Big]~,
\ee
with the cubic anomalies
\bea
&\CA^{ijk}\nu_i\nu_j\nu_k=3\sum_{j=1}^3\nu_j^3=9\,\nu_1\nu_2\nu_3~,\qquad
&&\CA^{ijR}\nu_i\nu_j=3\sum_{j=1}^3(r_j-1)\nu_j^2~,\\
&\CA^{iRR}\nu_i=3\sum_{j=1}^3(r_j-1)^2\nu_j~,\qquad
&&\CA^{RRR}=3\Big[1+\sum_{j=1}^3(r_j-1)^3\Big]=9\,r_1r_2r_3~.
\eea
 We also have the quadratic `pseudo-anomalies'
\be
\CA^{ij}\nu_i\nu_j =3\sum_{j=1}^3\nu_j^2~,
\qquad
\CA^{iR}\nu_i =3\sum_{j=1}^3(r_j-1)\nu_j~, \qquad
\CA^{RR}= 3\Big[1+\sum_{j=1}^3 (r_j-1)^2\Big]~,
\ee
which only affect the overall signs of the $A$-model operators~\cite{Closset:2017bse}. The linear (flavour- and $R$-gravitational) 't Hooft anomalies vanish: $\CA^i=0$ because $SU(3)_F$ is simple, and $\CA^R=\Tr(R)=0$ because $\sum_j r_j=2$.%
\footnote{In particular, for the superconformal $R$-charges $r_j={2\ov 3}$, this is the relation $a=c$ between the conformal anomalies, as implied by 4d $\CN=4$ supersymmetry~\cite{Anselmi:1997am,Anselmi:1997ys}.}
These anomalies determine how the partition functions transform under large gauge transformations of the background and under the modular transformations of $T^2$, as we discuss in section~\ref{subsec: anomalies modularity}.

\medskip
\noindent {\bf One-form symmetry and the $\theta$-angle.} The electric one-form symmetry $\Z_2^{(1)}$ --- that is, the centre symmetry of the $SU(2)$ gauge theory --- is non-anomalous, hence it can be gauged. A background gauge field
\be\label{B 4d}
B\in H^2(\CM_4,\Z_2)
\ee
on the four-manifold $\CM_4$ restricts the gauge bundle to be an $SO(3)$ bundle with fixed second Stiefel--Whitney class $w_2=B$, which carries the minimal $SO(3)$ flux through every two-cycle $S$ with $\int_S B\neq 0$. Equivalently, one inserts the $\Z_2^{(1)}$ topological surface operator $\CU(\CC)$ along the two-cycle $\CC$ Poincar\'e dual to $B$:
\be\label{Z of B}
Z_{\CM_4}[B] = \langle \CU(\CC) \rangle_{\CM_4}~.
\ee
Gauging $\Z_2^{(1)}$ corresponds to summing over all such insertions, as we will discuss in section~\ref{sec: SO3}. The one-form symmetry has no mixed anomaly with $SU(4)_R$, nor with $U(3)$, but it has a mixed anomaly with the $2\pi$-periodicity of the $\theta$-angle~\cite{Gaiotto:2017yup,Cordova:2019jnf}:%
\footnote{Note that every $\CM_4$ in this paper is a spin four-manifold, which implies that $\int_{\CM_4} \mathfrak{P}(B)\in2\Z$.}
\be\label{theta anomaly}
Z[\theta+2\pi; B]=(-1)^{{1 \ov 2}\int_{\CM_4} \mathfrak{P}(B)}\,Z[\theta;B]~,
\ee
where $\mathfrak{P}(B)$ denotes the Pontryagin square of $B$. This reflects the fact that the instanton number of an $SO(3)$ bundle with $w_2=B$ is valued in $-\frac14\int\mathfrak{P}(B)+\Z$. Since the 4d $A$-model is actually independent of the 4d gauge coupling, including the $\theta$-angle~\cite{Closset:2013vra, Closset:2017bse}, the anomaly~\eqref{theta anomaly} gives us selection rules for the $SU(2)$ observables --- we spell this out in the two-dimensional $A$-model language below.

%%%%%%%%%%%
\subsubsection{Global symmetries in the 2d description}
\label{sec: Global symmetries in the 2d description}
\begin{figure}[t]
  \centering
  \begin{subfigure}{0.48\textwidth}
    \centering
    % --- figure: 1form_fig (inline TikZ)
{\resizebox{\linewidth}{!}{%
\begin{tikzpicture}[baseline=(current bounding box.center)]

% -------------------------
% T^2 (carrying the defect)
% -------------------------
\begin{scope}[scale=0.7]
  % Fill outer surface
  \fill[red!25, smooth] (0,1) to[out=30,in=150] (2,1) to[out=-30,in=30] (2,-1)
    to[out=210,in=-30] (0,-1) to[out=150,in=-150] (0,1);
  % White out hole
  \fill[white] (0.5,0) .. controls (0.8,-0.25) and (1.2,-0.25) .. (1.5,0)
                       .. controls (1.2, 0.20) and (0.8, 0.20) .. (0.5,0);
  % Outline
  \draw[thick,smooth] (0,1) to[out=30,in=150] (2,1) to[out=-30,in=30] (2,-1)
    to[out=210,in=-30] (0,-1) to[out=150,in=-150] (0,1);
  \draw[thick,smooth] (0.4,0.1) .. controls (0.8,-0.25) and (1.2,-0.25) .. (1.6,0.1);
  \draw[thick,smooth] (0.5,0)   .. controls (0.8, 0.20) and (1.2, 0.20) .. (1.5,0);
\end{scope}
\node at (0.7,-1.15) {$T^2$};

% product symbol
\node at (2.25,0) {$\times$};

% -------------------------
% Genus-2 base surface
% -------------------------
\begin{scope}[shift={(3.0,0)}, scale=0.7]
  \draw[thick,smooth] (0,1) to[out=30,in=150] (2,1) to[out=-30,in=210] (3,1)
    to[out=30,in=150] (5,1) to[out=-30,in=30] (5,-1)
    to[out=210,in=-30] (3,-1) to[out=150,in=30] (2,-1)
    to[out=210,in=-30] (0,-1) to[out=150,in=-150] (0,1);
  \draw[thick,smooth] (0.4,0.1) .. controls (0.8,-0.25) and (1.2,-0.25) .. (1.6,0.1);
  \draw[thick,smooth] (0.5,0)   .. controls (0.8, 0.20) and (1.2, 0.20) .. (1.5,0);
  \draw[thick,smooth] (3.4,0.1) .. controls (3.8,-0.25) and (4.2,-0.25) .. (4.6,0.1);
  \draw[thick,smooth] (3.5,0)   .. controls (3.8, 0.20) and (4.2, 0.20) .. (4.5,0);
  % Point where the defect sits on Sigma_g
  \fill[red] (2.5,0.3) circle (2.5pt);
  \node[red,below] at (2.5,0.2) {$\Pi_{(1)}$};
\end{scope}
\node at (4.75,-1.15) {$\Sigma_g$};

\end{tikzpicture}%
}}
    \caption{The operator $\Pi_{(1)}$, supported on $T^2$ and at a point on $\Sigma_g$.}
    \label{fig:defect_T2}
  \end{subfigure}%
  \hfill
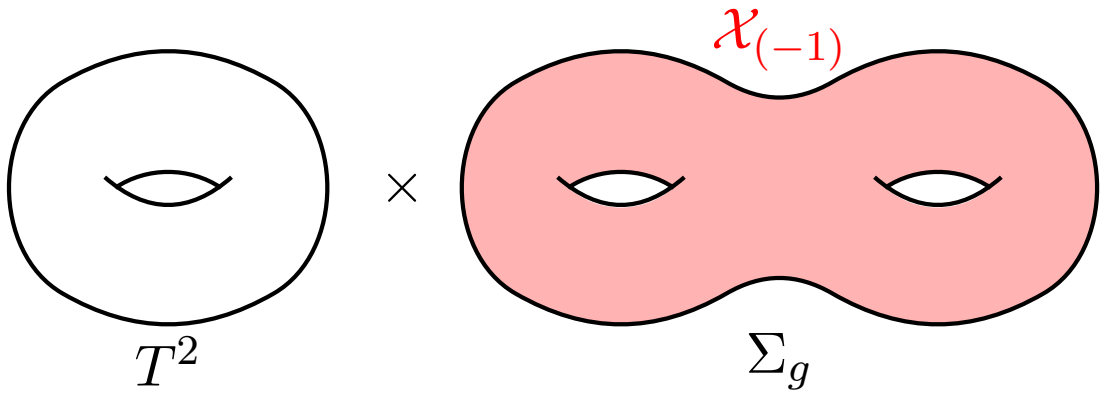
  \begin{subfigure}{0.48\textwidth}
    \centering
    % --- figure: m1form_fig (inline TikZ)
{\resizebox{\linewidth}{!}{%
\begin{tikzpicture}[baseline=(current bounding box.center)]

% -------------------------
% T^2
% -------------------------
\begin{scope}[scale=0.7]
  \draw[thick,smooth] (0,1) to[out=30,in=150] (2,1) to[out=-30,in=30] (2,-1)
    to[out=210,in=-30] (0,-1) to[out=150,in=-150] (0,1);
  \draw[thick,smooth] (0.4,0.1) .. controls (0.8,-0.25) and (1.2,-0.25) .. (1.6,0.1);
  \draw[thick,smooth] (0.5,0)   .. controls (0.8, 0.20) and (1.2, 0.20) .. (1.5,0);
\end{scope}
\node at (0.7,-1.15) {$T^2$};

% product symbol
\node at (2.25,0) {$\times$};

% -------------------------
% Genus-2 surface (carrying the defect)
% -------------------------
\begin{scope}[shift={(3.0,0)}, scale=0.7]
  % Fill outer surface
  \fill[red!30, smooth] (0,1) to[out=30,in=150] (2,1) to[out=-30,in=210] (3,1)
    to[out=30,in=150] (5,1) to[out=-30,in=30] (5,-1)
    to[out=210,in=-30] (3,-1) to[out=150,in=30] (2,-1)
    to[out=210,in=-30] (0,-1) to[out=150,in=-150] (0,1);
  % White out holes
  \fill[white] (0.5,0) .. controls (0.8,-0.25) and (1.2,-0.25) .. (1.5,0)
                       .. controls (1.2, 0.20) and (0.8, 0.20) .. (0.5,0);
  \fill[white] (3.5,0) .. controls (3.8,-0.25) and (4.2,-0.25) .. (4.5,0)
                       .. controls (4.2, 0.20) and (3.8, 0.20) .. (3.5,0);
  % Outline on top
  \draw[thick,smooth] (0,1) to[out=30,in=150] (2,1) to[out=-30,in=210] (3,1)
    to[out=30,in=150] (5,1) to[out=-30,in=30] (5,-1)
    to[out=210,in=-30] (3,-1) to[out=150,in=30] (2,-1)
    to[out=210,in=-30] (0,-1) to[out=150,in=-150] (0,1);
  \draw[thick,smooth] (0.4,0.1) .. controls (0.8,-0.25) and (1.2,-0.25) .. (1.6,0.1);
  \draw[thick,smooth] (0.5,0)   .. controls (0.8, 0.20) and (1.2, 0.20) .. (1.5,0);
  \draw[thick,smooth] (3.4,0.1) .. controls (3.8,-0.25) and (4.2,-0.25) .. (4.6,0.1);
  \draw[thick,smooth] (3.5,0)   .. controls (3.8, 0.20) and (4.2, 0.20) .. (4.5,0);
  % Defect label
  \node[red] at (2.5,1.4) {$\mathcal{X}_{(-1)}$};
\end{scope}
\node at (4.75,-1.15) {$\Sigma_g$};

\end{tikzpicture}%
}}
    \caption{The operator $\CX_{(-1)}$, supported on $\Sigma_g$ and at a point on $T^2$.}
    \label{fig:defect_Sigma}
  \end{subfigure}\\[1ex]
  \begin{subfigure}{0.48\textwidth}
    \centering
    % --- figure: 0formA_fig (inline TikZ)
{\resizebox{\linewidth}{!}{%
\begin{tikzpicture}[baseline=(current bounding box.center)]

% -------------------------
% T^2
% -------------------------
\begin{scope}[scale=0.7]
  \draw[thick,smooth] (0,1) to[out=30,in=150] (2,1) to[out=-30,in=30] (2,-1)
    to[out=210,in=-30] (0,-1) to[out=150,in=-150] (0,1);
  \draw[thick,smooth] (0.4,0.1) .. controls (0.8,-0.25) and (1.2,-0.25) .. (1.6,0.1);
  \draw[thick,smooth] (0.5,0)   .. controls (0.8, 0.20) and (1.2, 0.20) .. (1.5,0);
  % Red A-cycle on T^2 (through the tube)
  \draw[thick,red] (1.0,-0.162) arc(270:90:0.3 and -0.565);
  \draw[thick,red,dashed] (1.0,-0.162) arc(270:450:0.3 and -0.565);
  \node[red] at (1.42,-0.72) {\scriptsize $A$};
\end{scope}
\node at (0.7,-1.15) {$T^2$};

% product symbol
\node at (2.25,0) {$\times$};

% -------------------------
% Base surface
% -------------------------
\begin{scope}[shift={(3.0,0)}, scale=0.7]
  \draw[thick,smooth] (0,1) to[out=30,in=150] (2,1) to[out=-30,in=210] (3,1)
    to[out=30,in=150] (5,1) to[out=-30,in=30] (5,-1)
    to[out=210,in=-30] (3,-1) to[out=150,in=30] (2,-1)
    to[out=210,in=-30] (0,-1) to[out=150,in=-150] (0,1);
  % Holes
  \draw[thick,smooth] (0.4,0.1) .. controls (0.8,-0.25) and (1.2,-0.25) .. (1.6,0.1);
  \draw[thick,smooth] (0.5,0)   .. controls (0.8, 0.20) and (1.2, 0.20) .. (1.5,0);
  \draw[thick,smooth] (3.4,0.1) .. controls (3.8,-0.25) and (4.2,-0.25) .. (4.6,0.1);
  \draw[thick,smooth] (3.5,0)   .. controls (3.8, 0.20) and (4.2, 0.20) .. (4.5,0);
  % Red curve ell on Sigma_g
  \draw[thick,red] (1.0,-0.162) arc(270:90:0.3 and -0.565);
  \draw[thick,red,dashed] (1.0,-0.162) arc(270:450:0.3 and -0.565);
  \node[red] at (0.28,-0.7) {$\mathcal{U}_{(0)}$};
\end{scope}
\node at (4.75,-1.15) {$\Sigma_g$};

\end{tikzpicture}%
}}
    \caption{The operator $\CU_{(0)}$, supported on the $A$-cycle of $T^2$ times a closed curve on $\Sigma_g$.}
    \label{fig:defect_A}
  \end{subfigure}%
  \hfill
  \begin{subfigure}{0.48\textwidth}
    \centering
    % --- figure: 0formB_fig (inline TikZ)
{\resizebox{\linewidth}{!}{%
\begin{tikzpicture}[baseline=(current bounding box.center)]

% -------------------------
% T^2
% -------------------------
\begin{scope}[scale=0.7]
  \draw[thick,smooth] (0,1) to[out=30,in=150] (2,1) to[out=-30,in=30] (2,-1)
    to[out=210,in=-30] (0,-1) to[out=150,in=-150] (0,1);
  \draw[thick,smooth] (0.4,0.1) .. controls (0.8,-0.25) and (1.2,-0.25) .. (1.6,0.1);
  \draw[thick,smooth] (0.5,0)   .. controls (0.8, 0.20) and (1.2, 0.20) .. (1.5,0);
  % Red B-cycle on T^2 (around the hole)
  \draw[thick,red] (0.1,0) arc(180:-180:0.9 and 0.6);
  \node[red] at (1.0,0.8) {\scriptsize $B$};
\end{scope}
\node at (0.7,-1.15) {$T^2$};

% product symbol
\node at (2.25,0) {$\times$};

% -------------------------
% Base surface
% -------------------------
\begin{scope}[shift={(3.0,0)}, scale=0.7]
  \draw[thick,smooth] (0,1) to[out=30,in=150] (2,1) to[out=-30,in=210] (3,1)
    to[out=30,in=150] (5,1) to[out=-30,in=30] (5,-1)
    to[out=210,in=-30] (3,-1) to[out=150,in=30] (2,-1)
    to[out=210,in=-30] (0,-1) to[out=150,in=-150] (0,1);
  % Holes
  \draw[thick,smooth] (0.4,0.1) .. controls (0.8,-0.25) and (1.2,-0.25) .. (1.6,0.1);
  \draw[thick,smooth] (0.5,0)   .. controls (0.8, 0.20) and (1.2, 0.20) .. (1.5,0);
  \draw[thick,smooth] (3.4,0.1) .. controls (3.8,-0.25) and (4.2,-0.25) .. (4.6,0.1);
  \draw[thick,smooth] (3.5,0)   .. controls (3.8, 0.20) and (4.2, 0.20) .. (4.5,0);
  % Red curve ell on Sigma_g
  \draw[thick,red] (1.0,-0.162) arc(270:90:0.3 and -0.565);
  \draw[thick,red,dashed] (1.0,-0.162) arc(270:450:0.3 and -0.565);
  \node[red] at (0.3,-0.75) {$\mathcal{V}_{(0)}$};
\end{scope}
\node at (4.75,-1.15) {$\Sigma_g$};

\end{tikzpicture}%
}}
    \caption{The operator $\CV_{(0)}$, supported on the $B$-cycle of $T^2$ times a closed curve on $\Sigma_g$.}
    \label{fig:defect_B}
  \end{subfigure}%
  \caption{Topological surface operators on $T^2\times\Sigma_g$ for the four-dimensional electric one-form symmetry $\Z_2^{(1)}$. The operators $\CU_{(0)}$ and $\CV_{(0)}$ wrap the $A$- and $B$-cycle of $T^2$, respectively (red curves on $T^2$), times a closed curve $\ell\subset\Sigma_g$, and they act on the gauge holonomy along the dual cycle.}
  \label{fig:defects}
\end{figure}

When considering the 4d theory on $\CM_4=T^2\times\Sigma_g$ as a 2d $\CN=(2,2)$ KK theory on $\Sigma_g$, it is useful to also recast its global symmetries in two-dimensional language. The topological surface operator $\CU$ generating the four-dimensional one-form symmetry $\Z_2^{(1)}$ can wrap the various two-cycles of $T^2\times\Sigma_g$, as illustrated in figure~\ref{fig:defects}, which gives us the following higher-form symmetries on $\Sigma_g$:
\be\label{2d symmetries}
\Gamma^{(1)}\cong \Z_2~, \qquad\quad \Gamma^{(0)} \cong \Z_2 \times \Z_2~, \qquad\quad
\Gamma^{(-1)} \cong \Z_2~.
\ee
We denote the corresponding topological operators on $\Sigma_g$ by
\bea\label{2d top ops}
&\Pi_{(1)}\equiv \CU\big(T^2\times\{w\}\big)~,\qquad
&&\CU_{(0)}(\ell)\equiv \CU\big(S^1_A\times \ell\big)~,\\
&\CX_{(-1)}\equiv \CU\big(\{z\}\times \Sigma_g\big)~,\qquad
&&\CV_{(0)}(\ell)\equiv\CU\big(S^1_B\times \ell\big)~,
\eea
for $w\in\Sigma_g$ a point, $\ell\subset\Sigma_g$ a closed curve, and $z\in T^2$ a point, and we usually suppress the cycle from the notation unless it is needed. Let us now explain the action of these symmetry operators on the $A$-model. 

\medskip
\noindent {\bf The one-form symmetry $\Gamma^{(1)}$.} The local operator $\Pi_{(1)}$ inserts the minimal $SO(3)$ flux through $\Sigma_g$, which does not lift to an $SU(2)$ flux. In the $A$-model, it is therefore the flux operator~\eqref{Pi def} with $\m=\half$, that is, $\Pi_{(1)}=\Pi(u)^{\half}$, whose explicit form is given in~\eqref{Pihalf def} below. In two dimensions, a one-form symmetry implies the decomposition of the theory into disjoint `universes'~\cite{Hellerman:2006zs,Sharpe:2022ene} --- for us, this means that $\Hilb_{T^3}$ splits into two superselection sectors. In the $A$-model, the Bethe vacua are eigenstates of $\Pi_{(1)}$,
\be\label{Pi1action on alpha}
\Pi_{(1)} \ket{\h u} = \varepsilon(\h u) \ket{\h u}~, \qquad \varepsilon(\h u)=\Pi^{\half}(\h u) \in \{+1, -1\}~,
\ee
and we denote by $\CS_{BE}^{\varepsilon=\pm1}$ the set of Bethe vacua in the universe $\varepsilon=\pm1$.

\begin{figure}[t]
  \centering
  % --- figure: 0form_cylinder_fig (inline TikZ)
{\resizebox{0.45\linewidth}{!}{%
\begin{tikzpicture}[baseline=(current bounding box.center)]

\begin{scope}[scale=0.7]
  % -------------------------
  % Cylinder S^1 x R inside Sigma_g (time runs to the right)
  % -------------------------
  % sides
  \draw[thick] (0,1) -- (5,1);
  \draw[thick] (0,-1) -- (5,-1);
  % right circle
  \draw[thick] (5,0) ellipse (0.3 and 1);
  % left circle (back half dashed)
  \draw[thick] (0,1) arc(90:270:0.3 and 1);
  \draw[thick,dashed] (0,-1) arc(-90:90:0.3 and 1);
  % Red line U^gamma_(0) wrapping the circle at fixed time
  \draw[thick,red] (2.5,1) arc(90:270:0.3 and 1);
  \draw[thick,red,dashed] (2.5,-1) arc(-90:90:0.3 and 1);
  \node[red,above] at (2.5,1.05) {$\mathcal{U}^\gamma_{(0)}$};
  % states
  \node[left] at (-0.4,0) {$|\hat u\rangle$};
  \node[right] at (5.4,0) {$|\hat u+\gamma\rangle$};
  % time direction
  \draw[->,thick] (0.5,-1.6) -- (4.5,-1.6);
  \node[below] at (2.5,-1.6) {$t$};
\end{scope}

\end{tikzpicture}%
}}
  \caption{A topological line $\CU^\gamma_{(0)}$ of $\Gamma^{(0)}$, wrapping the spatial circle of a cylinder in $\Sigma_g$, maps the Bethe state $\ket{\h u}$ to $\ket{\h u+\gamma}$, with $\gamma\in E[2]$ as in~\eqref{Gamma0 E2}. For instance, $\gamma=\half$ for $\CU_{(0)}$ and $\gamma=\frac\tau2$ for $\CV_{(0)}$.}
  \label{fig:U0_cylinder}
\end{figure}

\medskip
\noindent {\bf The zero-form symmetry $\Gamma^{(0)}$.} The topological lines $\CU_{(0)}$ and $\CV_{(0)}$ on $\Sigma_g$ generate $\Gamma^{(0)}\cong \Z_2 \times \Z_2$. The surface $S^1_A\times\ell$ intersects the $B$-cycle of $T^2$, hence $\CU_{(0)}$ flips the sign of the holonomy $V$ along that cycle, $V\rightarrow -V$, and similarly $\CV_{(0)}$ acts as $U\rightarrow -U$, where $U$ and $V$ are the holonomies~\eqref{UV diag}. In terms of the complexified holonomy~\eqref{eq: u def}, this reads (see~{\it e.g.}~\cite{Closset:2025lqt}):
\be\label{CU0 action on Ou}
\CU_{(0)}\, \CO(u) = \CO\Big(u +\half\Big)~, \qquad\qquad \CV_{(0)}\, \CO(u) = \CO\Big(u +{\tau \ov 2}\Big)~,
\ee
for any off-shell $A$-model operator $\CO(u)$. That is, $\Gamma^{(0)}$ shifts $u$ by half of the period of the cycle that the operator wraps. We may thus identify the 0-form symmetry group with the 2-torsion points of the elliptic curve $E_\tau^{(u)}$,
\be\label{Gamma0 E2}
\Gamma^{(0)}\cong E[2]  = \left\{0, \half, {\tau\ov 2}, {1+\tau\ov2}\right\}\subset E_\tau^{(u)}~,
\ee
as an abelian group, with $u=0$ the neutral element, and we write $\CO(u)\rightarrow\CO(u+\gamma)$ for the action of $\gamma\in\Gamma^{(0)}$. The symmetry $\Gamma^{(0)}$ is generally spontaneously broken in the Bethe vacua. Its action on the Bethe states can be studied by wrapping the topological line around the spatial circle of a cylinder, as in figure~\ref{fig:U0_cylinder}:
\be\label{Ugamma action ket}
\CU_{(0)} \ket{\h u} = \ket{\h u+\half}~,\qquad\qquad \CV_{(0)} \ket{\h u} = \ket{\h u+\frac\tau2}~.
\ee
The topological flux operator $\Pi^\half$ is invariant under the shifts~\eqref{CU0 action on Ou}, so that the zero-form symmetry preserves each universe.

\medskip
\noindent {\bf The $(-1)$-form symmetry $\Gamma^{(-1)}$.} The topological surface operator $\CX_{(-1)}$ fills $\Sigma_g$, hence it modifies the $A$-model on $\Sigma_g$ more dramatically. In four dimensions, it corresponds to a background gauge field $B$ with a non-trivial 't Hooft flux through $T^2$,
\be\label{k def}
\tflux \equiv\int_{T^2}B\in\Z_2~.
\ee
This agrees with the familiar interpretation of $(-1)$-form symmetries in terms of the parameter space of a theory, since the background zero-form gauge field $\tflux$ is a discrete parameter of the $A$-model. 
For $\tflux=1$, the gauge bundle restricted to $T^2$ is an $SO(3)$ bundle that does not lift to $SU(2)$. Then the holonomies $U, V\in SO(3)$ commute, but their lifts $\t U$, $\t V$ to $SU(2)$ anticommute~\cite{tHooft:1979rtg}, 
$\t U\t V=(-1)^{\tflux}\,\t V\t U$, 
so that they cannot be simultaneously diagonalised as in~\eqref{UV diag}. Up to conjugation, the unique such pair is~\cite{Witten:1997bs,Schweigert:1996tg,Borel:1999bx}:
\be\label{thooft flux tU tV}
\t U= i\sigma_1~,\qquad  \t V= i\sigma_3~.
\ee
In the $\tflux=1$ sector, there is no continuous Coulomb branch at all. From the two-dimensional perspective, the insertion of $\CX_{(-1)}$ therefore gives us a distinct $A$-model: while the $A$-model at $\tflux=0$ is governed by the elliptic Bethe equation~\eqref{Bethe equation}, the $A$-model with $\CX_{(-1)}$ inserted is a $\Z_2$ discrete gauge theory with two vacua, as we will see in section~\ref{subsec: SU2 Bethe vacua}.

\medskip
\noindent {\bf Background gauge fields in 2d.} The 4d background gauge field~\eqref{B 4d} decomposes into background gauge fields for the 2d symmetries~\eqref{2d symmetries} according to:
\bea\label{b fields}
&b_1 \in H^2(\Sigma_g,\Z_2)\cong\Z_2~,\qquad &&
b_0=(b_0^A, b_0^B) \in H^1(\Sigma_g,\Z_2)^{\oplus 2}\cong \Z_2^{4g}~,\\
&b_{-1} \in H^0(\Sigma_g,\Z_2)\cong\Z_2~.
\eea
These are Poincar\'e dual to the insertions of $\Pi_{(1)}$, of $\CU_{(0)}$ and $\CV_{(0)}$, and of $\CX_{(-1)}$, respectively. In later sections, we use the explicit components
\be\label{b components}
b_1=\sflux~,\qquad b_0^A=\bm\delta_A~,\qquad b_0^B=\bm\delta_B~,\qquad b_{-1}=\tflux~,
\ee
where $\bm\delta_A=(\delta_{A,i})$ and $\bm\delta_B=(\delta_{B,i})$ are the components of $b_0^A$ and $b_0^B$ in a basis $\{\ell_i\}_{i=1}^{2g}$ of $H_1(\Sigma_g,\Z_2)$, namely
\be\label{bold U V}
\bm{\CU}^{\bm{\delta}_A}_{(0)} \equiv \prod_{i=1}^{2g} \CU_{(0)}(\ell_i)^{\delta_{A,i}}~, \qquad
\bm{\CV}^{\bm{\delta}_B}_{(0)} \equiv \prod_{i=1}^{2g} \CV_{(0)}(\ell_i)^{\delta_{B,i}}~,
\ee
so that the $SU(2)$ partition function in the presence of the generic background $B$ is the correlation function
\be\label{ZB 2d}
Z_{T^2\times \Sigma_g}[B]=\Big\langle \Pi_{(1)}^\sflux\,\bm{\CU}_{(0)}^{\bm{\delta}_A}\,\bm{\CV}_{(0)}^{\bm{\delta}_B}\,\CX_{(-1)}^\tflux\Big\rangle_{\Sigma_g}~,
\ee
with a generic insertion of topological defects for the four-dimensional one-form symmetry. Here and below, $\langle\cdots\rangle_{\Sigma_g}$ denotes the $A$-model correlator on $\Sigma_g$, that is, the 4d correlator on $T^2\times\Sigma_g$; similarly, $\langle\cdots\rangle_{\CM_{g,p}}$ will denote the correlator on $S^1\times\CM_{g,p}$. We will compute~\eqref{ZB 2d} explicitly in section~\ref{T2Sg}, see in particular~\eqref{UV blocks} and~\eqref{XUV blocks}.

\medskip
\noindent {\bf Selection rule for $B$ insertions.} On $T^2\times\Sigma_g$, the anomaly~\eqref{theta anomaly} reduces to
\be\label{P reduced}
{1\ov 2}\int_{T^2\times\Sigma_g}\mathfrak{P}(B)= b_{-1}\, b_1+\int_{\Sigma_g} b_0^A\cup b_0^B
= \tflux\,\sflux+\bm\delta_A\cdot\bm\delta_B \mod 2~,
\ee
where $\bm\delta_A\cdot\bm\delta_B\equiv\sum_{i,j}\delta_{A,i}\,(\ell_i\cdot\ell_j)\,\delta_{B,j}$ is the mod-2 intersection pairing on $\Sigma_g$. Since the $A$-model is independent of the instanton $\theta$-angle, the anomaly implies the selection rule
\be\label{selection rule}
Z_{T^2\times \Sigma_g}[B]=0\qquad \text{if}\qquad \tflux\,\sflux+\bm\delta_A\cdot\bm\delta_B=1 \mod 2~,
\ee
which we will verify explicitly in section~\ref{T2Sg}. For instance, in the absence of 't Hooft flux, the insertion of $\CU_{(0)}$ and $\CV_{(0)}$ along two curves on $\Sigma_g$ that intersect once gives a vanishing correlation function, while for $\tflux=1$ the insertion of $\Pi_{(1)}$ alone does. The selection rule has an important consequence for the gauging of $\Z_2^{(1)}$. The two 4d $SO(3)$ theories, $SO(3)_+$ and $SO(3)_-$, differ by a discrete $\theta$-angle, which weighs each background in the sum over $B$ by $1$ and by $(-1)^{\frac12\int\mathfrak{P}(B)}$, respectively~\cite{Aharony:2013hda}. By~\eqref{selection rule}, this weighting is effectively trivial, so that the $A$-models of $SO(3)_+$ and $SO(3)_-$ on $T^2\times\Sigma_g$ are identical. We will come back to this point in section~\ref{sec: SO3}. 

\medskip
\noindent {\bf Continuous symmetries.} Finally, the $U(3)\cong (SU(3)_F\times U(1)_R)/\Z_3$ symmetry survives both as an ordinary 0-form symmetry of the $A$-model and as a pair of `$(-1)$-form symmetries', corresponding to codimension-one topological operators transverse to the $A$- and $B$-cycles of $T^2$. These $(-1)$-form symmetries simply correspond to our freedom of varying the flavour holonomies $\nu_j$, which enter the $A$-model as parameters, the $U(1)_R$ holonomy $\nu_R$ being quantised in order to preserve supersymmetry. The $U(3)$ 't Hooft anomalies of section~\ref{subsec: SU2 anomalies} do not give rise to further selection rules; instead, they determine how the $A$-model observables transform under the large gauge transformations $\nu_j\rightarrow\nu_j+1$ and $\nu_j\rightarrow\nu_j+\tau$, as we discuss in section~\ref{subsec: anomalies modularity}.

\subsection{The elliptic Bethe vacua of \texorpdfstring{$SU(2)$}{SU(2)} \texorpdfstring{$\mathcal{N}=4$}{N=4} SYM}\label{subsec: SU2 Bethe vacua}
Let us now turn to analysing the Bethe equations of the 4d $\CN=4$ SYM theory with gauge group $SU(2)$. It will be important to study the properties of the Bethe vacua under the global symmetries discussed above.

\medskip
\noindent
{\bf Elliptic Bethe equations.} Since the $SU(2)$ gauge group has rank 1, the Bethe vacua~\eqref{Bethe equation} are determined by a single elliptic Bethe equation on $E_\tau^{(u)}$, which reads:
\begin{equation}\label{EBE SU2}
  \Pi(u) \equiv  \prod_{j=1}^{3}\frac{ \theta_1(-2u +\nu_j)^2}{\theta_1(2u+\nu_j)^2} = 1~.
\end{equation}
One can easily check that the gauge flux operator is elliptic in $u$, while $\Pi(-u)=  \Pi(u)^{-1}$ so that the EBE itself is Weyl invariant.  

The Bethe states $\ket{\h u}$ correspond to the complete Weyl-group orbits $\{\h u,-\h u\}\subset E_\tau^{(u)}$ of solutions. 
While the Bethe equation~\eqref{EBE SU2} has been well studied~\cite{Closset:2017bse,Hong:2018viz,Benini:2021ano}, it will still be instructive to solve it explicitly in full detail. First of all, one should ask how many solutions we have, and hence what is the number of Bethe vacua for $SU(2)$ SYM. Since the number of Bethe vacua is also the Witten index --- the $T^4$ partition function with $SU(3)_F$ holonomies --- one expects that it agrees with other ways to compute the Witten index using other convenient regulators that lift the $\CN=4$ moduli space.

\medskip
\noindent {\bf The $\CN=1^*$ Witten index.}  
To compute the Witten index, consider the 4d $\CN=1^*$ superpotential deformation of the SYM theory, 
$W= W_{\CN=4} + m \sum_{j=1}^3 \Tr(\Phi_j^2)$. 
The solutions to the $F$-term equations famously correspond to the nilpotent orbits of $\mathfrak{sl}(2,\C)$. The trivial orbit corresponds to simply integrating out the chiral multiplets, leaving us with an unbroken 4d $\CN=1$ $SU(2)$ which has two massive vacua in $\R^4$ and on $T^4$ as well. 
The non-trivial nilpotent orbit breaks $SU(2)$ to its $\Z_2$ centre, which gives us a $\Z_2$ gauge theory on $\R\times T^3$, whose Witten index is $2^3=8$. Hence, in total, the Witten index is ${\bf I}_W=10$.%
\footnote{More generally, we may consider the low-energy description of the 4d $\CN=1^\ast$ theory as a TQFT on $\Sigma_g\times T^2$, which gives us the partition function $Z_{\Sigma_g\times T^2} = 2 + 2^{2g+1}$. This is not a limit of the topologically twisted index that we consider in this paper, as the $\CN=1^*$ deformation explicitly breaks the $U(1)_R$ symmetry. For $g=1$, the twisting does not matter, hence we must obtain the same answer as in the 4d $A$-model.}
See~{\it e.g.}~\cite{Pei:2026lnl} for a recent discussion in a distinct but related context.

\medskip
\noindent {\bf The $\Gamma^{(1)}$ sectors: easy and hard Bethe vacua.} Since~\eqref{EBE SU2} is a perfect square, we can write it as two elliptic Bethe equations:
\be\label{Pihalf def}
\Pi^{\half}(u) \equiv \prod_{j=1}^{3}\frac{ \theta_1(2u -\nu_j)}{\theta_1(2u+\nu_j)} = \varepsilon~,
\ee
for $\varepsilon=\pm 1$. Here, $\Pi^{\half}(u)=\exp\big(\pi i\,\partial_u\CW\big)$ is the flux operator~\eqref{Pi def} with $\m=\half$. It is unambiguously defined, because each $\log\theta$ in $\partial_u\CW$ comes with an even coefficient; the sign in~\eqref{Pihalf def} includes the $W$-boson factor $\theta(-2u)/\theta(2u)=-1$. Since $\Pi^{\half}(\hat u) = \varepsilon$ on any Bethe solution, it can be identified with an off-shell realisation of the topological operator $\Pi_{(1)}$ discussed around~\eqref{Pi1action on alpha}. Under the Weyl reflection, $\Pi^{\half}$ is mapped to its inverse, so that $\half\big(\Pi^{\half}+\Pi^{-\half}\big)$ is a Weyl-invariant representative of $\Pi_{(1)}$ with the same values on the Bethe vacua. To solve these elliptic equations, we first note that they are really equations in $v=2u$, so we can view them first as equations on $E_\tau^{(v)}$, an elliptic curve isogenous to $E_\tau^{(u)}$, where the map
 \be\label{isog v to u}
\varphi\; : \; E_\tau^{(u)}\rightarrow E_\tau^{(v)}\,:\, u \mapsto v=2u
\ee
 is 4-to-1 and surjective. The Bethe equations then read:
\be\label{def sec spm}
s_\pm(v)\equiv  \prod_{j=1}^{3}\theta_1(-v +\nu_j) \pm   \prod_{j=1}^{3}\theta_1(v + \nu_j)=0~.
\ee
We see that $s_+$ and $s_-$ are even and odd in $v$, respectively, and that they are both sections of the same degree-3 line bundle over $E_\tau^{(v)}$ because they have the same quasi-periodicity under $v\sim v+1$ and $v\sim v+\tau$ (due to $\sum_{j=1}^3 \nu_j=0$).  Hence they have exactly three zeros each. The three zeros of $s_+$ are simply the non-zero half-periods \eqref{eq: half periods}:
\be\label{period sols sp}
s_+(\omega_a)=0~, \qquad \omega_2 = \half~, \; \omega_3 =  {1+ \tau\ov 2}~, \; \omega_4 = {\tau \ov 2}~.
\ee
Indeed, $s_+(v)$ has the same quasi-periodicities as $\theta_1(v)^3$, so that the ratio $s_+(v)/\theta_1(v)^3$ is an elliptic function, which is odd in $v$. Any odd elliptic function $f$ vanishes at the non-zero half-periods at which it is regular, since $f(\omega_a)=-f(-\omega_a)=-f(\omega_a)$ by periodicity under $v\rightarrow v+2\omega_a$. These $\nu$-independent solutions are the $SU(2)$ case of the solutions found in~\cite{Hong:2018viz}; see also \cite{Benini:2021ano}. 
On the other hand, $s_-$ has a trivial zero at $v=0$, and there remain two non-trivial solutions $v_\ast$ and $-v_\ast$ to the transcendental equation:
\be\label{hard bethe eq}
s_-(v_\ast) =  \prod_{j=1}^{3}\theta_1(-v_\ast +\nu_j) -  \prod_{j=1}^{3}\theta_1(v_\ast + \nu_j)=0~,
\ee
for generic values of $\nu_j$. Unlike the `easy' solutions~\eqref{period sols sp}, the `hard' solution $v_\ast$ depends non-trivially on the flavour fugacities $\nu_j$. Pulling back through the isogeny~\eqref{isog v to u}, the easy solutions give rise to twelve solutions to the Bethe equation $\Pi^{\half}=1$, namely:
\be\label{humn}
 \h u_{m,n} = \frac{m+n\tau}{4} \mod \Z+\Z \tau, \qquad \text{with } m, n \text{\ not both even.}
\ee
They form six distinct Weyl orbits, giving us six distinct Bethe vacua, which we dub the `easy' Bethe vacua.  Similarly, pulling back the three solutions $\{0, v_\ast, -v_\ast\}$ to $\Pi^{\half}=-1$ gives us another 12 solutions, but the four solutions $2u=0$, {\it i.e.}~the half-periods $E[2]\subset E_\tau^{(u)}$, correspond to holonomies that preserve the full $SU(2)$ gauge group, and hence should be discarded as Bethe vacua~\cite{Hori:2006dk}. There remain 8 solutions organised into full Weyl orbits, which gives us four Bethe vacua:  
\be\label{hard vac}
\Big\{\ket{\h u}\Big\}_{\text{hard}}=     \left\{\ket{{v_*\ov 2}}~,\, \ket{{v_*\ov 2}+\frac{1}{2}}~,\, \ket{{v_*\ov 2}+\frac{\tau}{2}}~,\,  \ket{{v_*\ov 2} +\frac{1+\tau}{2}}\,\right\}~.
\ee
We dub these four vacua the `hard' Bethe vacua, since they are obtained by solving the harder elliptic equation~\eqref{hard bethe eq}. In summary, adding up the two $\Gamma^{(1)}$ universes, we indeed find $6+4=10$ Bethe vacua, as expected.

\begin{figure}[t]
  \centering
  % --- figure: gamma0_orbit_actions_three_panels (inline TikZ)
{\resizebox{\linewidth}{!}{%
\definecolor{easy}{HTML}{AC386A}%
\definecolor{hard}{HTML}{66409B}%
\definecolor{frame}{HTML}{797181}%
\begin{tikzpicture}[
  easy point/.style={circle,fill=easy,draw=white,line width=.45pt,
    minimum size=6pt,inner sep=0pt},
  hard point/.style={diamond,fill=hard,draw=white,line width=.45pt,
    minimum size=7.2pt,inner sep=0pt},
  involution/.style={{Stealth[length=1.55mm,width=1.12mm]}-{Stealth[length=1.55mm,width=1.12mm]},
    line width=.8pt,line cap=round,shorten <=3pt,shorten >=3pt},
  pics/fixed loop/.style args={#1}{code={
    \draw[involution,easy,rotate=#1]
      (0pt,0pt) .. controls (5pt,6.5pt) and (15.5pt,10pt) .. (16pt,.6pt)
                .. controls (16.5pt,-8.5pt) and (6.5pt,-7.5pt) .. (0pt,0pt);
  }},
  bridge/.style={preaction={draw=white,-,line width=2.9pt}},
  vac label/.style={font=\small,inner sep=1.3pt,text=easy},
  corner/.style={font=\small,text=frame,inner sep=1pt}
]
\foreach \panel/\offset/\index/\shift/\oplabel in
    {A/0/2/{\tfrac12}/{\mathcal U_{(0)}},B/5.65/4/{\tfrac{\tau}{2}}/{\mathcal V_{(0)}},AB/11.3/3/{\tfrac{1+\tau}{2}}/{\mathcal U_{(0)}\mathcal V_{(0)}}}{
  \begin{scope}[xshift=\offset cm]
  \begin{scope}[x={(4.35cm,0cm)},y={(.62cm,3.72cm)}]
    \node at (.45,1.19)
      {$\oplabel\colon u\mapsto u+\omega_{\index}$};
    \node[font=\small,text=frame] at (.45,1.085) {$\omega_{\index}=\shift$};

    \draw[frame,line width=.55pt] (0,0)--(1,0)--(1,1)--(0,1)--cycle;
    \foreach \level in {.25,.5,.75}{
      \draw[frame!26,densely dashed,thin] (0,\level)--(1,\level);
      \draw[frame!26,densely dashed,thin] (\level,0)--(\level,1);
    }
    \node[corner,below left] at (0,0) {$0$};
    \node[corner,below right] at (1,0) {$1$};
    \node[corner,above left] at (0,1) {$\tau$};
    \node[corner,above right] at (1,1) {$1+\tau$};

    % Coordinates in the period basis (1,tau), with one representative per Weyl class.
    \coordinate (e10) at (.25,0);
    \coordinate (e12) at (.25,.5);
    \coordinate (e01) at (0,.25);
    \coordinate (e21) at (.5,.25);
    \coordinate (e11) at (.25,.25);
    \coordinate (e13) at (.25,.75);
    \coordinate (h0) at (.115,.125);
    \coordinate (hA) at (.615,.125);
    \coordinate (hB) at (.115,.625);
    \coordinate (hAB) at (.615,.625);

    \def\actionA{A}
    \def\actionB{B}
    \ifx\panel\actionA
      \draw[involution,hard] (h0)--(hA);
      \draw[involution,hard] (hB)--(hAB);
      \path (e10) pic {fixed loop=19};
      \path (e12) pic {fixed loop=19};
      \draw[involution,easy] (e01) .. controls (.13,.165) and (.39,.165) .. (e21);
      \draw[involution,easy,bridge] (e11) .. controls (.56,.38) and (.56,.64) .. (e13);
      \node[vac label,left=1pt] at (e12) {$\hat u_{1,2}$};
      \node[vac label,right=1pt] at (e21) {$\hat u_{2,1}$};
      \node[vac label,above left=1pt] at (e11) {$\hat u_{1,1}$};
    \else\ifx\panel\actionB
      \draw[involution,hard] (h0)--(hB);
      \draw[involution,hard] (hA)--(hAB);
      \path (e01) pic {fixed loop=148};
      \path (e21) pic {fixed loop=72};
      \draw[involution,easy] (e10) .. controls (.15,.13) and (.17,.35) .. (e12);
      \draw[involution,easy] (e11) .. controls (.46,.38) and (.46,.62) .. (e13);
      \node[vac label,above=1pt] at (e12) {$\hat u_{1,2}$};
      \node[vac label,below=1pt] at (e21) {$\hat u_{2,1}$};
      \node[vac label,below right=1pt] at (e11) {$\hat u_{1,1}$};
    \else
      \draw[involution,hard] (h0) .. controls (.36,.14) and (.54,.40) .. (hAB);
      \draw[involution,hard,bridge] (hA) .. controls (.78,.47) and (.42,.59) .. (hB);
      \draw[involution,easy] (e01) .. controls (.13,.17) and (.39,.17) .. (e21);
      \draw[involution,easy,bridge] (e10) .. controls (.12,.12) and (.09,.39) .. (e12);
      \path (e11) pic {fixed loop=19};
      \path (e13) pic {fixed loop=34};
      \node[vac label,above=1pt] at (e12) {$\hat u_{1,2}$};
      \node[vac label,below right=1pt] at (e21) {$\hat u_{2,1}$};
      \node[vac label,above=5pt,xshift=-1pt] at (e11) {$\hat u_{1,1}$};
    \fi\fi

    \foreach \name in {e10,e12,e01,e21,e11,e13}
      \node[easy point] at (\name) {};
    \foreach \name in {h0,hA,hB,hAB}
      \node[hard point] at (\name) {};
    \node[vac label,below=1pt] at (e10) {$\hat u_{1,0}$};
    \node[vac label,below left=1pt] at (e01) {$\hat u_{0,1}$};
    \node[vac label,above left=1pt] at (e13) {$\hat u_{1,3}$};
    \node[font=\small,text=hard,below left=1pt,inner sep=.5pt] at (h0)
      {$\tfrac{v_*}{2}$};
  \end{scope}
  \end{scope}
}

\node[easy point] at (3.6,-.75) {};
\node[anchor=west,font=\small] at (3.72,-.75) {Easy vacuum\quad $\Pi^{1/2}=+1$};
\node[hard point] at (8.4,-.75) {};
\node[anchor=west,font=\small] at (8.52,-.75) {Hard vacuum\quad $\Pi^{1/2}=-1$};
\end{tikzpicture}%
}}
  \caption{Action of the three non-trivial elements of $\Gamma^{(0)}$
    on the ten Bethe vacua. Pink circles denote easy vacua and
    purple diamonds denote hard vacua. Each non-trivial element of $\Gamma^{(0)}$
    fixes one easy pair and exchanges the vacua within each of the
    other two easy pairs.}
  \label{fig:gamma0-orbits}
\end{figure}
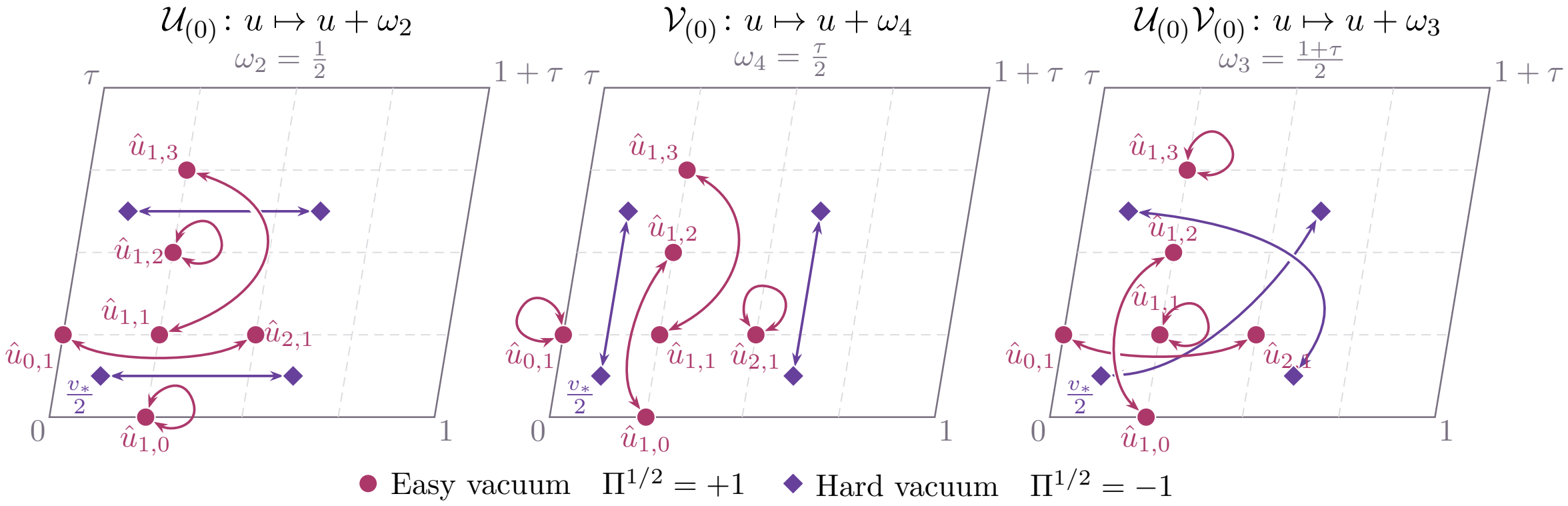

\medskip
\noindent {\bf The $\Gamma^{(0)}$ orbits.}  Under the action~\eqref{CU0 action on Ou} of $\Gamma^{(0)}$ on the gauge holonomies, the solutions~\eqref{humn} transform as follows:
\be
\CU_{(0)} \ket{\h u_{m,n}} = \ket{\h u_{m+2,n}}~, \qquad \quad
\CV_{(0)} \ket{\h u_{m,n}} = \ket{\h u_{m,n+2}}~, 
\ee
where the indices $(m,n)$ are modulo $4$ and modulo the Weyl action $(m,n)\rightarrow (4-m, 4-n)$. 
We see that the six easy Bethe vacua form three two-element orbits of $\Gamma^{(0)}$:
\be\label{easy Bethe}
\Big\{\ket{\h u}\Big\}_{\text{easy}}= \Big\{\ket{\h u_{1,0}}~, \; \ket{\h u_{1,2}} \Big\}\, \cup\,
\Big\{\ket{\h u_{0,1}}~, \; \ket{\h u_{2,1}} \Big\}\, \cup\,
\Big\{\ket{\h u_{1,1}}~, \; \ket{\h u_{1,3}} \Big\}~.
\ee
Each orbit of Bethe vacua has a non-trivial  $\Z_2^{(0)}\subset \Gamma^{(0)}$ stabiliser generated by $\CU_{(0)}$, $\CV_{(0)}$ and $\CU_{(0)}\CV_{(0)}$, respectively --- that is, by the shifts $u\rightarrow u+\omega_a$ with $a=2,4,3$. It is also clear that the four hard Bethe vacua~\eqref{hard vac} form a full $\Gamma^{(0)}$ orbit with trivial stabiliser. Figure \ref{fig:gamma0-orbits} illustrates the action by permutation of $\Gamma^{(0)}$ on the Bethe vacua.

\begin{table}[t]
\centering
\renewcommand{\arraystretch}{1.3}
\begin{tabular}{|c||c|c|}
\hline
 & $\varepsilon=+1$ & $\varepsilon=-1$ \\ \hline\hline
$\tflux=0$ & $6=2+2+2$ \ (easy) & $4$ \ (hard) \\ \hline
$\tflux=1$ & $1$ & $1$ \\ \hline
\end{tabular}
\caption{Number of Bethe vacua for 4d $\CN=4$ SYM with gauge group $SU(2)$, in each $\Gamma^{(1)}$ sector ($\varepsilon=\pm1$) and
$\Gamma^{(-1)}$ sector (inserting $\CX_{(-1)}^\tflux$, $\tflux=0,1$), for a total of $10$ vacua in the ordinary theory, and $2$ vacua in the $\CX_{(-1)}$-twisted sector. Under the $\Gamma^{(0)}$ symmetry, the easy vacua form orbits of size 2 with $\Z_2$ stabilisers, the hard vacua fill an orbit of size 4 with trivial stabiliser, and the two vacua in the $\CX_{(-1)}$-twisted sector each have a $\Z_2\times \Z_2$ stabiliser. 
}
\label{tab:bethe-counting}
\end{table}

\medskip
\noindent {\bf The non-trivial $\Gamma^{(-1)}$ sector.} 
Finally, consider the $A$-model with $\CX_{(-1)}$ inserted along $\Sigma_g$, that is, with 't Hooft flux $\tflux=1$ through $T^2$. As explained around~\eqref{thooft flux tU tV}, the $SU(2)$ lifts of the holonomies anticommute, and we may choose $\t U=i\sigma_1$, $\t V=i\sigma_3$. Their centraliser in $SU(2)$ is the centre $\Z_2$, hence there is no Coulomb branch, and the 2d theory on $\Sigma_g$ is a $\Z_2$ gauge theory --- albeit with non-trivial one-loop contributions from the massive KK modes, which we compute in section~\ref{T2Sg}. To find its vacua, consider the cylinder $\R\times S^1_s\subset\Sigma_g$, corresponding to the 4d theory quantised on $T^3=S^1_s\times T^2$. The holonomy $W_s$ along the spatial circle must commute with $\t U$ and $\t V$, hence
\be
W_s = W_s^\pm \equiv \pm {\mathbf 1}~,
\ee
leaving us with two states $\ket{W_s^\pm}$ in the non-trivial $\Gamma^{(-1)}$ sector. Note also that $\Pi_{(1)} \ket{W_s^\pm}=  \ket{W_s^\mp}$, because the topological surface operator wrapping $T^2$ links the Wilson line wrapping $S^1_s$. We can therefore define two $\CX_{(-1)}$-twisted Bethe vacua: 
\be
\ket{\pm; \CX_{(-1)}}  \equiv {1\ov \sqrt{2}} \Big(\ket{W_s^+} \pm \ket{W_s^-}  \Big)~,
\ee
which diagonalise $\Pi_{(1)}$, giving us a unique ground state in each of the two universes $\varepsilon=\pm 1$. The 0-form symmetry $\Gamma^{(0)}$ acts trivially on those two states, hence they have the full $\Gamma^{(0)}$ as stabiliser. The counting of Bethe vacua in both the ordinary and $\CX_{(-1)}$-twisted sectors is summarised in table~\ref{tab:bethe-counting}.

%%%%%%%%%%%%%%%%%%%%%%%%%%%
%%%%%%%%%%%%%%%%%%%%%%%%%%%%%%%%%%%%%%%%%%%%%%%%%%%%%%%%%%%%
\subsection{Algebraic geometry of the Bethe equations}\label{subsec: SU2 algebraic}

The Bethe vacua  of 4d $\CN=4$ $SU(2)$ SYM are Weyl orbits $\{\h u, -\h u\}$, hence they are points on the classical Coulomb branch of the 2d $\CN=(2,2)$ KK theory:
\be\label{CB SU2}
\CM_{SU(2)} = E_\tau^{(u)}/\Z_2\cong\mathbb{P}^1_u \; : \;  u \mapsto X_u\equiv \wp(u)~.
\ee
The quotient of the elliptic curve by the Weyl action $u\rightarrow -u$ is a projective
line with four $\Z_2$ orbifold points, the images of the four Weyl-fixed points $u\in E[2]$. In terms of the affine coordinate $X_u$ (with $[X_u: 1]\in \mathbb{P}^1_u$), the elliptic Bethe equations become algebraic, which simplifies our lives considerably. The algebraic perspective illuminates the higher-symmetry structure carried by the Bethe vacua and provides the technical tools that we will use to prove $S$-duality in section~\ref{sec: SO3}.

\medskip
\noindent {\bf The Coulomb branch in Weierstrass coordinates.} 
The isomorphism~\eqref{CB SU2} is provided by the Weierstrass $\wp$ function, as indicated. As reviewed in appendix~\ref{app: weierstrass p}, $X_u=\wp(u)$ and its derivative $Y_u= \wp'(u)$ give us the elliptic curve $E_\tau^{(u)}$ in canonical Weierstrass form, 
\be
Y_u^2=4X_u^3-g_2X_u-g_3=4\prod_{a=2}^4(X_u-e_a)~,
\ee
which embeds $E_\tau^{(u)}$ in $\mathbb{P}^2$ as a cubic, with  $u=0$ mapped to the point at infinity $[0,1,0]$:
\be\label{Weierstrass u}
E_\tau^{(u)}\rightarrow\mathbb{P}^2\;:\; u\mapsto [X_u, Y_u, Z_u]=[\wp(u), \wp'(u),1]~.
\ee
The Weyl group acts as $(X_u,Y_u)\rightarrow(X_u,-Y_u)$, so that the quotient map is
\be\label{quotient map u}
E_\tau^{(u)}\rightarrow E_\tau^{(u)}/\Z_2\cong\mathbb{P}^1_u\;:\; u\mapsto [X_u, 1]=[\wp(u), 1]~,
\ee
a double cover branched at the four orbifold points $X_u\in\{\infty, e_2,e_3,e_4\}$. Recall that we denote by
$e_a\equiv\wp(\omega_a)$ the value of $\wp$ at the 2-torsion points $\omega_a \in E[2]$, including at $u=\omega_1\equiv 0$ with $e_1=\wp(0)=\infty$. The four orbifold points are the Weyl-fixed points which are excluded as Bethe vacua, hence the Bethe vacua live on $\mathbb{P}^1_u-\{e_a\}_{a=1}^4$. 
The 0-form symmetry $\Gamma^{(0)}\cong E[2]$ acts on $\mathbb{P}^1_u$ by M\"obius transformations, since, by the addition formula \eqref{eq: wp addition}, we have that for $a>1$:
\be\label{Gamma0 Mobius}
\wp(u+\omega_a)=e_a+\frac{(e_a-e_b)(e_a-e_c)}{\wp(u)-e_a}~,\qquad \{a,b,c\}=\{2,3,4\}~.
\ee
Each non-trivial element of $\Gamma^{(0)}$ is an involution of $\mathbb{P}^1_u$ with exactly
two fixed points at  $X_u=e_a\pm\sqrt{(e_a-e_b)(e_a-e_c)}$.

\medskip
\noindent {\bf Descending to $v=2u$.} The Bethe equations depend on $u$ only through
$v=2u$, that is, through the multiplication-by-two isogeny~\eqref{isog v to u},  
$\varphi:E_\tau^{(u)}\rightarrow E_\tau^{(v)}$, whose kernel is $E[2]\cong\Gamma^{(0)}$. 
Since the isogeny commutes with the Weyl action, it descends to a map between the two Weyl quotients:
\be\label{CD isogeny}
\begin{array}{ccc}
E_\tau^{(u)} & \xrightarrow{\ \varphi\ } & E_\tau^{(v)}\\[2pt]
\big\downarrow & & \big\downarrow\\[2pt]
\mathbb{P}^1_u & \xrightarrow{\ \phi\ } & \mathbb{P}^1_v
\end{array}
\qquad\qquad
\phi\;:\; X_u\mapsto X_v\equiv\wp(2u)=\frac{\big(X_u^2+\frac{g_2}{4}\big)^2+2g_3\,X_u}{4X_u^3-g_2X_u-g_3}~,
\ee
where the vertical arrows are the quotient maps as in~\eqref{quotient map u}, and $\phi$ is
given explicitly by the
addition formula~\eqref{eq: wp addition} in the limit $v\to u$. The fibres of $\varphi$ are the
cosets $u+E[2]$. 
Since the $E[2]$ translations also commute with the Weyl action, they
descend to the M\"obius action~\eqref{Gamma0 Mobius} of $\Gamma^{(0)}$ on $\mathbb{P}^1_u$,
and the fibres of $\phi$ are precisely the $\Gamma^{(0)}$ orbits. In other words, $\phi$
is the quotient map
\be
\mathbb{P}^1_u\rightarrow\mathbb{P}^1_u/\Gamma^{(0)}\cong\mathbb{P}^1_v~,
\ee
a Galois cover of degree $|\Gamma^{(0)}|=4$ with $\Gamma^{(0)}$ the group of deck transformations. A generic point $X_v$ has four preimages, forming a free $\Gamma^{(0)}$ orbit.  The map is ramified over the three points $X_v=e_a$ ($a=2,3,4$), where
\be\label{dup square}
\wp(2u)-e_a=\frac{\big[(X_u-e_a)^2-(e_a-e_b)(e_a-e_c)\big]^2}{4\prod_{d=2}^4(X_u-e_d)}~,\qquad \{a,b,c\}=\{2,3,4\}~.
\ee
The numerator is the square of the quadratic polynomial whose two roots are the fixed points of the involution $u\rightarrow u+\omega_a$ in~\eqref{Gamma0 Mobius}. Each fibre $\phi^{-1}(e_a)$ therefore consists of these two fixed points, each with ramification index two.
Finally, $\phi$ is unramified over $X_v=\infty$, whose fibre $\{\infty, e_2, e_3, e_4\}$ is the free $\Gamma^{(0)}$ orbit of Weyl-fixed points.

It is convenient to first solve the Bethe equations on $E_\tau^{(v)}$, as equations for $v$, and only then to pull the solutions back to the $A$-model Coulomb branch $\mathbb{P}^1_u$.
On $E_\tau^{(v)}$, we use the Weierstrass coordinates
\be\label{Weierstrass cubic}
(X_v,Y_v)=\big(\wp(v),\wp'(v)\big)~,\qquad Y_v^2=4X_v^3-g_2X_v-g_3=4\prod_{a=2}^4(X_v-e_a)~,
\ee
which embed $E_\tau^{(v)}$ in $\mathbb{P}^2$ as a plane cubic, exactly as in~\eqref{Weierstrass u}, with $v=0$ mapped to the point at infinity. The Weyl group acts as $v\rightarrow -v$, that is, as $(X_v,Y_v)\rightarrow(X_v,-Y_v)$, and the quotient is the projective line $\mathbb{P}^1_v$ with coordinate $X_v$. Note that the function $\Pi^{\half}$ is elliptic in $v$ but not Weyl-invariant, since $\Pi^{\half}(-v)=1/\Pi^{\half}(v)$. It is therefore a function on $E_\tau^{(v)}$, which depends on both $X_v$ and $Y_v$, and not a function on $\mathbb{P}^1_v$. The Bethe equations $\Pi^{\half}=\pm1$, on the other hand, are Weyl-invariant: their solution sets on $E_\tau^{(v)}$ are preserved by $v\rightarrow -v$ and hence define points on $\mathbb{P}^1_v$, which we then pull back to $\mathbb{P}^1_u$ along $\phi$. Let us also stress that $E_\tau^{(v)}$ and $\mathbb{P}^1_v$ are auxiliary objects from the point of view of the $SU(2)$ theory, whose Coulomb branch is $\mathbb{P}^1_u$. We will reinterpret $\mathbb{P}^1_v$ in terms of the $SO(3)$ theory in section~\ref{sec: SO3}.

%%%%%%%%%%
\begin{figure}[t]
  \centering
  \begin{subfigure}[b]{0.53\textwidth}
    \centering
    % --- figure: chord_fig (inline TikZ)
{\resizebox{\linewidth}{!}{%
% Real section of the cubic  Y_v^2 = 4(X_v-e_2)(X_v-e_3)(X_v-e_4), drawn schematically
% (vertical axis rescaled by 1/2), with e_4=-2.0, e_3=-0.4, e_2=2.4.
% The flavour chord L_nu has slope 0.62 and meets Y_v=0 at X_*=-1.1.
\begin{tikzpicture}[x=1.3cm,y=1.3cm,>=stealth,line cap=round,line join=round]
  \def\Xs{-1.1}   % X_*
  \def\m{0.62}     % slope of the chord
  \colorlet{chord}{blue!70!black}
  \colorlet{hard}{red!80!black}
  % axes
  \draw[->,gray] (-2.75,0) -- (3.75,0) node[right,black] {$X_v$};
  \draw[->,gray] (0,-3.3) -- (0,3.45) node[above,black] {$Y_v$};
  % the cubic: oval over [e_4,e_3] and unbounded branch starting at e_2
  \draw[thick,samples=121,smooth cycle,domain=0:357,variable=\t]
     plot ({-1.20-0.80*cos(\t)},{0.80*sin(\t)*sqrt(3.60+0.80*cos(\t))});
  \draw[thick,samples=121,smooth,domain=-0.8:0.8,variable=\s]
     plot ({2.4+\s*\s},{\s*sqrt((4.40+\s*\s)*(2.80+\s*\s))});
  \node at (3.3,-1.55) {$E_\tau^{(v)}$};
  % vertical line X_v=X_*: the hard Bethe equation
  \draw[hard,thick] (\Xs,-2.25) -- (\Xs,2.75);
  \node[hard,above] at (\Xs,2.75) {$\Pi^{\frac12}=-1$};
  % chord and mirror chord
  \draw[chord,thick] ({\Xs-1.15},{-1.15*\m}) -- ({\Xs+4.75},{4.75*\m});
  \draw[chord,thick,dashed] ({\Xs-1.15},{1.15*\m}) -- ({\Xs+4.75},{-4.75*\m});
  \node[chord,above] at ({\Xs+4.75},{4.75*\m}) {$L_\nu$};
  \node[chord,below] at ({\Xs+4.75},{-4.75*\m}) {$L_{-\nu}$};
  % flavour points P_j (full dots) and their mirror images -P_j (hollow dots)
  \foreach \x/\y/\lab/\pos in {-1.9583/-0.5321/P_1/below, -0.4380/0.4104/P_2/above, 2.7807/2.4060/P_3/right}{
     \draw[chord,fill=white] (\x,-\y) circle (1.7pt);
     \fill[chord] (\x,\y) circle (1.7pt) node[\pos=0.5pt] {$\lab$};
  }
  % easy solutions: the half-periods, on Y_v=0
  \foreach \x/\lab/\pos in {-2.0/e_4/left, -0.4/e_3/below right, 2.4/e_2/below left}{
     \fill (\x,0) circle (2pt) node[\pos=-0.5pt] {$\lab$};
  }
  \node[above] at (3.25,0.02) {$\Pi^{\frac12}=+1$};
  % hard solutions
  \fill[hard] (\Xs,1.4849) circle (2pt) node[above left=-1pt] {$v_\ast$};
  \fill[hard] (\Xs,-1.4849) circle (2pt) node[below left=-1pt] {$-v_\ast$};
  % base point (X_*,0) of the pencil
  \draw[hard,fill=white,thick] (\Xs,0) circle (2pt);
  \node[hard] at ({\Xs-0.24},-0.36) {$X_\ast$};
\end{tikzpicture}%
}}
    \caption{Three real roots: all three half-periods are visible.}
    \label{fig:chord_oval}
  \end{subfigure}%
  \hfill
  \begin{subfigure}[b]{0.44\textwidth}
    \centering
    % --- figure: chord_fig_connected (inline TikZ)
{\resizebox{\linewidth}{!}{%
% Real section of the cubic  Y_v^2 = 4 X_v^3 - g_2 X_v - g_3  in the case of a single real root
% (connected real curve), drawn schematically as y^2 = x^3-3x+3, with real root e_2=-2.1038.
% The flavour chord L_nu has slope 0.95 and meets Y_v=0 at X_*=-0.55.
\begin{tikzpicture}[x=1.144cm,y=1.144cm,>=stealth,line cap=round,line join=round]
  \def\Xs{-0.55}   % X_*
  \def\m{0.95}     % slope of the chord
  \colorlet{chord}{blue!70!black}
  \colorlet{hard}{red!80!black}
  % axes
  \draw[->,gray] (-3.0,0) -- (3.35,0) node[right,black] {$X_v$};
  \draw[->,gray] (0,-3.75) -- (0,3.9) node[above,black] {$Y_v$};
  % the cubic, parametrised as x=e+s^2, y=s*sqrt(x^2+e x+e^2-3)
  \draw[thick,samples=161,smooth,domain=-2.19:2.19,variable=\s]
     plot ({-2.1038+\s*\s},{\s*sqrt((-2.1038+\s*\s)^2+(-2.1038)*(-2.1038+\s*\s)+1.4260)});
  \node at (-2.65,0.75) {$E_\tau^{(v)}$};
  % vertical line X_v=X_*: the hard Bethe equation
  \draw[hard,thick] (\Xs,-3.0) -- (\Xs,3.25);
  \node[hard,above left] at ({\Xs+0.12},3.2) {$\Pi^{\frac12}=-1$};
  % chord and mirror chord
  \draw[chord,thick] ({\Xs-2.3},{-2.3*\m}) -- ({\Xs+3.55},{3.55*\m});
  \draw[chord,thick,dashed] ({\Xs-2.3},{2.3*\m}) -- ({\Xs+3.55},{-3.55*\m});
  \node[chord,above] at ({\Xs+3.55},{3.55*\m}) {$L_\nu$};
  \node[chord,below] at ({\Xs+3.55},{-3.55*\m}) {$L_{-\nu}$};
  % flavour points P_j (full dots) and their mirror images -P_j (hollow dots)
  \foreach \x/\y/\lab/\pos in {-1.9189/-1.3004/P_1/below right, 0.6564/1.1461/P_2/above, 2.1649/2.5792/P_3/below right}{
     \draw[chord,fill=white] (\x,-\y) circle (1.7pt);
     \fill[chord] (\x,\y) circle (1.7pt) node[\pos=-1pt] {$\lab$};
  }
  % the real easy solution: the real half-period, on Y_v=0
  \fill (-2.1038,0) circle (2pt) node[below left=-0.5pt] {$e_2$};
  \node[above] at (2.75,0.02) {$\Pi^{\frac12}=+1$};
  % hard solutions
  \fill[hard] (\Xs,2.1175) circle (2pt) node[above right=-1pt] {$v_\ast$};
  \fill[hard] (\Xs,-2.1175) circle (2pt) node[below right=-1pt] {$-v_\ast$};
  % base point (X_*,0) of the pencil
  \draw[hard,fill=white,thick] (\Xs,0) circle (2pt);
  \node[hard] at ({\Xs-0.2},-0.5) {$X_\ast$};
\end{tikzpicture}%
}}
    \caption{One real root (connected real cubic).}
    \label{fig:chord_connected}
  \end{subfigure}
  \caption{The flavour chord on two real sections of the cubic $E_\tau^{(v)}$. In both cases, the three points $P_j$ sum to zero, hence they lie on a line $L_\nu$, and their mirror images $-P_j$ (hollow dots) lie on the line $L_{-\nu}$. The two lines meet at the point $(X_v,Y_v)=(X_\ast,0)$, and the level sets of $\Pi^{\half}$ are the lines through that point: the line $Y_v=0$ gives the easy solutions at the three half-periods $e_a$, and the line $X_v=X_\ast$ gives the hard solutions $\pm v_\ast$. In (a), the cubic has three real roots and all three easy solutions are visible. In (b), it has a single real root, $e_2$, and the other two easy solutions are complex conjugates of each other.}
  \label{fig:chord}
\end{figure}
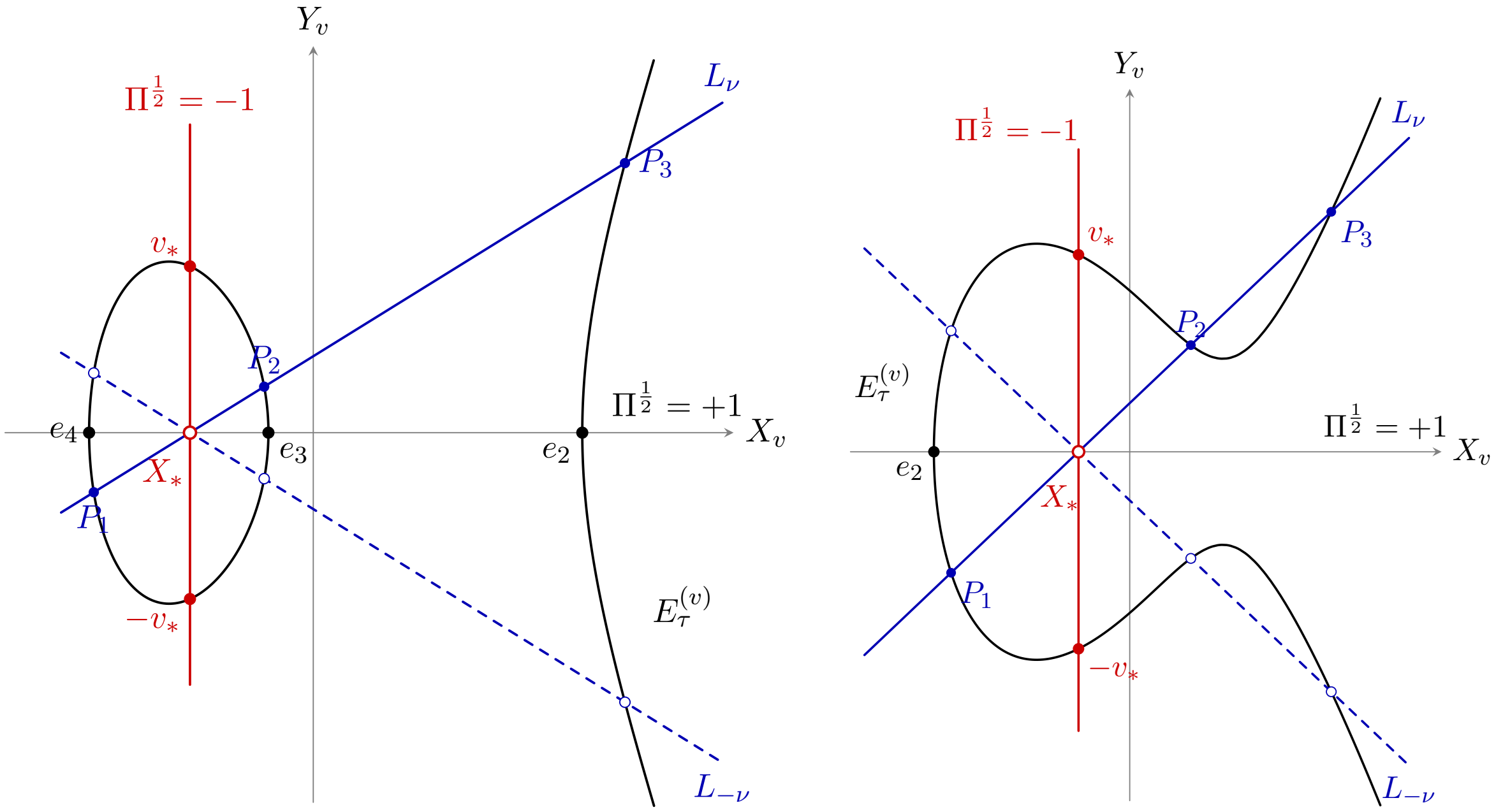

\medskip
\noindent {\bf The flavour chord.} The flavour parameters $\nu_j$ have a simple geometric interpretation. By the abelian group law on the elliptic curve~\eqref{Weierstrass cubic}, three points of $E_\tau^{(v)}$ sum to zero if and only if they are collinear in the ambient $\mathbb{P}^2$. The condition $\sum_j\nu_j=0$ therefore says that the three points
\be\label{Pj def}
P_j=\big(\wp(\nu_j),\wp'(\nu_j)\big)~,\qquad j=1,2,3~,
\ee
lie on a line in $\mathbb{P}^2$, which we call the {\it flavour chord}:
\be\label{flavour chord}
L_\nu~:\quad \kappa_0+\kappa_2 X_v+\kappa_3 Y_v=0~,
\ee
as pictured in figure~\ref{fig:chord}.
Conversely, any line meets the cubic at three points that sum to zero. The coordinates $[\kappa_0:\kappa_2:\kappa_3]$ of $L_\nu$ in the dual plane $\check{\mathbb{P}}^2$ thus parametrise the $SU(3)_F$ holonomies, $(E_\tau)^2/S_3\cong\check{\mathbb{P}}^2$. 

\medskip
\noindent
The Bethe equation is most naturally written in terms of the flavour chord. To see this, let us restrict the linear function that defines $L_\nu$ to our cubic~\eqref{Weierstrass cubic}:
\be\label{ell nu}
\ell_\nu(v)\equiv\kappa_0+\kappa_2\,\wp(v)+\kappa_3\,\wp'(v)~.
\ee
This is an elliptic function of $v$ with three zeros at the points where $L_\nu$ meets the cubic, $v=\nu_j$, and with a triple pole at $v=0$, the point at infinity. On the other hand, the numerator and the denominator of $\Pi^{\half}$ define the functions
\be\label{hpm def}
h_\pm(v)\equiv\frac{\prod_{j=1}^3\theta_1(v\pm\nu_j)}{\theta_1(v)^3}~,\qquad\qquad \Pi^{\half}=\frac{h_-}{h_+}~.
\ee
In terms of the sections $s_\pm$ introduced in~\eqref{def sec spm}, we have $s_\pm(v)=-\theta_1(v)^3\,\big(h_-(v)\mp h_+(v)\big)$.
One easily checks that $h_-$ is elliptic thanks to the relation $\sum_j\nu_j=0$, and that it has the same zeros and the same pole as $\ell_\nu$. Two elliptic functions with the same zeros and poles are proportional, and we can therefore fix the normalisation of $[\kappa_0:\kappa_2:\kappa_3]$ so that $h_-=\ell_\nu$. The coefficients are then read off from the Laurent expansion at $v=0$. Using $\theta_1(v)=\theta_1'(0)\,v+O(v^3)$ and $\theta_1(v-\nu)=-\theta_1(\nu)\big(1-v\,\theta_1'(\nu)/\theta_1(\nu)+O(v^2)\big)$, we find
\be
h_-(v)=-\frac{\prod_j\theta_1(\nu_j)}{\theta_1'(0)^3}\bigg[\frac{1}{v^3}-\frac{1}{v^2}\sum_{j=1}^3\frac{\theta_1'(\nu_j)}{\theta_1(\nu_j)}+\cdots\bigg]~,\qquad\quad
\ell_\nu(v)=-\frac{2\kappa_3}{v^3}+\frac{\kappa_2}{v^2}+\cdots~,
\ee
which fixes $\kappa_3$ and $\kappa_2$, while $\kappa_0$ is fixed by $\ell_\nu(\nu_j)=0$. Finally, since $\theta_1$ is odd, we have $h_+(v)=h_-(-v)$, which flips the sign of the $\wp'$ term. In other words, $h_+$ is the restriction to the cubic of the mirror image of the flavour chord under $Y_v\rightarrow -Y_v$, namely the line $L_{-\nu}$ through the three points $-P_j$. We have thus shown the following, very useful lemma:

\medskip
\noindent {\bf Chord lemma.} {\it For $\sum_j\nu_j=0$, the functions $h_\pm$ defined in~\eqref{hpm def} are the restrictions to the cubic~\eqref{Weierstrass cubic} of the linear functions that define the flavour chord $L_\nu$ and its mirror image $L_{-\nu}$:
\be\label{chord lemma}
h_\pm(v)=\kappa_0+\kappa_2\,\wp(v)\mp\kappa_3\,\wp'(v)~,
\ee
with the coefficients:
\be\label{chord coefficients}
\kappa_3=\frac{\prod_j\theta_1(\nu_j)}{2\,\theta_1'(0)^3}~,\quad
\frac{\kappa_2}{\kappa_3}=2\sum_{j=1}^3\frac{\theta_1'(\nu_j)}{\theta_1(\nu_j)}=2\sum_{j=1}^3\zeta(\nu_j)~,\quad
\kappa_0=-\kappa_2\,\wp(\nu_j)-\kappa_3\,\wp'(\nu_j)~,
\ee
where the last relation holds for any $j=1,2,3$. 
Here $\zeta$ denotes the Weierstrass zeta function~\eqref{eq: def zeta}, and the two expressions for $\kappa_2$ agree thanks to~\eqref{eq: zeta theta} because $\sum_j \nu_j=0$.}

\medskip
\noindent {\bf The Bethe equations linearised.} By the chord lemma~\eqref{chord lemma}, the function $\Pi^{\half}=h_-/h_+$ is simply the ratio of the linear functions that define the flavour chord and its mirror image:
\be\label{Pihalf rational}
\Pi^{\half}=\frac{\kappa_0+\kappa_2 X_v+\kappa_3 Y_v}{\kappa_0+\kappa_2 X_v-\kappa_3 Y_v}~.
\ee
The two lines $L_\nu$ and $L_{-\nu}$ meet on the axis $Y_v=0$, at the point
\be\label{Xstar def}
(X_v,Y_v)=(X_\ast,0)~,\qquad\qquad X_\ast\equiv-\frac{\kappa_0}{\kappa_2}~,
\ee
and the level sets of $\Pi^{\half}$ are the lines through that point.
Indeed, the condition $\Pi^{\half}=\varepsilon$ reads:
\be\label{pencil first}
(1-\varepsilon)\,\kappa_2\,(X_v-X_\ast)+(1+\varepsilon)\,\kappa_3\,Y_v=0~,
\ee
which is a line through $(X_\ast,0)$ for any constant $\varepsilon$. Each such line meets the cubic at three points, in agreement with the fact that $\Pi^{\half}$ is a map of degree three from $E_\tau^{(v)}$ to $\mathbb{P}^1$. The Bethe equations, with $\varepsilon=\pm1$, then correspond to the horizontal and vertical lines of this pencil,
\be\label{BE algebraic}
\varepsilon=+1:\quad Y_v=0~,\qquad\qquad \varepsilon=-1:\quad X_v=X_\ast~,
\ee
as shown in figure~\ref{fig:chord}. The line $Y_v=0$ meets the cubic at the three half-periods, $(X_v,Y_v)=(e_a,0)$, for any value of $\nu$, which re-derives~\eqref{period sols sp}. The line $X_v=X_\ast$ meets the cubic at the hard solutions $\pm v_\ast$, with
\be\label{hard solution}
\wp(v_\ast)=X_\ast~,
\ee
and at the point at infinity, $v=0$, which is the trivial zero of $s_-$ we discussed earlier. In terms of the sections $s_\pm$, we have:
\be\label{spm Weierstrass}
s_+(v)=-2\kappa_3\,\theta_1(v)^3\,\wp'(v)~,\qquad\qquad
s_-(v)=-2\kappa_2\,\theta_1(v)^3\,\big(\wp(v)-X_\ast\big)~.
\ee
For generic $\nu$ --- in particular, for $\kappa_2\neq0$ and $\nu_j\notin E[2]$ --- the point $X_\ast$ is finite and distinct from the $e_a$, so that $v_\ast\notin E[2]$.

\medskip
\noindent
{\it Chord relations.} Since the flavour chord passes through the point $(X_\ast,0)$ and through the three points $P_j$, we also have the {\it chord relations}:
\be\label{chord relation}
X_\ast-\wp(\nu_j)=\frac{\kappa_3}{\kappa_2}\,\wp'(\nu_j)~,\qquad j=1,2,3~,
\ee
which we will use repeatedly. It says that the ratio between $\wp'(\nu_j)$ and $X_\ast-\wp(\nu_j)$ is the same for the three chiral multiplets, being fixed by the slope $-\kappa_2/\kappa_3=-2\sum_j\zeta(\nu_j)$ of the chord.%
\footnote{The chord of slope $m$ meets the cubic at three points whose $X_v$-coordinates sum to $m^2/4$. This also gives us the classical identity $\sum_j\wp(\nu_j)=\big(\sum_j\zeta(\nu_j)\big)^2$, for $\sum_j\nu_j=0$.}

\medskip
\noindent
{\it Back to the Coulomb branch.} 
It remains to pull these solutions back to the Coulomb branch $\mathbb{P}^1_u$ along the map $\phi$ in~\eqref{CD isogeny}. The easy condition $X_v\in\{e_2,e_3,e_4\}$ selects the six ramification points of $\phi$. These are the fixed points of the three involutions in $\Gamma^{(0)}$, which is why the easy vacua come in three orbits of size two with $\Z_2$ stabilisers. The hard condition $X_v=X_\ast$ selects a generic fibre $\phi^{-1}(X_\ast)$, which is a free $\Gamma^{(0)}$ orbit: these are the four hard vacua. Explicitly, they are the four roots of the quartic equation $\phi(X_u)=X_\ast$. Finally, the point at infinity pulls back to the four Weyl-fixed points, which are discarded. We thus recover the $6+4=10$ Bethe vacua, together with their $\Gamma^{(0)}$ orbit structure.

To conclude this part of the discussion, let us explain how important the chord relation~\eqref{chord relation} will be in the following. As we will see in section~\ref{T2Sg}, the contribution of the chiral multiplet $\Phi_j$ at a hard vacuum is governed by $X_\ast-\wp(\nu_j)$, while its contribution in the 't~Hooft-flux sector is governed by $\wp'(\nu_j)$, the $Y_v$-coordinate of $P_j$. The chord relation converts one into the other with a $j$-independent factor. This is the geometric mechanism behind the $S$-duality between the hard Bethe vacua of the $SU(2)$ theory and the $\tflux=1$ vacua of the $SO(3)$ theory, whose one-loop data are those of the $\CX_{(-1)}$-twisted sector of the $SU(2)$ theory, as we will see in section~\ref{sec: SO3}. In the next section, we will also use the chord lemma to simplify the expression for the topologically twisted index.

%%%%%%%%%%%%%%%%%%%%%%%%%%%%%%%%%%%%%
%%%%%%%%%%%%%%%%%%%%%%%%%%%%%%%%%%%%%%
\section{Exact supersymmetric indices of \texorpdfstring{$SU(2)$}{SU(2)} \texorpdfstring{$\mathcal{N}=4$}{N=4} SYM}

In this section, we compute the $\Sigma_g\times T^2$ and $S^3\times S^1$ indices explicitly as a function of the flavour parameters $\nu_j$, using the formalism of the previous section. We begin by discussing what to expect based on 't Hooft anomalies, before discussing twisted indices and then introducing non-trivial fibering to get $S^1\times\CM_{g,p}$. As an interesting by-product, we recover a previously-known expression for the Schur index of  4d $\CN=4$ $SU(2)$ SYM from the sum over Bethe vacua.

\subsection{'t Hooft anomalies, large gauge transformations and modularity}\label{subsec: anomalies modularity}

The 't Hooft anomalies discussed in section~\ref{subsec: SU2 anomalies} impose structural constraints on supersymmetric partition functions --- on general grounds, we expect the latter to be non-trivial sections of a line bundle over parameter space~\cite{Freed:1986zx,Closset:2019ucb}. 
Indeed, the $A$-model observables are meromorphic in the flavour holonomies $\nu_j$ and in $\tau$, but they are not invariant under the large gauge transformations
\be\label{flavour lattice}
\nu_j\rightarrow \nu_j+\lambda_j+\mu_j\tau~,\qquad \lambda, \mu\in \Lambda_F~, \qquad \Lambda_F = \Big\{\xi = (\xi_1,\xi_2,\xi_3) \in\Z^3~\Big|~\sum_{j=1}^3\xi_j=0\Big\}~,
\ee
nor under the $SL(2,\Z)$ large diffeomorphisms of $T^2$. Instead, they transform with factors fixed by the anomalies, exactly as the elliptic genus of a 2d $\CN=(0,2)$ theory does~\cite{Benini:2013nda,Benini:2013xpa}.

\medskip
\noindent {\bf Background data and 2d anomaly.} The discrete data are the $U(3)$ fluxes~\eqref{pj def}:
\be\label{flux lattice}
\mathfrak{p}\in \mathbb{P}_g\equiv \Big\{\mathfrak{p}\in \Z^3~\Big|~ \sum_{j=1}^3\mathfrak{p}_j=g-1\Big\}~.
\ee
These fluxes have a simple interpretation if we think about compactifying on $\Sigma_g$, since each component of $\Phi_j$ gives rise to 2d $\CN=(0,2)$ chiral and Fermi multiplets on $T^2$. By the Riemann--Roch theorem, the number of Fermi multiplets minus the number of chiral multiplets is given by 
\be 
\mathfrak{p}_j=(1-r_j)(g-1)-\n_j.
\ee
In the $A$-twist gauge, all observables depend on $(r_j,\n_j)$ only through these combinations.

The 2d $\CN=(0,2)$ theory on $T^2$ obtained by compactifying on $\Sigma_g$ inherits its 't Hooft anomalies from the 4d theory. Viewing $\CP$ in~\eqref{anomaly polynomial} as a polynomial in the first Chern classes of the $U(3)$ bundle, we shift them by the background fluxes, 
\bea 
\t\nu_j&\rightarrow\t\nu_j+\mathfrak{p}_j\,\omega_\Sigma~, \\
\nu_R&\rightarrow\nu_R+(g-1)\,\omega_\Sigma~,
\eea
with $\int_{\Sigma_g}\omega_\Sigma=1$. Since only linear terms in $\omega_\Sigma$ survive the integration over $\Sigma_g$, we find 
\be
\int_{\Sigma_g}\CP\equiv\sum_{j=1}^3\mathfrak{p}_j\,\frac{\partial\CP}{\partial\t\nu_j}+(g-1)\frac{\partial\CP}{\partial\nu_R}~.
\ee
Since $\nu_R=0$ and $\t\nu_j=-\nu_j$ in the $A$-twist gauge, this gives us the quadratic form
\be\label{Q def}
Q_\mathfrak{p}(\nu)\equiv -\int_{\Sigma_g}\CP=\frac{3}{2}\sum_{j=1}^3\mathfrak{p}_j\,\nu_j^2~,
\ee
which encodes the 2d flavour anomalies. 
We write 
\be
Q_\mathfrak{p}(\mu,\nu)\equiv\frac32\sum_j\mathfrak{p}_j\,\mu_j\nu_j
\ee
for the associated symmetric bilinear form, so that $Q_\mathfrak{p}(\nu,\nu)=Q_\mathfrak{p}(\nu)$.

\medskip
\noindent {\bf Anomaly matching with free fields.} The anomalies of $\CN=4$ SYM with gauge group $G$ are those of $\dim G$ free abelian $\CN=4$ multiplets. Since the fermions in the $\CN=1$ vector multiplet transform in the singlet of $SU(3)_F$, only the $\Phi_j$ chirals contribute to the flavour anomalies. Accordingly, consider
\be\label{Z free}
Z^{\rm free}_{g,p}(\nu;\mathfrak{p})\equiv \prod_{j=1}^3\Big[\CF^\Phi(\nu_j)^p\,\theta(\nu_j)^{\mathfrak{p}_j}\Big]^{3}~,\qquad \CF^\Phi(x)=e^{-\frac{\pi i x}{6}}\,\Gamma_0(x;\tau)~,
\ee
the partition function of three copies of the free chiral multiplets $\Phi_j$ on $S^1\times\CM_{g,p}$, with $p=0$ for $T^2\times\Sigma_g$. For any observable $Z_{g,p}$ --- including any insertion of topological surfaces as in \eqref{ZB 2d} --- the ratio $\CR_{g,p}\equiv Z_{g,p}/Z^{\rm free}_{g,p}$ is exactly invariant:
\be\label{R invariance}
\CR_{g,p}(\nu+\lambda+\mu\tau;\mathfrak{p})=\CR_{g,p}(\nu;\mathfrak{p}+p\mu)~.
\ee
This follows from the quasi-ellipticity properties of the theta and gamma functions in equations \eqref{eq: theta quasiperiod} and \eqref{eq: elliptic gamma quasiperiod}, also using the fact that all gauge and ABJ-type anomalies vanish. The transformation of the integrand in~\eqref{Bethe sum general} is then independent of $u$, so that~\eqref{R invariance} holds vacuum by vacuum. 
All the anomalous transformations under large flavour transformations are therefore carried by $Z^{\rm free}$, while $\CR_{g,p}$ is the same in any scheme, up to the $B$-dependent local counterterm discussed in section~\ref{T2Sg}. 

\medskip
\noindent {\bf Elliptic and modular transformations on $\boldsymbol{T^2\times\Sigma_g}$.} Consider $p=0$ first. Using the quasi-periodicity of the theta function~\eqref{eq: theta quasiperiod} in equation~\eqref{Z free}, together with \eqref{R invariance}, we find the elliptic transformation:
\be\label{Z T2 elliptic}
Z_{T^2\times\Sigma_g}[B](\nu+\lambda+\mu\tau)=(-1)^{\sum_j\mathfrak{p}_j(\lambda_j+\mu_j)}\; e^{-2\pi i\left[2Q_\mathfrak{p}(\mu,\nu)+\tau\, Q_\mathfrak{p}(\mu)\right]}\;Z_{T^2\times\Sigma_g}[B](\nu)~. 
\ee

Under a modular transformation of $T^2$, the $A$ and $B$ cycles of $T^2$ are mixed, and as a consequence, the components $\bm\delta_A,\bm\delta_B$ of the background one-form symmetry gauge field will mix too. However, the fluxes $\sflux,\tflux$ remain invariant. Under a general modular transformation we find  
\be\label{Z T2 modular}
Z_{T^2\times\Sigma_g}[\mathsf{M}\cdot B]\Big(\frac{\nu}{c\tau+d};\frac{a\tau+b}{c\tau+d}\Big)=e^{\frac{2\pi i\, c\, Q_\mathfrak{p}(\nu)}{c\tau+d}}\;Z_{T^2\times\Sigma_g}[B](\nu;\tau)~, 
\ee
with
\be
\mathsf{M}=\left(\begin{matrix}a&b\\ c&d\end{matrix}\right)\in SL(2,\Z)~,
\ee
where $SL(2,\Z)$ acts on the background gauge field $B$~\eqref{b components} through $H^1(T^2,\Z_2)$ via 
\be\label{gamma on B}
\mathsf{M}\cdot (\sflux, \bm\delta_A,\bm\delta_B, \tflux)=(\sflux,\, a\bm\delta_A+b\bm\delta_B,\, c\bm\delta_A+d\bm\delta_B,\, \tflux) \mod 2~.
\ee
Thus $S$ exchanges $\CU_{(0)}$ and $\CV_{(0)}$, $T$ maps $\CV_{(0)}$ to $\CU_{(0)}\CV_{(0)}$, and the combination $\tflux\sflux+\bm\delta_A\cdot\bm\delta_B$ that appeared in the selection rule~\eqref{selection rule} is invariant.%
\footnote{Note that $Z^{\rm free}$ alone does not reproduce~\eqref{Z T2 modular}: by~\eqref{eq: theta modular}, it carries the multiplier $i^{g-1}$ under $S$ and $T$. This is the gravitational anomaly $c_L-c_R=3(g-1)$ of the chiral multiplets on $T^2$, which is cancelled by the gaugini  in the $SU(2)$ gauge theory since $\CA^R=0$. Hence the full partition function has trivial multiplier, as we check explicitly in section~\ref{T2Sg}.} 
 This tells us that $\{Z_{T^2\times\Sigma_g}[B]\}$ is a vector-valued meromorphic Jacobi form of weight zero and lattice index $(\Lambda_F, Q_\mathfrak{p})$  (see~{\it e.g.}~\cite{Dabholkar:2012nd,DelZotto:2017mee} for related discussions).

\medskip
\noindent {\bf Explicit flavour line bundles.} For fixed $\tau$, the flavour holonomies live on the abelian surface
\be\label{abelian surface}
\mathbb{A}_\tau\equiv\Big\{\nu\in E_\tau^3~\Big|~\sum_{j=1}^3\nu_j=0\Big\}\cong E_\tau\times E_\tau~,
\ee
which is the $S_3$ cover of the fibre $\mathbb{A}_\tau/S_3\cong\mathbb{P}^2$ at $\nu_R=0$ of the moduli space ${\rm Sym}^3E_\tau$ of flat $U(3)$ connections on $T^2$; we work on the cover because the fluxes $\mathfrak{p}_j$ generically break the Weyl group $S_3$. By~\eqref{Z T2 elliptic}, the partition function $Z_{T^2\times\Sigma_g}$ is a meromorphic section of
\be\label{L p}
\CL_\mathfrak{p}\equiv\CO_{\mathbb{A}_\tau}\Big(3\sum_{j=1}^3\mathfrak{p}_j\, D_j\Big)~,\qquad D_j\equiv\{\nu_j=0\}~,
\ee
with canonical section $Z^{\rm free}_{g,0}$. This is the determinant line bundle with first Chern class given by the 2d anomaly~\eqref{Q def}, as expected~\cite{Closset:2019ucb,cheng2026daifreedanomalieslevelmatching}. 
The partition function is meromorphic, with poles on $\bigcup_j\{\nu_j\in E_\tau[2]\}$, where some components of $\Phi_j$ can become massless. In fact, it is holomorphic on $\mathbb{A}_\tau$ only in the trivial case $g=1$, $\mathfrak{p}=0$, giving us the Witten index. 
The line bundle~\eqref{L p} fixes the divisor class of the topologically twisted index $Z_{T^2\times\Sigma_g}$. For instance, along any elliptic curve $\{\nu_1={\rm const}\}\subset\mathbb{A}_\tau$, the partition function has $3(\mathfrak{p}_2+\mathfrak{p}_3)$ more zeros than poles, counted with multiplicity. 

In passing, let us note that the natural Hermitian metric on $\CL_\mathfrak{p}$ gives the gauge-invariant (but non-holomorphic) partition function of~\cite{Closset:2019ucb}:
\be\label{Z norm}
\|Z_{T^2\times\Sigma_g}\|\equiv e^{-2\pi\tau_2\, Q_\mathfrak{p}(a_1)}\,\big|Z_{T^2\times\Sigma_g}\big|~,\qquad \nu_j=\tau a_{1,j}-a_{2,j}~,
\ee
which, by~\eqref{Z T2 elliptic} and~\eqref{Z T2 modular}, is invariant under all large gauge transformations and modular transformations.

\medskip
\noindent {\bf Transformations on $\boldsymbol{S^1\times\CM_{g,p}}$.} For $p\neq0$, the $A$-cycle of $T^2$ is the circle fibre of $\CM_{g,p}\rightarrow\Sigma_g$. Since $H^2(\CM_{g,p},\Z)\supset\Z_p$, the fluxes are only defined mod $p$, and a large gauge transformation along the fibre shifts the flux, $(\nu+\mu\tau,\mathfrak{p})\sim(\nu,\mathfrak{p}+p\mu)$~\cite{Closset:2017bse,Closset:2019ucb}. Using
\be\label{FPhi shift}
\CF^\Phi(x+\mu\tau)=(-1)^{\frac{\mu(\mu+1)}{2}}\,e^{-\pi i\mu^2x-\frac{\pi i}{3}\mu^3\tau}\;\theta(x)^{\mu}\,\CF^\Phi(x)~,
\ee
we find that, for any $\lambda,\mu\in\Lambda_F$ and any background $B$,
\be\label{Z Mgp elliptic}
Z_{S^1\times\CM_{g,p}}(\nu+\lambda+\mu\tau;\mathfrak{p})=\mathsf{j}_{\lambda,\mu}(\nu;\mathfrak{p})\;Z_{S^1\times\CM_{g,p}}(\nu;\mathfrak{p}+p\mu)~,
\ee
with the factor of automorphy
\be\label{j factor}
\mathsf{j}_{\lambda,\mu}(\nu;\mathfrak{p})=(-1)^{\sum_j\left[\mathfrak{p}_j(\lambda_j+\mu_j)+p\frac{\mu_j(\mu_j+1)}{2}\right]}\;
e^{-2\pi i\left[2Q_\mathfrak{p}(\mu,\nu)+\tau Q_\mathfrak{p}(\mu)\right]-\pi i p\sum_j\left(3\mu_j^2\nu_j+\mu_j^3\tau\right)}~,
\ee
generalising~\eqref{Z T2 elliptic}.  
The full cubic anomaly now appears, weighted by $p$. Note also that the flavour parameter space is effectively non-compact for $p\neq 0$. Under modular transformations, $S$ would exchange the fibering operator with the other fibering operator for the $B$-cycle~\cite{Closset:2017bse}, while $T$ leaves the partition function invariant --- more precisely, we have 
\be
Z_{S^1\times\CM_{g,p}}[B](\nu;\tau+1)=Z_{S^1\times\CM_{g,p}}[T\cdot B](\nu;\tau)~.
\ee

\medskip
\noindent {\bf Choice of modular frame.} The twisted superpotential of~\cite{Closset:2017bse} uses $\CW_{\Phi}^{\rm CKW}=\psi(u)-\frac{u^3}{6\tau}$, so that $\CW^{\rm CKW}=\CW-\frac1\tau\CP(\nu)$ for the full theory. Its observables are $Z^{\rm CKW}_{g,p}=e^{2\pi iK_\mathfrak{p}(\nu)}Z_{g,p}$, with
\be
K_\mathfrak{p}(\nu)\equiv \frac{Q_\mathfrak{p}(\nu)}{\tau}+\frac{p\,\CP(\nu)}{\tau^2}~.
\ee
In that frame, $\nu\rightarrow\nu+\mu\tau$ acts without phase (up to a sign), and the anomaly appears in $\nu\rightarrow\nu+\lambda$ instead~\cite{Closset:2017bse,Closset:2019ucb}. The two frames differ by a holomorphic counterterm, which moves the anomaly between the two cycles of $T^2$ without removing it. Our frame is the one in which $Z_{T^2\times\Sigma_g}$ is a Jacobi form; for $p=0$, it is related to the CKW frame by an $S$ transformation.

 \subsection{The \texorpdfstring{$T^2\times \Sigma_g$}{T2xSigma}  partition function with topological surfaces}\label{T2Sg}
Let us now compute the supersymmetric partition function for the $SU(2)$ SYM theory on \(\CM_4 = T^2\times\Sigma_g\), which is given by:
\begin{equation}\label{Z split}
    Z_{T^2\times \Sigma_g}  = \sum_{\hat u \in \CS^{\varepsilon=1}_{BE}} \CH(\hat u )^{g-1} + \sum_{\hat u \in \CS^{\varepsilon=-1}_{BE}}\CH(\hat u)^{g-1}~,
\end{equation}
where we have split the sum into contributions from the easy and hard vacua --- that is, from the two universes $\varepsilon=\pm1$ of~\eqref{Pi1action on alpha}. For future reference, let us define the functions:
\begin{equation}\label{defs F and h}
\begin{aligned}
F_1(z)&=\frac{\theta_2(z)\theta_3(z)\theta_4(z)}{\eta^3}~, \qquad &&F_a(z)= \frac{\theta_1(z)\theta_a(z)^2}{\theta_a(0)^3}~, \\
    h_a(\nu) &= -\frac{\theta_a(0)}{\theta_1'(0)}\sum_{j=1}^3\frac{\theta_a'(\nu_j)}{\theta_a(\nu_j)} =(-1)^a\prod_{i=1}^3\frac{\theta_1(\nu_i)}{\theta_a(\nu_i)}~, \qquad && a=2,3,4,
\end{aligned}
\end{equation}
from which we can form the basic `building blocks' 
\begin{equation}\label{def B1 Ba}
    \mathfrak{B}_1 = 8^{g-1} \prod_j F_1(\nu_j)^{\mathfrak{p}_j}~, \qquad\quad \mathfrak{B}_a = 8^{g-1}h_a(\nu)^{g-1}\prod_j F_a(\nu_j)^{\mathfrak{p}_j}~.
\end{equation}
We will use these blocks to write concise expressions for the twisted indices and other observables in what follows.

\medskip
\noindent {\bf Hessians.} The handle-gluing operator involves the Hessian of the twisted superpotential, $\partial_u^2\CW=\frac{1}{2\pi i}\,\partial_u\log\Pi$, which reads
\be\label{Hessian def}
\partial_u^2\CW=-\frac{2}{\pi i}\,\sum_{j=1}^3\left[\frac{\theta'(2u+\nu_j)}{\theta(2u+\nu_j)}+\frac{\theta'(-2u+\nu_j)}{\theta(-2u+\nu_j)}\right]=\frac{2}{\pi i}\,\partial_v\log\Pi^{\half}~.
\ee
Using~\eqref{Pihalf rational}, we write $\Pi^{\half}=N/D$, with $N$ and $D$ the linear functions of the flavour chord and of its mirror image,
\be\label{N and D}
N=\kappa_2\,(X_v-X_\ast)+\kappa_3\,Y_v~,\qquad\qquad D=\kappa_2\,(X_v-X_\ast)-\kappa_3\,Y_v~,
\ee
so that $\partial_vN=\kappa_2\,\wp'+\kappa_3\,\wp''$ and $\partial_vD=\kappa_2\,\wp'-\kappa_3\,\wp''$, and the Hessian becomes a rational function of $(X_v,Y_v)=(\wp(v),\wp'(v))$:
\be\label{hessian weierstrass}
\partial_u^2\CW=\frac{4\kappa_2\kappa_3}{\pi i}\;\frac{\wp''(v)\,(X_v-X_\ast)-Y_v^2}{\kappa_2^2\,(X_v-X_\ast)^2-\kappa_3^2\,Y_v^2}~,
\ee
with $\wp''(v)=6X_v^2-\half g_2$. Its values at the Bethe vacua follow directly from our discussion at the end of section~\ref{subsec: SU2 algebraic}. At the hard solution, $X_v=X_{v_\ast}\equiv X_\ast$ and we have $N=-D=\kappa_3\,\wp'$, while at the easy solutions $X_v=e_a$ and $\wp'=0$, so that $N=D=-\kappa_2\,(X_\ast-e_a)$. This gives us:
\be\label{hessians}
\partial_u^2\CW\Big|_{v=\pm v_\ast}=\frac{4\kappa_2}{\pi i\,\kappa_3}~,\qquad\qquad
\partial_u^2\CW\Big|_{v=\omega_a}=-\frac{4\kappa_3}{\pi i\,\kappa_2}\,
\frac{\wp''(\omega_a)}{X_\ast-e_a}~,
\ee
with $\wp''(\omega_a)=2(e_a-e_b)(e_a-e_c)$ for $\{a,b,c\}=\{2,3,4\}$. Note that the transcendental quantity $\wp'(v_\ast)$ drops out at the hard solutions. The Hessian takes the same value at all four hard vacua, and it is fixed by the slope of the flavour chord,
\be\label{hessian hard}
\partial_u^2\CW\Big|_{\rm hard}=\frac{4\kappa_2}{\pi i\,\kappa_3}=\frac{8}{\pi i}\sum_{j=1}^3\zeta(\nu_j)=\frac{8}{\pi i}\sum_{j=1}^3\frac{\theta_1'(\nu_j)}{\theta_1(\nu_j)}~.
\ee
At the easy solutions, we can alternatively evaluate~\eqref{Hessian def} directly at $v=\omega_a$, where $\theta_1(\omega_a\pm\nu_j)\propto\theta_a(\nu_j)$. With the functions $h_a$ defined above and $\theta_1'(0)=2\pi\eta^3$, this gives
\be\label{hessian easy}
\partial_u^2\CW\Big|_{v=\omega_a}=\frac{4i}{\pi}\sum_{j=1}^3\frac{\theta_a'(\nu_j)}{\theta_a(\nu_j)}=-\,\frac{8i\,\eta^3}{\theta_a(0)}\,h_a(\nu)~.
\ee
\noindent {\bf Effective dilaton.} The handle-gluing operator~\eqref{H def} also involves the effective dilaton, which enters as:
\be\label{dilaton def}
e^{2\pi i\Omega}=\frac{1}{\eta(\tau)^2}\,\frac{1}{\theta(2u)\,\theta(-2u)}\,\prod_{j=1}^3\Big[\theta(\nu_j)\,\theta(2u+\nu_j)\,\theta(-2u+\nu_j)\Big]^{1-r_j}~.
\ee
Using the identity~\eqref{eq: wp difference} for each chiral multiplet, 
\be
\theta_1(\nu_j+v)\,\theta_1(\nu_j-v)=\theta_1(v)^2\,\theta_1(\nu_j)^2\,\big(\wp(v)-\wp(\nu_j)\big)/\theta_1'(0)^2~,
\ee
together with $\sum_j(1-r_j)=1$, the factors of $\theta_1(v)$ cancel against the W-boson contribution, and the off-shell effective dilaton becomes a function of $X_v=\wp(v)$ only:
\be\label{dilaton weierstrass}
e^{2\pi i\Omega}=\frac{i}{\eta^3\,\theta_1'(0)^2}\,\prod_{j=1}^3\Big[\theta_1(\nu_j)^3\,\big(X_v-\wp(\nu_j)\big)\Big]^{1-r_j}~.
\ee
Its values at the Bethe vacua follow directly. At the hard solutions, $X_v=X_\ast$ and the chord relations~\eqref{chord relation} give $X_\ast-\wp(\nu_j)=\frac{\kappa_3}{\kappa_2}\,\wp'(\nu_j)$, while at the easy solutions $X_v=e_a$ and we can use~\eqref{eq: wp minus e}. With~\eqref{eq: wp prime theta234} and the functions $F_1$, $F_a$ defined in~\eqref{defs F and h}, this gives us:
\be\label{dilatons}
e^{2\pi i\Omega}\Big|_{v=\pm v_\ast}=-\,2\pi i\,\frac{\kappa_3}{\kappa_2}\,\prod_{j=1}^3F_1(\nu_j)^{1-r_j}~,\qquad\qquad
e^{2\pi i\Omega}\Big|_{v=\omega_a}=-\,\frac{i\,\theta_a(0)}{\eta^3}\,\prod_{j=1}^3F_a(\nu_j)^{1-r_j}~.
\ee
Note that the transcendental quantity $\theta_1(v_\ast)$ drops out at the hard solutions, and that the effective dilaton there depends on the flavour chord only through its inverse slope $\kappa_3/\kappa_2$. This cancels against the Hessian~\eqref{hessian hard}, so that the handle-gluing operator at the four hard vacua is an elementary function of the flavour parameters:
\be\label{H hard}
\CH\Big|_{\rm hard}=-\,8\,\prod_{j=1}^3F_1(\nu_j)^{1-r_j}=-\,\frac{8}{\eta^3}\,\prod_{j=1}^3\,\prod_{a=2}^4\theta_a(\nu_j)^{1-r_j}~.
\ee
At the easy solutions, we instead combine the Hessian~\eqref{hessian easy} with the effective dilaton~\eqref{dilatons}. The factors of $\theta_a(0)/\eta^3$ cancel, and we find
\be\label{H easy}
\CH\Big|_{v=\omega_a}=-\,8\,h_a(\nu)\,\prod_{j=1}^3F_a(\nu_j)^{1-r_j}~,\qquad a=2,3,4~.
\ee

\medskip
\noindent {\bf Partition function.} The handle-gluing operator depends on $\hat u$ only through $v=2\hat u$, and therefore only through the point $(X_v,Y_v)$ on the elliptic curve. The six easy vacua come in pairs with $2\hat u=\omega_a$ modulo $\mathbb{Z}+\tau\mathbb{Z}$, so that each of the three values~\eqref{H easy} appears twice, while the four hard vacua, $2\hat u=\pm v_\ast$, all contribute~\eqref{H hard}. The two sums therefore evaluate to
\begin{equation}
\begin{aligned}
\sum_{\hat u \in \CS^{\varepsilon=1}_{BE}} \CH(\hat u )^{g-1}&=2\,(-8)^{g-1}\sum_{a=2}^4h_a(\nu)^{g-1}\prod_{j=1}^3F_a(\nu_j)^{(1-r_j)(g-1)}~,\\
\sum_{\hat u \in \CS^{\varepsilon=-1}_{BE}}\CH(\hat u)^{g-1}&=4\,(-8)^{g-1}\prod_{j=1}^3F_1(\nu_j)^{(1-r_j)(g-1)}~.
\end{aligned}
\end{equation}
These are precisely the building blocks defined in~\eqref{def B1 Ba}, with $\mathfrak{p}_j=(1-r_j)(g-1)$, and we obtain
\be
Z_{T^2\times \Sigma_g}=(-1)^{g-1}\left[\,2\sum_{a=2}^4\mathfrak{B}_a+4\,\mathfrak{B}_1\right]~.
\ee
More generally, we can turn on background fluxes $\mathfrak{n}_j$ for the flavour symmetry on $\Sigma_g$ by inserting the flavour flux operators
\be\label{flavour flux}
\Pi_j=\frac{1}{\theta(\nu_j)\,\theta(2u+\nu_j)\,\theta(-2u+\nu_j)}=-\,\frac{i\,\eta^3\,\theta_1'(0)^2}{\theta_1(v)^2}\,\frac{1}{\theta_1(\nu_j)^3\,\big(X_v-\wp(\nu_j)\big)}~,
\ee
where we used~\eqref{eq: wp difference} as above. The prefactor is independent of $j$ and drops out of $\prod_j\Pi_j^{\mathfrak{n}_j}$ since $\sum_j\mathfrak{n}_j=0$, while the remaining factor is the same combination that appears in~\eqref{dilaton weierstrass}. By the same steps that led to~\eqref{dilatons}, we then have
\be
\prod_{j=1}^3\Pi_j^{\mathfrak{n}_j}\Big|_{v=\pm v_\ast}=\prod_{j=1}^3F_1(\nu_j)^{-\mathfrak{n}_j}~,\qquad\qquad
\prod_{j=1}^3\Pi_j^{\mathfrak{n}_j}\Big|_{v=\omega_a}=\prod_{j=1}^3F_a(\nu_j)^{-\mathfrak{n}_j}~.
\ee
The partition function with flavour fluxes included is then given by the same formula:
\be\label{Z blocks}
Z_{T^2\times \Sigma_g}=\sum_{\hat u \in \CS_{BE}} \CH(\hat u )^{g-1}\prod_{j=1}^3 \Pi_j(\hat u)^{\mathfrak{n}_j}
=(-1)^{g-1}\left[\,2\sum_{a=2}^4\mathfrak{B}_a+4\,\mathfrak{B}_1\right]~,
\ee
with $\mathfrak{p}_j=(1-r_j)(g-1)-\mathfrak{n}_j$,  $\sum_{j=1}^3\mathfrak{p}_j=g-1$.

\medskip
\noindent {\bf Checking the anomaly constraints.} The closed form~\eqref{Z blocks} makes the transformations~\eqref{Z T2 elliptic} and~\eqref{Z T2 modular} manifest. All four functions $F_1,\dots,F_4$ have the same quasi-periodicity, $F(z+\lambda+\mu\tau)=(-1)^{\lambda+\mu}e^{-6\pi i\mu z-3\pi i\mu^2\tau}F(z)$, while the $h_a$ are invariant under~\eqref{flavour lattice}. Under $S$ and $T$, the blocks are permuted as $\mathfrak{B}_2\leftrightarrow\mathfrak{B}_4$ and $\mathfrak{B}_3\leftrightarrow\mathfrak{B}_4$, respectively, with $\mathfrak{B}_1$ invariant, and each block picks up the same factor $e^{2\pi i c Q_\mathfrak{p}(\nu)/(c\tau+d)}$ under a general modular transformation as in~\eqref{Z T2 modular}.

\medskip
\noindent {\bf Topological operators.} Four-dimensional \(\CN=4\) SYM with gauge group \(SU(2)\) possesses a discrete \(\mathbb{Z}_2\) centre 1-form symmetry, generated by the topological surface operators~\eqref{2d top ops} of the theory. We now compute the expectation values of these operators in the \(SU(2)\) theory, in terms of the same blocks; in section~\ref{sec: SO3}, we will sum over their insertions to gauge the symmetry. In what follows we write the insertions in the absence of flavour fluxes, for ease of notation. Flavour fluxes are included by the further insertion of \(\prod_j\Pi_j^{\mathfrak{n}_j}\), and all the results below hold with the blocks evaluated at \(\mathfrak{p}_j=(1-r_j)(g-1)-\mathfrak{n}_j\).

\medskip
\noindent {\bf One-form symmetry.} As explained in section~\ref{sec: Global symmetries in the 2d description}, the one-form symmetry operator $\Pi_{(1)}=\Pi^{\half}$ inserts the minimal $SO(3)$ flux through $\Sigma_g$, which does not lie in the $SU(2)$ flux lattice. Hence
\begin{equation}
    \left\langle \Pi_{(1)}\right\rangle_{\Sigma_g} = \sum_{\hat{u}\in\CS_{BE}}\CH(\hat{u})^{g-1}\, \Pi(\hat{u})^{\frac{1}{2}}~.
\end{equation}
By~\eqref{Pi1action on alpha}, $\Pi^{\half}(\hat u)=\varepsilon(\hat u)$ is a sign, with $\varepsilon=1$ for the easy vacua and $\varepsilon=-1$ for the hard vacua, as in the split~\eqref{Z split} above. The insertion of \(\Pi_{(1)}\) therefore simply flips the sign of the hard contribution in~\eqref{Z blocks}:
\begin{equation}\label{Pi1 blocks}
    \left\langle \Pi_{(1)}\right\rangle_{\Sigma_g} =(-1)^{g-1}\left[\,2\sum_{a=2}^4\mathfrak{B}_a-4\,\mathfrak{B}_1\right]~.
\end{equation}
We thus see that the `hard block' $\mathfrak{B}_1$ is an observable by itself since:
\be\label{hard block observable}
\half \left\langle 1-\Pi_{(1)}\right\rangle_{\Sigma_g} = 4 (-1)^{g-1}\mathfrak{B}_1~.
\ee
Indeed,  $(1-\Pi_{(1)})/2$ is a projector on the universe with $\varepsilon=-1$ --- that is, on the hard vacua. 

\medskip
\noindent {\bf Zero-form symmetries.} The $\Gamma^{(0)}\cong E[2]$ symmetry acts on the Bethe vacua as in~\eqref{Ugamma action ket}, by half-period shifts of $\h u$. Indeed,  $\CU_{(0)}$ maps $\h u\rightarrow\h u+\half$ and $\CV_{(0)}$ maps $\h u\rightarrow\h u+\frac\tau2$, which multiply the holonomies $V$ and $U$ by the centre element $-{\bf 1}$, respectively. Consider first a single operator $\CU_{(0)}$ wrapping a non-separating one-cycle of $\Sigma_g$. Cutting $\Sigma_g$ along that cycle, the correlator becomes a trace over the Bethe states with $\CU_{(0)}$ inserted. By orthonormality of the Bethe states, only the vacua fixed by the shift contribute:
\be
\left\langle \CU_{(0)}\right\rangle_{\Sigma_g} = \sum_{\hat{u}\in\CS_{BE}}\CH(\hat u)^{g-1}\,\langle\hat u|\hat u +\tfrac{1}{2}\rangle
= \sum_{\hat{u}\in \CS_{BE}^{(1/2)} }\CH(\hat u)^{g-1}~,
\ee
where we defined the set of Bethe vacua fixed by $\CU_{(0)}$:
\be
\CS_{BE}^{(1/2)} \equiv \big\{ \hat u \in \CS_{BE}~\big|~ \hat u+\tfrac{1}{2} \sim \hat u\big\}
\ee
with `$\sim$' denoting Weyl equivalence. 
Analogous comments hold for the shifts by \(\frac{\tau}{2}\) and \(\frac{1+\tau}{2}\), since \(\CH\) is an elliptic function of \(v=2u\). We easily see that these fixed points are pairs of easy vacua,
\be
\CS_{BE}^{(\omega_a)} = \big\{ \hat u \in \CS_{BE}~\big|~ 2\hat u= \omega_a \big\}~.
\ee
These are the three $\Gamma^{(0)}$ orbits with $\Z_2$ stabiliser. 
We then find
\bea\label{U blocks}
&    \left\langle \CU_{(0)}\right\rangle_{\Sigma_g} = (-1)^{g-1}\,2\,\mathfrak{B}_2~, \\
&    \left\langle \CV_{(0)}\right\rangle_{\Sigma_g} = (-1)^{g-1}\,2\,\mathfrak{B}_4~, \\
&    \left\langle \CU_{(0)}\,\CV_{(0)}\right\rangle_{\Sigma_g} = (-1)^{g-1}\,2\,\mathfrak{B}_3~,
\eea
where in the last correlator the two operators wrap the same one-cycle. For \(g\geq 1\), each `easy block' $\mathfrak{B}_a$ is therefore an observable of the \(SU(2)\) theory in its own right.

More generally, consider the insertion of the operators $\bm{\CU}^{\bm{\delta}_A}_{(0)}$ and $\bm{\CV}^{\bm{\delta}_B}_{(0)}$ defined in~\eqref{bold U V}, wrapping the cycles $\ell_i$ of $\Sigma_g$. The insertion of \(\bm{\CU}_{(0)}^{\bm{\delta}_A}\bm{\CV}_{(0)}^{\bm{\delta}_B}\) assigns to the \(i\)-th cycle of \(\Sigma_g\) the shift
\begin{equation}
    \omega^{(i)} = \frac{1}{2}\left(\delta_{A,i}+\delta_{B,i}\,\tau\right)\in\left\lbrace 0,\,\tfrac{1}{2},\,\tfrac{\tau}{2},\,\tfrac{1+\tau}{2}\right\rbrace~,
\end{equation}
and only the Bethe vacua fixed by all of the \(\omega^{(i)}\) contribute. The easy vacua above \(v=\omega_a\) are fixed by the shift \(\omega_a\) only, so that the correlator vanishes as soon as two distinct non-zero shifts appear. Moreover, since \(\Pi^{\frac{1}{2}}=1\) at the easy vacua, a further insertion of \(\Pi_{(1)}\) has no effect. For \((\bm{\delta}_A,\bm{\delta}_B)\neq 0\) and \(\sflux\in\mathbb{Z}_2\) we thus have
\begin{equation}\label{UV blocks}
    \left\langle \Pi_{(1)}^\sflux\,\bm{\CU}_{(0)}^{\bm{\delta}_A}\,\bm{\CV}_{(0)}^{\bm{\delta}_B}\right\rangle_{\Sigma_g} =
    \begin{cases}
      (-1)^{g-1}\,2\,\mathfrak{B}_a & \text{if } \omega^{(i)}\in\lbrace 0,\omega_a\rbrace \text{ for all } i~, \\
      0 & \text{otherwise}~.
   \end{cases}
\end{equation}
The correlator~\eqref{UV blocks} is non-zero only if each pair $(\delta_{A,i},\delta_{B,i})$ is proportional to a single non-zero vector of $\Z_2^2$, which implies $\bm\delta_A\cdot\bm\delta_B=0$, in agreement with the selection rule~\eqref{selection rule}.

\medskip
\noindent {\bf \((-1)\)-form symmetry.} To be able to compute the partition function of the 2d theory obtained via the insertion of the $(-1)$-form defect, we must perform the usual \(A\)-model procedure of expanding the 4d $\CN=1$ fields along the $T^2$ fibre and then compactifying on $\Sigma_g$, but now in the presence of a 't Hooft flux~\eqref{thooft flux tU tV} on the torus. This changes slightly the KK expansion, as now the fields are no longer periodic along the two directions on the \(T^2\), but rather some combination of periodic and anti-periodic, as can be seen from the modified boundary conditions for the adjoint-valued fields:
\begin{equation}
\varphi(z + 1, w)= \t U^{-1}\varphi(z, w)\,\t U~, 
\qquad\quad
\varphi(z + \tau, w)= \t V^{-1}\varphi(z, w)\,\t V~,
\end{equation}
where we suppress the dependence on $\bar z$ and $\bar w$. To see explicitly how this modifies the KK expansions, let us expand our adjoint-valued field in the $\mathfrak{su}(2)$ basis:
\begin{equation}
    \varphi = \sum_{k=1}^3 \varphi^k T^k~, \qquad T^k = \frac{1}{2}\sigma^k~.
\end{equation}
Substituting into the above, we find
\begin{equation}
\begin{aligned}
\varphi^1(z + 1, w) &= \varphi^1(z, w)~, \qquad &\varphi^1(z+\tau, w) &= -\varphi^1(z, w)~,  \\
\varphi^2(z + 1, w) &= -\varphi^2(z, w)~, \qquad &\varphi^2(z+\tau, w) &= -\varphi^2(z, w)~,  \\
\varphi^3(z + 1, w) &= -\varphi^3(z, w)~, \qquad &\varphi^3(z+\tau, w) &= \varphi^3(z, w)~.
\end{aligned}
\end{equation}
Taking into account these combined (anti-)periodicities, the KK expansions then become
\begin{equation}
\begin{aligned}
\varphi^1(x_1, x_2,w) &= \sum_{n, m \in \mathbb{Z}} \varphi^1_{n, m}(w)\, e^{i\left(n x_1 + \left(m + \frac{1}{2}\right)x_2\right)}~, \\
\varphi^2(x_1, x_2,w) &= \sum_{n, m \in \mathbb{Z}} \varphi^2_{n, m}(w)\, e^{i\left((n+\frac{1}{2}) x_1 + \left(m + \frac{1}{2}\right)x_2\right)}~, \\
\varphi^3(x_1, x_2,w) &= \sum_{n, m \in \mathbb{Z}} \varphi^3_{n, m}(w)\,e^{i\left((n+\frac{1}{2}) x_1 + mx_2\right)}~.
\end{aligned}
\end{equation}
where we wrote \(z=\frac{1}{2\pi}(x_1+\tau x_2)\), with \(x_{1,2}\sim x_{1,2}+2\pi\) the coordinates along the \(A\)- and \(B\)-cycles. 
We can see this effectively shifts the masses of the KK towers that we have to sum over, and regularise, to obtain the Coulomb branch operators. Including the flavour fluxes, the one-loop determinant for an adjoint chiral multiplet is now given by
\begin{equation}
\begin{aligned}
\tilde{Z}^{\Phi}_{T^2\times \Sigma_g}(\nu_i;\tau)&= \prod_{n,m}\left[\left(\frac{1}{\nu_i+n\tau+(m+\frac{1}{2})} \right)
    \left(\frac{1}{\nu_i+(n+\frac{1}{2})\tau+(m+\frac{1}{2})} \right) \right. \\
   & \quad \left. \times\left(\frac{1}{\nu_i+(n+\frac{1}{2})\tau+m} \right)\right]^{(g-1)(r_i-1)+\mathfrak{n}_i} \\
   &=\left[-\frac{\theta_2(\nu_i;\tau)\,\theta_3(\nu_i;\tau)\,\theta_4(\nu_i;\tau)}{i\eta(\tau)^3}\right]^{\mathfrak{p}_i}=\Big[i\,F_1(\nu_i)\Big]^{\mathfrak{p}_i}~.
\end{aligned}
\end{equation}
 Note the absence of the gauge flux through the base \(\mathfrak{m}\) in the exponent. This is a consequence of supersymmetry --- usually, the dynamics in the \(A\)-model are described by twisted chiral multiplets containing \(u\) as their scalar component, which also contain the gauge field strength \(f_{w\bar w}\) along \(\Sigma_g\). But here such multiplets cannot exist, as we have no scalar \(u\) parametrising the zero-modes. Therefore we cannot have a continuous gauge field that inserts flux along the base either. The vector multiplet contribution is similarly given by
\begin{equation}
    \tilde{Z}^{\rm vec}_{T^2 \times \Sigma_g}(\tau) =
    \left[\pm\frac{\theta_2(0;\tau)\,\theta_3(0;\tau)\,\theta_4(0;\tau)}{i\eta(\tau)^3}\right]^{1-g}
    = \left(\pm\frac{i}{2}\right)^{g-1}~,
\end{equation}
with the sign discussed below, where we have used the theta-function identity
\be
\theta_2(0;\tau)\,\theta_3(0;\tau)\,\theta_4(0;\tau) = 2 \eta(\tau)^3~.
\ee
Let us comment on the regularisation scheme used here. Each of the three towers of KK modes is invariant under \(\omega_a\to-\omega_a\), and we regularise it symmetrically,
\begin{equation}
    \prod_{a=2}^4\Big[\theta(\nu+\omega_a)\,\theta(\nu-\omega_a)\Big]^{\frac{1}{2}}=\pm\, i\,q^{-\frac{1}{4}}\,F_1(\nu)~,
\end{equation}
since regularising to \(\theta(\nu\pm\omega_a)\) alone would introduce a factor \(e^{\mp 2\pi i\nu}\) that corresponds to a 't Hooft anomaly phase for the flavour symmetry. On the \(SU(2)\) side we choose a regularisation where such prefactors do not appear, hence for consistency we choose the same scheme here. The factors of \(q^{-\frac{1}{4}}\) cancel between the chiral and vector multiplets, but the square root leaves a sign to be chosen for each multiplet. Taking the same sign for the vector multiplet as for the chiral multiplets, $\tilde{Z}^{\rm vec}_{T^2\times\Sigma_g}=\big(-\tfrac{i}{2}\big)^{g-1}$, or the opposite one, changes \(\tilde{Z}_{T^2\times\Sigma_g}\) by \((-1)^{g-1}\). This ambiguity is a local counterterm for the background gauge field \(B\) of the one-form symmetry, \((-1)^{\int B\cup c_1(L_R)}\), which equals \((-1)^{g-1}\) in the presence of 't Hooft flux on \(T^2\times\Sigma_g\) and is trivial otherwise. It therefore cannot be fixed by a computation within a single sector. We fix it by taking the opposite sign for the vector multiplet, which gives \(\tilde{Z}^{vec}_{T^2\times\Sigma_g}=\big(\tfrac{i}{2}\big)^{g-1}\) and hence a factor of \((-1)^{g-1}\) in \(\tilde{Z}_{T^2\times\Sigma_g}\). With this choice, the effective dilaton of the 't Hooft flux sector defined below is equal, up to a factor of \(16\), to the handle-gluing operator at the hard vacua as computed in~\eqref{H hard}. This choice agrees with the prescription of~\cite{Razamat:2013opa} for the lens space index, as we will see
in section~\ref{S1Mgp}. Relatedly, it is the choice that gives us the simplest form of the $S$-duality relations~\eqref{S duality B} below, as we will explain in section~\ref{sec: SO3}.

Putting all the above together, and using \(\sum_i\mathfrak{p}_i=g-1\), gives
\begin{equation}\label{Ztilde blocks}
    \tilde{Z}_{T^2 \times \Sigma_g} (\nu;\tau)=(-2)^{1-g}\,\prod^3_{j=1}F_1(\nu_j)^{\mathfrak{p}_j}=(-1)^{g-1}\,16^{1-g}\,\mathfrak{B}_1~.
\end{equation}
In the absence of flavour fluxes, this reads \(\tilde{Z}_{T^2 \times \Sigma_g}=\big(e^{2\pi i \tilde{\Omega}(\nu;\tau)}\big)^{g-1}\), where we have introduced the 't Hooft flux sector effective dilaton \(\tilde{\Omega}(\nu;\tau)\),
\begin{equation}\label{Omega tilde}
    e^{2\pi i \tilde{\Omega}(\nu;\tau)}=-\frac{1}{2}\prod_{j=1}^3F_1(\nu_j)^{1-r_j}=-\frac{1}{2\eta(\tau)^3}\prod^3_{j=1}\prod_{a=2}^4 \theta_a(\nu_j;\tau)^{1-r_j}~.
\end{equation}
Comparing to~\eqref{H hard}, we see that it is determined by the handle-gluing operator at the hard vacua, \(\CH|_{\rm hard}=16\,e^{2\pi i \tilde{\Omega}}\). 
The expectation value of the  $(-1)$-form defect is then:
\begin{equation}\label{X blocks}
    \langle\CX_{(-1)} \rangle_{\Sigma_g} =  2^{2g-1}\,\tilde{Z}_{T^2\times \Sigma_g} (\nu;\tau)=(-1)^{g-1}\,2^{3-2g}\,\mathfrak{B}_1~,
\end{equation}
where the prefactor \(2^{2g-1}=|\Z_2|^{2g-1}\) is the partition function of the residual \(\mathbb{Z}_2\) gauge theory on \(\Sigma_g\), with two states, each with handle-gluing operator \(|\Z_2|^2=4\).

We can also insert the other topological operators in the presence of \(\CX_{(-1)}\). In this sector there are no Bethe vacua for the zero-form symmetry operators to permute, and their insertion does not affect the one-loop determinants computed above. Summing over the insertions of \(\Pi_{(1)}\), as we will do in the next section when gauging the 4d one-form symmetry, we then have
\begin{equation}\label{XUV blocks}
    \sum_{\sflux\in\mathbb{Z}_2}\left\langle \Pi_{(1)}^\sflux\,\bm{\CU}_{(0)}^{\bm{\delta}_A}\,\bm{\CV}_{(0)}^{\bm{\delta}_B}\,\CX_{(-1)}\right\rangle_{\Sigma_g} = \big\langle\CX_{(-1)}\big\rangle_{\Sigma_g}=(-1)^{g-1}\,2^{3-2g}\,\mathfrak{B}_1~,
\end{equation}
for any \((\bm{\delta}_A,\bm{\delta}_B)\). Here, only the term with $\sflux=0$ contributes when $\bm\delta_A\cdot\bm\delta_B=0$, and only the term with $\sflux=1$ when $\bm\delta_A\cdot\bm\delta_B=1$, as required by the selection rule~\eqref{selection rule} at $\tflux=1$.

\medskip
\noindent {\bf The special case \(g=0\).} On \(T^2\times S^2\) there are no one-cycles on the base, hence no insertions of the zero-form symmetry operators, and we are left with the three observables
\begin{equation}
\begin{gathered}
    Z_{T^2\times S^2}=-2\sum_{a=2}^4\mathfrak{B}_a-4\,\mathfrak{B}_1~,\qquad
    \left\langle \Pi_{(1)}\right\rangle_{S^2}=-2\sum_{a=2}^4\mathfrak{B}_a+4\,\mathfrak{B}_1~,\\
    \langle\CX_{(-1)} \rangle_{S^2}=-8\,\mathfrak{B}_1=-\prod_{j=1}^3F_1(\nu_j)^{\mathfrak{p}_j}~,
\end{gathered}
\end{equation}
now with \(\sum_j\mathfrak{p}_j=-1\). For generic fluxes, only two of these observables are independent, since \(\langle\CX_{(-1)}\rangle_{S^2}=Z_{T^2\times S^2}-\left\langle\Pi_{(1)}\right\rangle_{S^2}\) identically. We will see in subsection~\ref{subsec: SO3 Sduality} that this relation is the $S$-duality relation~\eqref{S duality B} on the sphere. The observables degenerate further if \(\mathfrak{p}_j\geq -1\) for all \(j\), which is when no chiral multiplet \(\Phi_j\) has more than one zero mode on \(S^2\). This is the case for \(\mathfrak{p}\) a permutation of \((-1,0,0)\) or \((-1,-1,1)\), which includes all the choices of \(R\)-charges \(r_j\in\{0,1,2\}\) in the absence of flavour fluxes. The easy and hard universes then have the same sphere partition function, \(\sum_{a=2}^4\mathfrak{B}_a=2\,\mathfrak{B}_1\), so that
\begin{equation}\label{g0 degenerate}
    \left\langle \Pi_{(1)}\right\rangle_{S^2}=0~,\qquad\qquad Z_{T^2\times S^2}=\langle\CX_{(-1)} \rangle_{S^2}=-8\,\mathfrak{B}_1=-\prod_{j=1}^3F_1(\nu_j)^{\mathfrak{p}_j}~.
\end{equation}
This is a consequence of the chord relation~\eqref{chord relation}. At genus zero, the contribution of each universe can be written as a sum of residues on \(\mathbb{P}^1_v\) at the points \(X_v=\wp(\nu_j)\) of the flavour chord, where a component of \(\Phi_j\) becomes massless, and the chord relation implies that the two universes have the same residues whenever these poles are simple.%
\footnote{Explicitly, let $X_j\equiv\wp(\nu_j)$, $R(x)\equiv\prod_{j=1}^3(x-X_j)^{\mathfrak{p}_j}$ and $d_a\equiv\prod_{b\neq a}(e_a-e_b)$, with $b\in\{2,3,4\}$. We take the $X_j$ pairwise distinct, the general case following by continuity. At $g=0$, the relation $\sum_{a=2}^4\mathfrak{B}_a=2\,\mathfrak{B}_1$ is equivalent to $\sum_{a=2}^4\frac{(e_a-X_\ast)\,R(e_a)}{d_a}=4\,\big(\frac{\kappa_3}{\kappa_2}\big)^2\,R(X_\ast)$. If $\mathfrak{p}_j\geq-1$ for all $j$, then $R(x)$ is a linear combination of the functions $(x-X_j)^{-1}$. For each of them, the identity follows from the partial fraction decomposition~\eqref{Schur partial fractions} below, together with $\wp'(\nu_j)^2=4\prod_{a=2}^4(X_j-e_a)$ and the chord relation~\eqref{chord relation}.
} 

\medskip
\noindent 
{\bf The special case \(g=1\).} On $T^4$ and without flavour fluxes, all the blocks~\eqref{def B1 Ba} are equal to $1$, and the correlators computed above combine into
\be\label{ZT4 of B}
Z_{T^4}[B]=8\,\delta_{B,0}+1+(-1)^{\half\int_{T^4}\mathfrak{P}(B)}~.
\ee
This is equal to $10$ for $B=0$, to $2$ for the $35$ non-trivial backgrounds allowed by the selection rule~\eqref{selection rule}, and to $0$ for the $28$ remaining ones. The answer is manifestly invariant under the full $SL(4,\Z)$ of $T^4$, and it refines the comparison with the $\CN=1^\ast$ theory in section~\ref{subsec: SU2 Bethe vacua}. The first term is the contribution of the Higgs vacuum, whose $\Z_2$ gauge theory only contributes for $B=0$ --- the Higgs vacuum
trivialises the $SO(3)$ gauge bundle, hence requires
$w_2(P)=B=0$. The other two terms are the contributions of the two confining vacua of $\CN=1$ SYM, which differ by a symmetry-protected phase for $\Z_2^{(1)}$. Note also that, projecting onto the two universes $\varepsilon=\pm1$, the Higgs vacuum contributes four states to each universe, while the two confining vacua contribute one state each to the $\varepsilon=1$ universe, thus reproducing the $\Gamma^{(1)}$ decomposition $10=6+4$ of the $A$-model.  
The discrete Fourier transform implementing $S$-duality, given in~\eqref{ZSO3 Bhat gauging} below, exchanges the first two terms of~\eqref{ZT4 of B} and leaves the third one invariant, in agreement
with~\cite[section 3]{Damia:2023ses}.

\medskip
 \subsection{Exact expressions for observables on \texorpdfstring{$S^1\times \CM_{g,p}$}{S1xMgp}}\label{S1Mgp}
 
Let us now consider the $S^1\times\CM_{g,p}$ geometry with $p\neq 0$, where the non-trivial fibration over $\Sigma_g$ is implemented by the fibering operator $\CF$ in~\eqref{H def}, which takes the explicit form: 
\begin{equation}\label{F def}
    \CF(u,\nu;\tau) = \prod_{j=1}^3\CF^\Phi(\nu_j;\tau)\,\CF^\Phi(2u+\nu_j;\tau)\,\CF^\Phi(-2u+\nu_j;\tau)~,
\end{equation}
in terms of the chiral-multiplet contribution \(\CF^{\Phi}(u;\tau) = e^{-\frac{\pi i u}{6}}\,\Gamma_0(u;\tau)\) already introduced in~\eqref{Z free}, with \(\Gamma_0\) the specialisation~\eqref{eq: def elliptic gamma} of the elliptic gamma function. In analogy with the blocks \(\mathfrak{B}_1\), \(\mathfrak{B}_a\), let us define the following functions of the flavour parameters:
\begin{equation}\label{F blocks}
\begin{aligned}
    \mathfrak{F}_a&=\prod_{j=1}^3\Gamma_0(\nu_j)\,\Gamma_0(\nu_j+\omega_a)\,\Gamma_0(\nu_j-\omega_a)~,\qquad a=2,3,4~,\\
    \mathfrak{F}_1^{\,2}&=\prod_{j=1}^3\,\prod_{a=2}^4\Gamma_0(\nu_j+\omega_a)\,\Gamma_0(\nu_j-\omega_a)~.
\end{aligned}
\end{equation}
We will show that \(\mathfrak{F}_a\) and \(\mathfrak{F}_1^{\,2}\) are the values of \(\CF\) and of \(\CF^2\) at the easy and hard vacua, respectively. To evaluate the fibering operator at the Bethe vacua, it is convenient to write \(\CF(u)=\mathfrak{F}_0\,G(2u)\), with
\begin{equation}\label{G def}
    \mathfrak{F}_0=\prod_{j=1}^3\CF^\Phi(\nu_j)~,\qquad\qquad G(v)=\prod_{j=1}^3\CF^\Phi(\nu_j+v)\,\CF^\Phi(\nu_j-v)~.
\end{equation}
Unlike the handle-gluing operator, the fibering operator is not a function on the elliptic curve $E_\tau^{(v)}$. Instead, using the quasi-periodicity of \(\Gamma_0\) together with \(\sum_j\nu_j=0\), we have
\begin{equation}\label{G props}
    G(-v)=G(v)~,\qquad G(v+1)=G(v)~,\qquad G(v+\tau)=\Pi^{\frac{1}{2}}(v)^{-1}\,G(v)~,
\end{equation}
so that \(\CF(\hat u+\frac{1}{2})=\CF(\hat u)\) and \(\CF(\hat u+\frac{\tau}{2})=\Pi(\hat u)^{-\frac{1}{2}}\,\CF(\hat u)\) on the Bethe vacua. At the easy vacua, \(\Pi^{\frac{1}{2}}=1\) and the fibering operator takes the same value at the two vacua above \(v=\omega_a\):
\begin{equation}\label{F easy}
    \CF\Big|_{v=\omega_a}=\prod_{j=1}^3\CF^\Phi(\nu_j)\,\CF^\Phi(\nu_j+\omega_a)\,\CF^\Phi(\nu_j-\omega_a) =\mathfrak{F}_a~,\qquad a=2,3,4~.
\end{equation}
At the hard vacua, \(\Pi^{\frac{1}{2}}=-1\), and the fibering operator is only determined up to a sign along the orbit of \(\Gamma^{(0)}\):
\begin{equation}\label{F hard orbit}
    \CF\big(\hat u_\ast+\omega\big)=\big(\CF_\ast\,,\;\CF_\ast\,,\,-\CF_\ast\,,\,-\CF_\ast\big)\qquad \text{for}\quad \omega=\big(0\,,\;\tfrac{1}{2}\,,\;\tfrac{\tau}{2}\,,\;\tfrac{1+\tau}{2}\big)~,
\end{equation}
with \(\CF_\ast\equiv\CF(\hat u_\ast)=\mathfrak{F}_0\,G(v_\ast)\). 
 
\begin{figure}[t]
  \centering
  % --- figure: pencil_fig (inline TikZ)
{\resizebox{0.55\linewidth}{!}{%
% The pencil of lines through (X_*,0), drawn on the connected real section of the cubic
% Y_v^2 = 4 X_v^3 - g_2 X_v - g_3, schematically y^2 = x^3-3x+3 with real root e_2=-2.1038.
% Same data as chord_fig_connected.tex, plus a generic member L_eps of the pencil (slope 1.3).
\begin{tikzpicture}[x=1.144cm,y=0.9cm,>=stealth,line cap=round,line join=round]
  \def\Xs{-0.55}   % X_*
  \def\m{0.95}     % slope of the chord
  \def\k{1.3}      % slope of the generic line L_eps
  \colorlet{chord}{blue!70!black}
  \colorlet{hard}{red!80!black}
  \colorlet{pencil}{green!45!black}
  % axes
  \draw[->,gray] (-3.0,0) -- (3.55,0) node[right,black] {$X_v$};
  \draw[->,gray] (0,-4.05) -- (0,5.15) node[above,black] {$Y_v$};
  % the cubic, parametrised as x=e+s^2, y=s*sqrt(x^2+e x+e^2-3)
  \draw[thick,samples=181,smooth,domain=-2.2:2.3,variable=\s]
     plot ({-2.1038+\s*\s},{\s*sqrt((-2.1038+\s*\s)^2+(-2.1038)*(-2.1038+\s*\s)+1.4260)});
  \node at (-2.65,0.75) {$E_\tau^{(v)}$};
  % vertical line X_v=X_*: the hard Bethe equation
  \draw[hard,thick] (\Xs,-3.0) -- (\Xs,3.25);
  \node[hard,above left] at ({\Xs+0.12},3.2) {$\Pi^{\frac12}=-1$};
  % chord and mirror chord
  \draw[chord,thick] ({\Xs-2.3},{-2.3*\m}) -- ({\Xs+3.55},{3.55*\m});
  \draw[chord,thick,dashed] ({\Xs-2.3},{2.3*\m}) -- ({\Xs+3.55},{-3.55*\m});
  \node[chord,right] at ({\Xs+3.55},{3.55*\m}) {$L_\nu$};
  \node[chord,right] at ({\Xs+3.55},{-3.55*\m}) {$L_{-\nu}$};
  % a generic line of the pencil, Pi^{1/2}=eps
  \draw[pencil,thick,densely dashed] ({\Xs-1.55},{-1.55*\k}) -- ({\Xs+3.8},{3.8*\k});
  \node[pencil,above left] at ({\Xs+3.8},{3.8*\k}) {$\ell_\varepsilon$};
  % flavour points P_j (full dots) and their mirror images -P_j (hollow dots)
  \foreach \x/\y/\lab/\pos in {-1.9189/-1.3004/P_1/above left, 0.6564/1.1461/P_2/below right, 2.1649/2.5792/P_3/below right}{
     \draw[chord,fill=white] (\x,-\y) circle (1.7pt);
     \fill[chord] (\x,\y) circle (1.7pt) node[\pos=-1pt] {$\lab$};
  }
  % the three points of L_eps on the cubic
  \foreach \x/\y in {-1.7933/-1.6163, 0.4589/1.3115, 3.0245/4.6468}{
     \fill[pencil] (\x,\y) +(-1.9pt,-1.9pt) rectangle +(1.9pt,1.9pt);
  }
  \tikzset{plab/.style={pencil,fill=white,inner sep=1pt,rounded corners=1pt}}
  \node[plab,anchor=north] at (-2.22,-2.07) {$v_1(\varepsilon)$};
  \node[plab,anchor=south east] at (0.36,1.48) {$v_2(\varepsilon)$};
  \node[plab,anchor=west] at (3.12,4.62) {$v_3(\varepsilon)$};
  % the real easy solution: the real half-period, on Y_v=0
  \fill (-2.1038,0) circle (2pt) node[below left=-0.5pt] {$e_2$};
  \node[above] at (2.75,0.02) {$\Pi^{\frac12}=+1$};
  % hard solutions
  \fill[hard] (\Xs,2.1175) circle (2pt) node[above right=-1pt] {$v_\ast$};
  \fill[hard] (\Xs,-2.1175) circle (2pt) node[below right=-1pt] {$-v_\ast$};
  % base point (X_*,0) of the pencil
  \draw[hard,fill=white,thick] (\Xs,0) circle (2pt);
  \node[hard] at ({\Xs-0.2},-0.5) {$X_\ast$};
\end{tikzpicture}%
}}
  \caption{The pencil of lines through the point $(X_v,Y_v)=(X_\ast,0)$, drawn on the real section of figure~\ref{fig:chord}. The level sets $\Pi^{\half}=\varepsilon$ are the lines $\ell_\varepsilon$ of the pencil~\eqref{pencil}. These include the line $Y_v=0$ ($\varepsilon=1$), which gives the easy solutions; the line $X_v=X_\ast$ ($\varepsilon=-1$), which gives the hard solutions $\pm v_\ast$ and the point at infinity $v=0$; the flavour chord $L_\nu=\ell_0$; and its mirror image $L_{-\nu}=\ell_\infty$. A generic line $\ell_\varepsilon$ (dashed green) meets the cubic at three points $v_k(\varepsilon)$. The pencil lemma states that $\prod_k G\big(v_k(\varepsilon)\big)$ is the same for all the lines of the pencil.}
  \label{fig:pencil}
\end{figure}
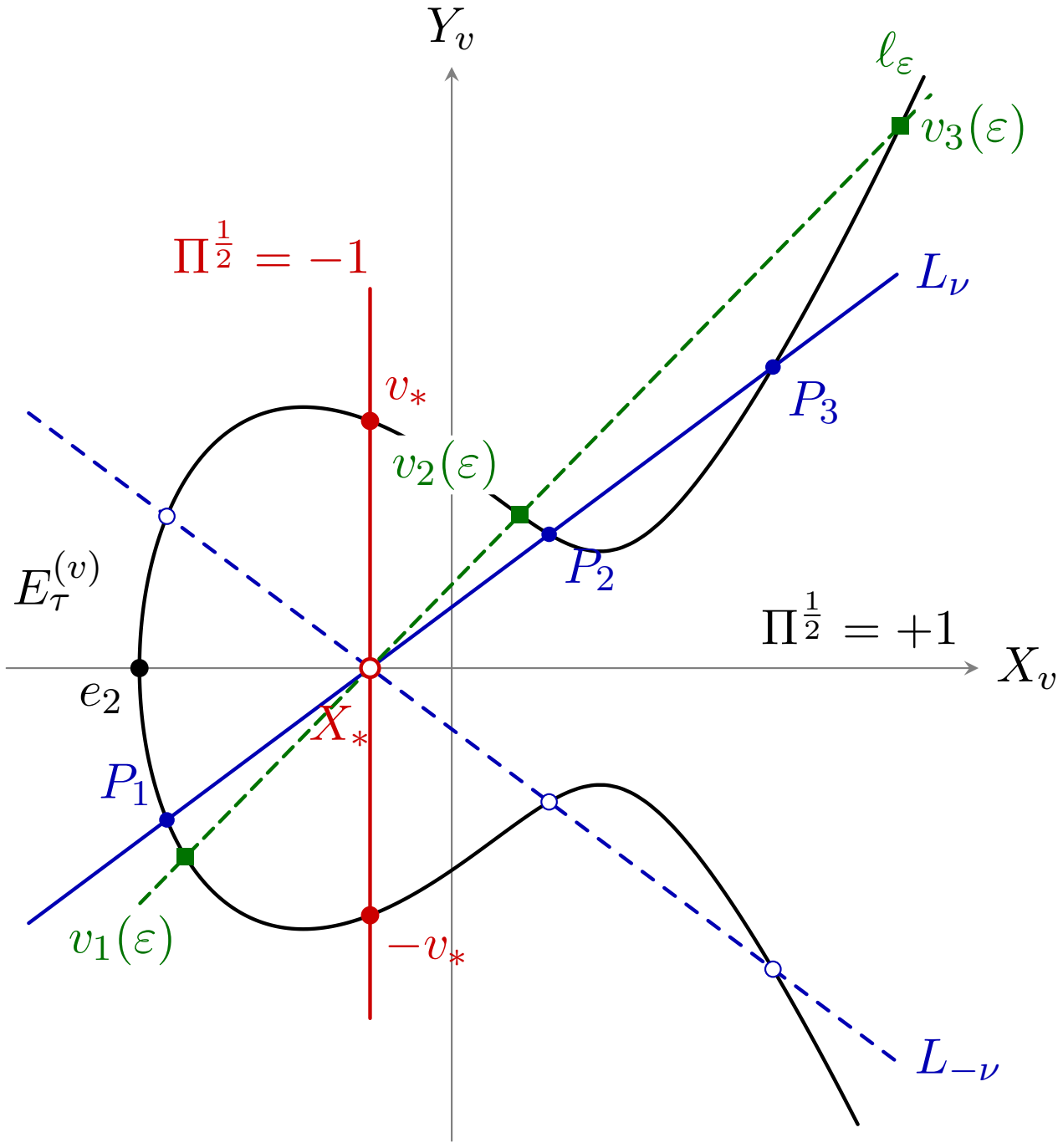

\medskip
\noindent {\bf The pencil lemma.} Unlike for the handle-gluing operator, the transcendental quantity \(v_\ast\) does not drop out of \(\CF_\ast\) in an obvious way, but it can be removed from its square:
\begin{equation}\label{F hard}
    \CF_\ast^{\,2}=\mathfrak{F}_1^{\,2}~,\qquad\qquad \mathfrak{F}_1^{\,2}=\frac{\mathfrak{F}_2\,\mathfrak{F}_3\,\mathfrak{F}_4}{\mathfrak{F}_0^{\,3}}=\prod_{j=1}^3\,\prod_{a=2}^4\CF^\Phi(\nu_j+\omega_a)\,\CF^\Phi(\nu_j-\omega_a)~.
\end{equation}
This is the analogue for the fibering operator of~\eqref{H hard}, with \(\mathfrak{F}_1\) playing the role of \(F_1=\theta_2\theta_3\theta_4/\eta^3\). 
Indeed, by the duplication formula~\eqref{eq: theta duplication}, we have $F_1(\nu)=\theta_1(2\nu)/\theta_1(\nu)$, and the six half-period factors in~\eqref{F hard} combine in the same way, by the product formula~\eqref{eq: def elliptic gamma}. The data of the hard vacua then read
\be\label{hard closed forms}
\CH\Big|_{\rm hard}=-\,8\,\prod_{j=1}^3\left[\frac{\theta_1(2\nu_j)}{\theta_1(\nu_j)}\right]^{1-r_j}~,\qquad\qquad \CF_\ast^{\,2}=\mathfrak{F}_1^{\,2}=\prod_{j=1}^3\frac{\Gamma_0(2\nu_j)}{\Gamma_0(\nu_j)^2}~.
\ee
In particular, $\mathfrak{F}_1^{\,2}$ has a simple zero at $\nu_j=\omega_3$ and at $\nu_j=\omega_4$, while it is regular and non-vanishing at $\nu_j=\omega_2$, so that its square root $\mathfrak{F}_1$ changes sign around the first two loci only. 
The relation~\eqref{F hard} follows from the geometry of figure~\ref{fig:pencil}. By~\eqref{Pihalf rational}, the level sets $\Pi^{\half}(v)=\varepsilon$ are the lines
\be\label{pencil}
\ell_\varepsilon~:\quad (1-\varepsilon)\,\kappa_2\,(X_v-X_\ast)+(1+\varepsilon)\,\kappa_3\,Y_v=0~,\qquad \varepsilon\in\mathbb{P}^1~,
\ee
which form the pencil of lines through the point $(X_\ast,0)$. In particular, the flavour chord and its mirror image are $L_\nu=\ell_0$ and $L_{-\nu}=\ell_\infty$. Each $\ell_\varepsilon$ meets the cubic at three points $v_k(\varepsilon)$, $k=1,2,3$, which sum to zero modulo periods. For $\varepsilon=1$, the line $Y_v=0$ gives the three half-periods $\omega_a$. For $\varepsilon=-1$, the vertical line $X_v=X_\ast$ gives $\pm v_\ast$ together with the point at infinity, $v=0$. We then have the following:

\smallskip
\noindent {(Pencil lemma.)} {\it The product $\prod_{k=1}^3G\big(v_k(\varepsilon)\big)$ over the three points of $\ell_\varepsilon$ is independent of $\varepsilon$, provided the lifts $v_k(\varepsilon)\in\C$ are chosen continuously with $\sum_kv_k=0$ at $\varepsilon=-1$.}

\smallskip
\noindent To show this, note that the fibering operator and the flux operator are the $\tau$- and $u$-derivatives of the same twisted superpotential, so that $\partial_v\log G=\partial_\tau\log\Pi^{\half}$. Differentiating $\Pi^{\half}(v_k;\tau)=\varepsilon$ with respect to $\varepsilon$ and $\tau$ gives $\partial_\tau\Pi^{\half}(v_k)\,\partial_\varepsilon v_k=-\partial_\tau v_k$, and therefore
\be
\frac{d}{d\varepsilon}\sum_{k=1}^3\log G(v_k)=\frac{1}{\varepsilon}\sum_{k=1}^3\partial_\tau\Pi^{\half}(v_k)\,\partial_\varepsilon v_k=-\frac{1}{\varepsilon}\,\partial_\tau\big(v_1+v_2+v_3\big)~.
\ee
Since the zeros of the elliptic function $\Pi^{\half}-\varepsilon$ sum to the sum of its poles, $-\sum_j\nu_j=0$, modulo periods, the continuous lift $\sum_kv_k$ is a constant lattice vector, which vanishes at $\varepsilon=-1$. Hence the right-hand side vanishes. Comparing $\varepsilon=-1$ and $\varepsilon=1$, with the lifts $\big(-\half,\frac{1+\tau}{2},-\frac\tau2\big)$ at $\varepsilon=1$, which sum to zero, and using that $G$ is even, we find
\be\label{G identity}
G(0)\,G(v_\ast)\,G(-v_\ast)=G(\omega_2)\,G(\omega_3)\,G(\omega_4)~.
\ee
Since $G(0)=\mathfrak{F}_0^{\,2}$, $G(-v_\ast)=G(v_\ast)$ and $\CF_\ast=\mathfrak{F}_0\,G(v_\ast)$, this is precisely~\eqref{F hard}.

\medskip
\noindent {\bf Partition function on \(S^1\times\CM_{g,p}\).} We can now evaluate the supersymmetric partition function
\begin{equation}\label{Z fibered def}
    Z_{S^1 \times \CM_{g,p}} = \sum_{\hat u \in \CS_{BE}} \CH(\hat u)^{g-1}\, \CF(\hat u)^p~.
\end{equation}
The easy vacua contribute as before, with each block dressed by \(\mathfrak{F}_a^{\,p}\). For the hard vacua, the signs in~\eqref{F hard orbit} give \(2\big(1+(-1)^p\big)\CF_\ast^{\,p}\,\CH|_{\rm hard}^{g-1}\). For \(p\) odd the four hard vacua cancel in pairs, while for \(p\) even only \(\CF_\ast^{\,2}\) enters. Using~\eqref{F hard}, we then obtain
\begin{equation}\label{Z fibered blocks}
    Z_{S^1 \times \CM_{g,p}}=(-1)^{g-1}\left[\,2\sum_{a=2}^4\mathfrak{F}_a^{\,p}\,\mathfrak{B}_a+4\,\delta_{p\bmod 2,0}\,\mathfrak{F}_1^{\,p}\,\mathfrak{B}_1\right]~,
\end{equation}
which reduces to~\eqref{Z blocks} for \(p=0\). Under $T$, we have $\mathfrak{F}_3\leftrightarrow\mathfrak{F}_4$, with $\mathfrak{F}_2$ and $\mathfrak{F}_1^{\,2}$ invariant, in agreement with the $T$-invariance discussed in section~\ref{subsec: anomalies modularity}. Since the fibering operator is independent of the \(R\)-charges and of the flavour fluxes, the latter are included exactly as before, with \(\mathfrak{p}_j=(1-r_j)(g-1)-\mathfrak{n}_j\). In particular, for \(p\) odd the partition function is a sum over the easy vacua only, in agreement with earlier literature which found that the superconformal index could be computed from the `reduced' Bethe equations only --- that is, from the $\varepsilon=+1$ universe. 

\medskip
\noindent {\bf Topological operators on \(S^1\times\CM_{g,p}\).} The topological operators are inserted as above. For the one-form symmetry operator, the sign \(\Pi^{\frac{1}{2}}=-1\) at the hard vacua gives
\begin{equation}\label{Pi1 fibered}
    \left\langle \Pi_{(1)}\right\rangle_{\CM_{g,p}}
    =(-1)^{g-1}\left[\,2\sum_{a=2}^4\mathfrak{F}_a^{\,p}\,\mathfrak{B}_a-4\,\delta_{p\bmod 2,0}\,\mathfrak{F}_1^{\,p}\,\mathfrak{B}_1\right]~.
\end{equation}
For \(p\) odd, the insertion of \(\Pi_{(1)}\) has no effect. This is as expected, since the torus fibre of \(S^1\times\CM_{g,p}\) is trivial in homology with \(\mathbb{Z}_2\) coefficients when \(p\) is odd. For the zero-form symmetry operators wrapping one-cycles of \(\Sigma_g\), the fibering operator takes the same value on the two vacua fixed by the shift $\omega$ modulo the Weyl group, \(\CF(\hat u+\omega)=\CF(-\hat u)=\CF(\hat u)\) for \(\hat u\in\CS_{BE}^{(\omega)}\), and we simply dress~\eqref{UV blocks}:
\begin{equation}\label{UV fibered}
    \left\langle \Pi_{(1)}^\sflux\,\bm{\CU}_{(0)}^{\bm{\delta}_A}\,\bm{\CV}_{(0)}^{\bm{\delta}_B}\right\rangle_{\CM_{g,p}} =
    \begin{cases}
      (-1)^{g-1}\,2\,\mathfrak{F}_a^{\,p}\,\mathfrak{B}_a & \text{if } \omega^{(i)}\in\lbrace 0,\omega_a\rbrace \text{ for all } i~, \\
      0 & \text{otherwise}~,
   \end{cases}
\end{equation}
for \((\bm{\delta}_A,\bm{\delta}_B)\neq 0\).

\medskip
\noindent {\bf The $\tflux=1$ sector.} Finally, consider the sector with 't~Hooft flux $\tflux=1$ through the torus spanned by the $S^1$ and the fibre of $\CM_{g,p}$. In this background, each component of the adjoint chiral multiplet $\Phi_i$ is antiperiodic along one or both of these circles. The KK towers are therefore shifted by half-periods, and the one-loop determinant becomes
\begin{equation}\label{Ztilde Phi}
\begin{aligned}
\tilde{Z}^{\Phi_i}_{S^1 \times \CM_{g,p}}(\nu_i;\tau) &= \prod_{n,m\in\mathbb{Z}}\left(\frac{1}{\nu_i+n+\frac12+m\tau} \right)^{pm-\mathfrak{p}_i}
      \left(\frac{1}{\nu_i+n+\frac12+(m+\frac12)\tau} \right)^{p(m+\frac12)-\mathfrak{p}_i}\\
   &\qquad\qquad\times\left(\frac{1}{\nu_i+n+(m+\frac12)\tau} \right)^{p(m+\frac12)-\mathfrak{p}_i} \\
   &=\prod_{a=2}^4\Big[\CF^\Phi(\nu_i+\omega_a)\,\CF^\Phi(\nu_i-\omega_a)\Big]^{\frac{p}{2}}\;\Big[i\,F_1(\nu_i)\Big]^{\mathfrak{p}_i}~,
\end{aligned}
\end{equation}
where we regularised the three towers symmetrically. The fibering operators appear with the power $\frac{p}{2}$, which requires an explanation when $p$ is odd. Without 't~Hooft flux, the KK mode with momenta $(n,m)$ along the two circles is a section of
\begin{equation}
    L \otimes L_R^{\,r} \otimes \CL_1^{\,n}\otimes\CL_2^{\,m}~,
\end{equation}
where \(L\) is the gauge bundle, \(L_R\) the \(R\)-symmetry bundle, and \(\CL_1\), \(\CL_2\) are the KK line bundles. On \(S^1\times \CM_{g,p}\) they have degrees \(\deg\CL_1=0\) and \(\deg\CL_2=p\). A mode that is antiperiodic along the fibre has \(m\in\mathbb{Z}+\frac12\), so it is a section of a square root of \(\CL_2\), which exists if and only if \(p\) is even. Equivalently, the fibre class has order \(p\) in \(H_1(\CM_{g,p},\mathbb{Z})\). For \(p\) odd it is trivial mod~2, so \(\int B\) vanishes on the torus for every \(B\) and there is no \(\tflux=1\) background to begin with. For \(p\) even, we define the fibering operator of the \(\tflux=1\) sector by
\begin{equation}\label{F tilde}
    \tilde{\CF}(\nu;\tau)^2\equiv \prod_{j=1}^3\, \prod_{a=2}^4\CF^\Phi(\nu_j+\omega_a)\, \CF^\Phi(\nu_j-\omega_a) =\mathfrak{F}_1^{\,2}~,
\end{equation}
which is the square of the fibering operator at the hard vacua, by~\eqref{F hard}. Only its square enters, so the sign ambiguity of $\mathfrak{F}_1$ plays no role. The vector multiplet contribution is unchanged, and the $\tflux=1$ sector on \(S^1\times\CM_{g,p}\) contributes
\begin{equation}\label{Ztilde fibered}
    \tilde{Z}_{S^1\times \CM_{g,p}} (\nu;\tau)=\delta_{p\bmod 2,0}\;\tilde{\CF}(\nu;\tau)^p\,\tilde{Z}_{T^2\times \Sigma_g} (\nu;\tau)=\delta_{p\bmod 2,0}\;(-1)^{g-1}\,16^{1-g}\,\mathfrak{F}_1^{\,p}\,\mathfrak{B}_1~.
\end{equation}
As on \(T^2\times\Sigma_g\), this sector is governed by the hard block \(\mathfrak{B}_1\). It is absent for \(p\) odd, which is exactly when the hard vacua cancel out of~\eqref{Z fibered blocks}. 
For \(p\) even, the remaining topological operators act as on \(T^2\times\Sigma_g\), and summing over the insertions of \(\Pi_{(1)}\) we have
\begin{equation}\label{XUV fibered}
    \sum_{\sflux\in\mathbb{Z}_2}\left\langle \Pi_{(1)}^\sflux\,\bm{\CU}_{(0)}^{\bm{\delta}_A}\,\bm{\CV}_{(0)}^{\bm{\delta}_B}\,\CX_{(-1)}\right\rangle_{\CM_{g,p}} = \kron{p}{2}\;(-1)^{g-1}\,2^{3-2g}\,\mathfrak{F}_1^{\,p}\,\mathfrak{B}_1~,
\end{equation}
generalising~\eqref{XUV blocks}.

\medskip
\noindent {\bf The special case $(g,p)=(0,2)$.} On $S^1\times L(2,1)$, we can check the relative sign in~\eqref{Ztilde blocks} by comparing to the lens space index of~\cite{Razamat:2013opa}. Let us take $\mathfrak p=(-1,-1,1)$, $\nu=\frac{\tau}{3}(1,1,-2)$ and $q=x^2$. Fixing the overall sign so that $Z_{1,1}=2+O(x^{4/3})$, we have $Z_{1,1}=-Z_{S^1\times\CM_{0,2}}$ and $Z_{-1,1}=-\langle\Pi_{(1)}\rangle_{\CM_{0,2}}$ in the notation of~\cite{Razamat:2013opa}, and both expansions agree with their eq.~(3.16). With the same overall sign,~\eqref{XUV fibered} gives $Z_{-1,-1}=8\,\mathfrak{F}_1^{\,2}\,\mathfrak{B}_1$, which expands as 
\be
Z_{-1,-1}=\prod_{n=1}^\infty\big(1-x^{2n\ov 3}\big)^{3n\,\chi(n)}=1-3x^{2/3}+9x^{4/3}-19x^2+27x^{8/3}-18x^{10/3}-34x^4+\cdots~,
\ee
with $\chi(n)=1,-1,0$ for $n=1,2,0$ mod $3$, respectively, again in agreement with their eq.~(3.16).  Indeed, for $\tflux=1$ the almost-commuting holonomies satisfy $\tilde U^2=-1$, so that only this sector contributes to the sum in~\eqref{XUV fibered}. The other choice of sign for the vector multiplet would give $-Z_{-1,-1}$.%
\footnote{The counterterm $(-1)^{\int B\cup c_1(L_R)}$ precisely changes this sign, since $c_1(L_R)=-1$ mod $2$ on $L(2,1)$. One could exclude it by requiring the counterterms to extend to arbitrary $SU(4)_R$ backgrounds, regularly at vanishing masses. The only remaining $B$-dependent phase on a spin manifold is then $(-1)^{\frac12\int\mathfrak P(B)}$ (see {\it e.g.}~\cite{Wan:2018bns}), which is trivial on the flat $SO(3)$ bundle. Setting the masses to zero alone does not imply this requirement, since the twist still singles out $L_R$.}

%%%%%%%%%%%%%%
%%%%%%%%%%%%%%
\subsection{Superconformal index and its Schur limit}\label{subsec: index}

We conclude this section by studying the $S^3\times S^1$ partition function in more detail. In particular, we show that one can recover the known closed-form formula for the Schur index of $SU(2)$ $\CN=4$ SYM~\cite{Bourdier:2015wda,Pan:2021mrw,Hatsuda:2022xdv} from the sum over Bethe vacua.

\medskip
\noindent {\bf Superconformal index.} The superconformal index~\cite{Romelsberger:2005eg,Kinney:2005ej} counts the protected operators of the \(\CN=4\) theory, weighted by their charges, and it is computed by the partition function on \(S^3\times S^1\). This is the geometry \(S^1\times\CM_{g,p}\) with \((g,p)=(0,1)\), so that the index is a special case of the Bethe sum~\eqref{Bethe sum general}, up to the choice of gauge for the \(R\)-symmetry mentioned in section~\ref{subsec: A-model review}. Let us first explain this point. The \(A\)-twist~\eqref{Atiwst P} identifies \(L_R\) with \(\sqrt{K}\), so that on \(S^1 \times \CM_{g,p}\) we have
\begin{equation}
    c_1(L_R) = \frac{1}{2}c_1(K) = g-1 \;\;{\rm mod}\;\, p~.
\end{equation}
Generically, \(L_R\) is topologically non-trivial and the \(R\)-charges must be quantised, as in the integrality condition discussed below~\eqref{pj def}. This is in contrast with superconformal field theories on \(S^3\times S^1\), where the \(R\)-symmetry gauge field is topologically trivial and the \(R\)-charges can be real numbers --- in particular, the superconformal $R$-charges are \(r_j=\frac{2}{3}\). For \((g,p)=(0,1)\), we have \(c_1(L_R)=0\) in 4d and we can move to a gauge where \(A^{(R)}\) is topologically trivial on the $S^2$ base of the Hopf fibration. This is done by a large gauge transformation along the circle fibre of \(\CM_{0,1}=S^3\), that is, along the \(A\)-cycle of \(T^2\),
\begin{equation}
    (\nu_R,\mathfrak{n}_R)\sim (\nu_R+\tau,\, \mathfrak{n}_R+1)~,
\end{equation}
which is the \(U(1)_R\) analogue of the flavour transformation \((\nu+\mu\tau,\mathfrak{p})\sim(\nu,\mathfrak{p}+\mu)\) of section~\ref{subsec: anomalies modularity} at \(p=1\). It takes us from the \(A\)-twist gauge, \((\nu_R,\mathfrak{n}_R)=(0,-1)\), to the physical gauge, \((\nu_R,\mathfrak{n}_R)=(\tau,0)\). In this gauge, the chiral multiplets only enter through the variables~\eqref{def Deltaj}, which now read
\begin{equation}\label{Delta def}
    \Delta_j=\nu_j+r_j\,\tau~,\qquad\qquad \sum_{j=1}^3\Delta_j=2\tau~,
\end{equation}
and which are the standard chemical potentials of the \(\CN=4\) index at \(\mathbf{p}=\mathbf{q}=q=e^{2\pi i\tau}\). In this gauge the \(r_j\) need not be integers, and a change of the \(R\)-charges can be absorbed into the \(\nu_j\). Correspondingly, the partition functions~\eqref{Z fibered def} at \((g,p)=(0,1)\), computed with any integer \(R\)-charges \(r_j\), are all given by the same function of the \(\Delta_j\), up to the factor of automorphy~\eqref{j factor} --- changing \(r_j\) by \(\mu_j\), with \(\mu\in\Lambda_F\), is the large gauge transformation~\eqref{Z Mgp elliptic} at \(p=1\). Up to such a prefactor, which depends only on \(\nu\) and \(\tau\) and is governed by the 't Hooft anomalies, this function is the superconformal index. It is given by the Bethe sum~\eqref{Bethe sum general} at \((g,p)=(0,1)\), \(\sum_{\hat u}\CF(\hat u)\,\CH(\hat u)^{-1}\), written in the physical gauge~\cite{Closset:2017bse,Benini:2018mlo}:
\begin{equation}\label{index bethe sum}
    \CI(\Delta;\tau)=\sum_{\hat u\in\CS_{BE}}\frac{(q;q)_\infty^2}{\partial_u^2\CW(\hat u)}\;\frac{\prod_{j=1}^3\Gamma_e(\Delta_j)\,\Gamma_e(\Delta_j+2\hat u)\,\Gamma_e(\Delta_j-2\hat u)}{\Gamma_e(2\hat u)\,\Gamma_e(-2\hat u)}~.
\end{equation}
Here \(\Gamma_e(z)\equiv\Gamma(z,\tau,\tau)\), so that the contribution \(\CF^\Phi\) of each chiral multiplet to the fibering operator~\eqref{F def} becomes \(\Gamma_0(\Delta_j-\tau)=\Gamma_e(\Delta_j)\). The sum is over the ten Bethe vacua of section~\ref{subsec: SU2 Bethe vacua}, for any choice of \(\nu_j=\Delta_j-r_j\tau\) with integer \(r_j\), for instance \(\nu=(\Delta_1-\tau,\Delta_2-\tau,\Delta_3)\). The choice does not matter, since the Bethe equation~\eqref{EBE SU2} is invariant under the shifts~\eqref{flavour lattice}.

Since \(p=1\) is odd, the four hard vacua cancel out of~\eqref{index bethe sum} because of the signs~\eqref{F hard orbit}, exactly as in~\eqref{Z fibered blocks}, and only the \(\varepsilon=+1\) universe contributes. This is how the `reduced' Bethe equations of~\cite{Benini:2018mlo,Hong:2018viz,Benini:2021ano} arise from the full \(SU(2)\) Bethe sum. It goes hand in hand with the absence of a \(\tflux=1\) sector for \(p\) odd, see~\eqref{Ztilde fibered}, in agreement with the fact that the index is insensitive to the global form of the gauge group~\cite{Razamat:2013opa}. Each pair of easy vacua above \(v=\omega_a\) contributes twice the same term. At \(v=\omega_a\), the vector multiplet factor and the Hessian~\eqref{hessian easy} read
\begin{equation}\label{index ingredients}
    \frac{(q;q)_\infty^2}{\Gamma_e(\omega_a)\,\Gamma_e(-\omega_a)}=q^{-\frac{1}{4}}\,\theta_1(\omega_a)^2~,\qquad\qquad
    H_a(\Delta)\equiv\partial_u^2\CW\Big|_{v=\omega_a}=\frac{4i}{\pi}\sum_{j=1}^3\frac{\theta_a'(\Delta_j)}{\theta_a(\Delta_j)}-16~,
\end{equation}
where the shift by \(-16\) appears because \(\sum_j\Delta_j=2\tau\) instead of \(\sum_j\nu_j=0\). In terms of the functions~\eqref{defs F and h}, we have \(H_a(\Delta)=-\frac{8i\,\eta^3}{\theta_a(0)}\,h_a(\nu)\). We then obtain the index as a sum of three terms:
\begin{equation}\label{index three terms}
    \CI(\Delta;\tau)=2\sum_{a=2}^4\frac{q^{-\frac{1}{4}}\,\theta_1(\omega_a)^2}{H_a(\Delta)}\;\prod_{j=1}^3\Gamma_e(\Delta_j)\,\Gamma_e(\Delta_j+\omega_a)\,\Gamma_e(\Delta_j-\omega_a)~.
\end{equation}
This is manifestly symmetric in the \(\Delta_j\). It is the special case \((g,p)=(0,1)\) of the block formula~\eqref{Z fibered blocks},
\begin{equation}\label{index blocks}
    Z_{S^3\times S^1}=-2\sum_{a=2}^4\mathfrak{F}_a\,\mathfrak{B}_a=-\frac{1}{4}\sum_{a=2}^4\frac{\mathfrak{F}_a}{h_a(\nu)}\,\prod_{j=1}^3F_a(\nu_j)^{r_j-1}~,
\end{equation}
rewritten in terms of the \(\Delta_j\) and stripped of its vacuum-independent prefactor. Expanding~\eqref{index three terms} at \(q=t^3\) and \(e^{2\pi i\Delta_j}=t^2\), we find
\begin{equation}
\begin{aligned}
    \CI=1&+6t^4-6t^5-7t^6+18t^7+6t^8-36t^9+6t^{10}+84t^{11}-80t^{12}-132t^{13}+309t^{14}\\   &-18t^{15}-567t^{16}+516t^{17}+613t^{18}-1392t^{19}-180t^{20}+2884t^{21}+O(t^{22})~,
\end{aligned}
\end{equation}
in agreement with the expansion in~\cite{Benini:2021ano}, whose Bethe ansatz formula is the sum over the three solutions of the reduced Bethe equations in the variable \(v=2u\).

\medskip
\noindent {\bf Schur limit.} The Schur limit corresponds to \(\Delta_3=\tau\) and \(\Delta_1+\Delta_2=\tau\). On this locus the gauge flux operator is identically \(1\), so that the Bethe equation is satisfied for any \(u\) and the Bethe vacua are no longer isolated. Correspondingly, all three Hessians in~\eqref{index three terms} vanish. The index itself is finite, however, and we recover it as a limit. The Schur locus is one-dimensional, and we parametrise it by \(m\equiv\Delta_1\), which is related to the chemical potential \(b\) of the \(SU(2)_F\) flavour symmetry by \(m=b+\frac{\tau}{2}\). We keep \(m\) generic in the intermediate steps, since some of them are singular at \(b=0\), where \(m=\omega_4\). We approach the Schur locus as
\begin{equation}\label{Schur parametrisation}
    \Delta_1=m~,\qquad \Delta_2=\tau-m-\epsilon~,\qquad \Delta_3=\tau+\epsilon~,\qquad\quad \epsilon\to0~.
\end{equation}
Now write~\eqref{index three terms} as \(\CI=2\sum_a N_a(\epsilon)/H_a(\epsilon)\). Let us introduce the logarithmic derivatives of the four Jacobi theta functions,
\begin{equation}\label{Schur g def}
    \mathsf{g}_a(z)\equiv\frac{\theta_a'(z)}{\theta_a(z)}~,\qquad a=1,2,3,4~,
\end{equation}
which are odd and satisfy \(\mathsf{g}_a(z+\tau)=\mathsf{g}_a(z)-2\pi i\). In particular, \(\mathsf{g}_1=\theta_1'/\theta_1\) has a simple pole at \(z=0\), while \(\mathsf{g}_{2,3,4}\) are regular there. The numerator and denominator then read
\begin{equation}\label{Schur N and H}
\begin{aligned}
    N_a(\epsilon)&=q^{-\frac{1}{4}}\,\theta_1(\omega_a)^2\prod_{\omega\in\lbrace 0,\,\omega_a,\,-\omega_a\rbrace}\Gamma_e(m+\omega)\;\Gamma_e(\tau-m-\epsilon+\omega)\;\Gamma_e(\tau+\epsilon+\omega)~,\\
    H_a(\epsilon)&=\frac{4i}{\pi}\Big[\mathsf{g}_a(\epsilon)-\mathsf{g}_a(m+\epsilon)+\mathsf{g}_a(m)\Big]~.
\end{aligned}
\end{equation}
Since \(H_a\) vanishes linearly at \(\epsilon=0\), we need the first two orders of each in \(\epsilon\). For \(a=2,3,4\), let us introduce the notation
\begin{equation}\label{d def}
    \wp_a\equiv\wp(m)-e_a~,\qquad\qquad \rho_a\equiv\frac{\wp'(m)}{2\,\wp_a}=\mathsf{g}_a(m)-\mathsf{g}_1(m)~,\qquad\qquad d_a\equiv\prod_{b\neq a}(e_a-e_b)~,
\end{equation}
where the second expression for \(\rho_a\) is the logarithmic derivative of~\eqref{eq: wp minus e}. The half-period formula~\eqref{Gamma0 Mobius} then reads \(\wp(m\pm\omega_a)-e_a=d_a/\wp_a\).

\smallskip
\noindent {\it Expansion in \(\epsilon\).} For the Hessian, using \(\mathsf{g}_a'(z)=-\wp(z+\omega_a)+\text{const.}\) and~\eqref{Gamma0 Mobius}, we find
\begin{equation}\label{Schur H}
    H_a(\epsilon)=\frac{4i}{\pi}\,\frac{\epsilon\,d_a}{\wp_a}\,\Big[1-\epsilon\,\rho_a+O(\epsilon^2)\Big]~.
\end{equation}
For the numerator, using \(\Gamma_e(z)\,\Gamma_e(2\tau-z)=1\) and~\eqref{eq: wp difference} at leading order, we find
\begin{equation}\label{Schur N}
    N_a(\epsilon)=\frac{C}{\wp_a}\,\Big[1+\epsilon\,S_a+O(\epsilon^2)\Big]~,\qquad\qquad C\equiv\frac{4\pi^2 i\,\eta^9\,e^{-3\pi im}}{\theta_1(m)^3}~,
\end{equation}
with \(S_a \equiv \partial_\epsilon \log N_a(\epsilon)|_{\epsilon=0}\). Each of the three terms of the index then has a simple pole at \(\epsilon=0\):
\begin{equation}\label{Schur expansion}
    \CI=\frac{\pi C}{2i}\,\sum_{a=2}^4 \frac{1}{d_a}\left[\frac{1}{\epsilon}+S_a+\rho_a\right]+O(\epsilon)~.
\end{equation}

\smallskip
\noindent {\it The coefficient \(S_a\).} Since \(\Gamma_e(z)=\Gamma_0(z-\tau)\), the coefficient \(S_a\) is given in terms of the function \(f(z)\equiv\partial_z\log\Gamma_0(z;\tau)\) which is defined in \eqref{eq: Gamma0 log derivative} and is regular at $z=0$:
\begin{equation}\label{Schur S}
    S_a=\sum_{\omega\in\lbrace 0,\,\omega_a,\,-\omega_a\rbrace}\Big[f(\omega)-f(m-\omega)\Big]~.
\end{equation}
The term \(\omega=0\) is independent of \(a\). For \(\omega=\pm\omega_a\), we use~\eqref{Gamma0 Mobius} and \(\mathsf{g}_1(m\pm\omega_a)=\mathsf{g}_a(m)\pm \mathsf{g}_1(\omega_a)\); the terms \(e_a\) and \(\mathsf{g}_1(\omega_a)^2\) then cancel between \(f(\pm\omega_a)\) and \(f(m\mp\omega_a)\). Inserting \(\mathsf{g}_a(m)=\mathsf{g}_1(m)+\rho_a\), we find
\begin{equation}\label{Schur S reduced}
    4\pi i\,S_a=2\,\mathsf{g}_a(m)^2-\frac{2\,d_a}{\wp_a}+\ldots=4\,\mathsf{g}_1(m)\,\rho_a+2\,\rho_a^2-\frac{2\,d_a}{\wp_a}+\ldots~,
\end{equation}
where the ellipses stand for terms independent of \(a\).

\smallskip
\noindent {\it Sum over the easy vacua.} The dependence on \(a\) is now rational in \(e_a\), and the sum over \(a\) is evaluated with three elementary identities:
\begin{equation}\label{Schur sums}
    \sum_{a=2}^4 \frac{1}{d_a} = 0~,\qquad\qquad \sum_{a=2}^4 \frac{\rho_a}{d_a}=\frac{2}{\wp'(m)}~,\qquad\qquad \sum_{a=2}^4 \frac{1}{d_a}\Big(\rho_a^2-\frac{d_a}{\wp_a}\Big)=0~.
\end{equation}
They follow from the partial fraction decomposition
\begin{equation}\label{Schur partial fractions}
    \sum_{a=2}^4 \frac{1}{d_a}\,\frac{1}{x-e_a}=\frac{1}{(x-e_2)(x-e_3)(x-e_4)}~,
\end{equation}
whose right-hand side is equal to \(4/\wp'(m)^2\) at \(x=\wp(m)\) --- the first identity is its leading behaviour at large \(x\), the second is~\eqref{Schur partial fractions} at \(x=\wp(m)\), and the third follows from its derivative with respect to \(x\), together with \(\sum_a(x-e_a)^{-1}=\partial_x\log\prod_a(x-e_a)\). The first identity cancels the poles of~\eqref{Schur expansion} between the three easy sectors, so that the limit \(\epsilon\to0\) is finite, and it removes all the terms independent of \(a\). By the other two, only the terms linear in \(\rho_a\) contribute:
\begin{equation}\label{Schur sum 3}
    \sum_{a=2}^4 \frac{S_a+\rho_a}{d_a} = \frac{2}{\wp'(m)}\,\Big[1+\frac{\mathsf{g}_1(m)}{i\pi}\Big]~.
\end{equation}
Inserting this into~\eqref{Schur expansion}, we obtain
\begin{equation}\label{Schur intermediate}
    \CI_{\rm Schur}=-\frac{C}{\wp'(m)}\,\Big[\mathsf{g}_1(m)+i\pi\Big]~.
\end{equation}
Finally, using~\eqref{eq: wp prime theta}, \(\theta_1'(0)=2\pi\eta^3\) and \(m=b+\frac{\tau}{2}\), we find
\begin{equation}\label{Schur result}
    \CI_{\rm Schur}=\frac{i\,e^{-3\pi im}}{2\pi}\;\frac{\theta_1'(m)+i\pi\,\theta_1(m)}{\theta_1(2m)}=\frac{q^{-\frac{3}{8}}}{2\pi}\;\frac{\theta_4'(b)}{\theta_1(2b)}~.
\end{equation}
This agrees with the closed-form expression given in~\cite{Pan:2021mrw}. The factor \(q^{-\frac{3}{8}}\) accounts for the fact that the theta-function expression is naturally the vacuum character of the associated 2d chiral algebra~\cite{Beem:2013sza}, which differs from the index by \(q^{-c_{\rm 2d}/24}\), with \(c_{\rm2d}=-12\,c_{\rm4d}\). For \(SU(2)\) \(\CN=4\) SYM which has \(c_{\rm 4d}={3\ov 4}\), this is the small \(\CN=4\) superconformal algebra at \(c_{\rm 2d}=-9\).

%%%%%%%%%%%%%%%%%%%%%%%%%%%%%%%%%%%%
\section{One-form symmetry gauging and \texorpdfstring{$SO(3)_\pm$}{SO(3)+-} SYM}\label{sec: SO3}

In this section, we discuss 4d $\CN=4$ SYM with gauge group $SO(3)$. Recall that there are two such theories, $SO(3)_+$ and $SO(3)_-$, which differ by a discrete $\theta$-angle and are exchanged by $\theta\rightarrow\theta+2\pi$, the $T$ operation $\tau_{\rm SYM}\rightarrow \tau_{\rm SYM}+1$ in $SL(2,\Z)$~\cite{Aharony:2013hda}. $S$-duality (more precisely, the $S$ operation $\tau_{\rm SYM}\rightarrow -1/\tau_{\rm SYM}$) maps $SU(2)$ to $SO(3)_+$, so the three theories form a single duality orbit --- something we will verify very explicitly in this section. There are two ways to obtain the $A$-model of the $SO(3)_\pm$ theories, which we discuss in turn. The first is to gauge the four-dimensional $\Z_2^{(1)}$ one-form symmetry of the $SU(2)$ theory, explicitly summing over all insertions of topological surface operators, using the results of the previous section (subsection~\ref{subsec: SO3 gauging}). The second is to construct the $A$-model of the $SO(3)$ theory intrinsically. Either way, we obtain explicit expressions for the $A$-model observables (subsection~\ref{subsec: SO3 intrinsic}). 
Finally, in subsection~\ref{subsec: SO3 Sduality}, we construct the $S$-duality map on the Bethe vacua and the magnetic higher-form symmetries of the $SO(3)$ $A$-model, and we show that the $SU(2)$ and $SO(3)_+$ correlators agree in the presence of arbitrary topological surface operators.

\subsection{Gauging the higher-form symmetries of the 4d \texorpdfstring{$A$}{A}-model}\label{subsec: SO3 gauging}

The \(SO(3)_+\) theory is obtained from the \(SU(2)\) theory by gauging its \(\mathbb{Z}_2\) one-form symmetry, that is, by summing over all background gauge fields \(B\in H^2(\CM_4,\mathbb{Z}_2)\). Let us first consider how this gauging affects the Bethe vacua. In 2d language, we need to gauge all the 2d higher-form symmetries~\eqref{2d symmetries} at once. Gauging $\Gamma^{(1)}=\Z_2$ simply projects us onto the $\varepsilon=1$ universe, the easy vacua. Gauging $\Gamma^{(0)}=\Z_2\times \Z_2$ is also straightforward, as in any 2d orbifold: we obtain one gauge-invariant state for every $\Gamma^{(0)}$ orbit, but we need to add in the twisted sectors corresponding to the stabilised subgroup. Recalling the structure of the easy vacua, as recorded in table~\ref{tab:bethe-counting}, we then have three states labelled by $v=\omega_a$ ($a=2,3,4$), each corresponding to two $SO(3)$ states. Hence the 6 easy vacua of the $SU(2)$ theory are mapped to 6 vacua of the $SO(3)$ theory. Finally, gauging $\Gamma^{(-1)}=\Z_2$ amounts to summing over all $T^2$ 't~Hooft fluxes $\tflux$. We just discussed the $\tflux=0$ sector. The $\tflux=1$ sector has two vacua, $\ket{\pm;\CX_{(-1)}}$, both with the full $\Gamma^{(0)}$ as stabiliser. Gauging $\Gamma^{(1)}$ projects out $\ket{-;\CX_{(-1)}}$, and gauging $\Gamma^{(0)}$ then gives the four twisted sectors of $\ket{+;\CX_{(-1)}}$, hence 4 states in the $SO(3)$ theory. 
We have thus recovered the Witten index $6+4=10$ in the $SO(3)$ theory, as predicted by $S$-duality. In particular, the hard vacua of the $SU(2)$ $A$-model are $S$-dual to the four $SO(3)$ vacua of the $\tflux=1$ sector.

\medskip
\noindent
{\bf The $SO(3)$ twisted index.} In the $SU(2)$ \(A\)-model, turning on \(B\) amounts to inserting the topological operators discussed in the previous section, so that on \(T^2\times\Sigma_g\) we have
\begin{equation}\label{ZSO3 def}
    Z^{SO(3)_+}_{T^2\times \Sigma_g} = \frac{1}{2^{2g+1}}\sum_{(\sflux,\bm{\delta}_A,\bm{\delta}_B,\tflux)\in \mathbb{Z}_2^{4g+2}}\left\langle \Pi_{(1)}^\sflux (T^2)\,\bm{\CU}_{(0)}^{\bm{\delta}_A}\,\bm{\CV}_{(0)}^{\bm{\delta}_B}\,\CX^{\tflux}_{(-1)}(\Sigma_g)\right\rangle_{\Sigma_g}~,
\end{equation}
with the normalisation \(|H^0(\CM_4,\mathbb{Z}_2)|/|H^1(\CM_4,\mathbb{Z}_2)|=2^{-(2g+1)}\). The \(SO(3)_-\) theory is obtained in the same way, except that each background is weighted by the discrete \(\theta\)-angle \((-1)^{\frac12\int\mathfrak{P}(B)}=(-1)^{\tflux\sflux+\bm{\delta}_A\cdot\bm{\delta}_B}\):
\begin{equation}\label{ZSO3m def}
    Z^{SO(3)_-}_{T^2\times \Sigma_g} = \frac{1}{2^{2g+1}}\sum_{(\sflux,\bm{\delta}_A,\bm{\delta}_B,\tflux)\in \mathbb{Z}_2^{4g+2}}(-1)^{\tflux\sflux+\bm{\delta}_A\cdot\bm{\delta}_B}\left\langle \Pi_{(1)}^\sflux (T^2)\,\bm{\CU}_{(0)}^{\bm{\delta}_A}\,\bm{\CV}_{(0)}^{\bm{\delta}_B}\,\CX^{\tflux}_{(-1)}(\Sigma_g)\right\rangle_{\Sigma_g}~.
\end{equation}
By the selection rule~\eqref{selection rule}, every background with \(\frac12\int\mathfrak{P}(B)\) odd contributes zero, so the two sums agree term by term:
\begin{equation}
Z^{SO(3)_+}_{T^2\times \Sigma_g}=Z^{SO(3)_-}_{T^2\times \Sigma_g}~.
\end{equation}
This is the $A$-model version of the statement that the two theories are related by \(\theta\rightarrow\theta+2\pi\), while the $A$-model is independent of \(\theta\). In the rest of this section we therefore write simply \(Z^{SO(3)}\), and we will see the selection rule at work explicitly below.

The sum over topological operators can be performed straightforwardly using the results of section~\ref{T2Sg}. In the absence of 't~Hooft flux, \(\tflux=0\), the sum over \(\sflux\) projects onto the vacua with \(\varepsilon=1\). The trivial background \(\bm{\delta}_A=\bm{\delta}_B=0\) then gives the sum over \(\CS_{BE}^{\varepsilon=1}\). By~\eqref{UV blocks}, a non-trivial background contributes only if all of its shifts lie in \(\lbrace 0,\omega_a\rbrace\) for some \(a\), in which case it gives the sum over the vacua fixed by \(\omega_a\). There are \(2^{2g}-1\) such backgrounds for each \(a\). For all of them \(\bm{\delta}_A\cdot\bm{\delta}_B=0\) mod 2, since either \(\bm{\delta}_A\) or \(\bm{\delta}_B\) vanishes, or \(\bm{\delta}_A=\bm{\delta}_B\) for \(\omega_3=\frac{1+\tau}{2}\), and the intersection pairing on \(H^1(\Sigma_g,\Z_2)\) is alternating. In the presence of 't~Hooft flux, \(\tflux=1\), by~\eqref{XUV blocks} exactly one value of \(\sflux\) contributes for each of the \(2^{4g}\) choices of \((\bm{\delta}_A,\bm{\delta}_B)\), namely \(\sflux=\bm{\delta}_A\cdot\bm{\delta}_B\) mod 2, and each of them gives \(\langle\CX_{(-1)}\rangle_{\Sigma_g}\). Thus the discrete \(\theta\)-angle weight is trivial on every contributing background, in agreement with the selection rule. Altogether,
\begin{equation}\label{ZSO3 vacua}
    Z^{SO(3)}_{T^2\times \Sigma_g} = \frac{1}{2^{2g}}\biggl( \sum_{\hat u \in \CS_{BE}^{\varepsilon=1}} \CH(\hat u)^{g-1}+(2^{2g}-1)\sum_{\hat u \in \CS^{\varepsilon=1}_{BE}\cap \CS_{BE}^{\rm Fix}}\CH(\hat u)^{g-1} \biggr) +4 \left(16\, e^{2\pi i \tilde{\Omega}}\right)^{g-1}~,
\end{equation}
where \(\CS_{BE}^{\rm Fix} = \CS_{BE}^{(\frac{1}{2})}\cup \CS_{BE}^{(\frac{\tau}{2})} \cup \CS_{BE}^{(\frac{1+\tau}{2})}\) is the set of vacua fixed by some element of the zero-form symmetry. In our case, every vacuum with \(\varepsilon=1\) is of this type, as the easy vacua above \(v=\omega_a\) are fixed by \(\omega_a\). The two sums in~\eqref{ZSO3 vacua} therefore combine into a single sum over the easy vacua with unit weight, and in terms of the building blocks we find
\begin{equation}\label{ZSO3 blocks}
    Z^{SO(3)}_{T^2\times \Sigma_g}=(-1)^{g-1}\left[\,2\sum_{a=2}^4\mathfrak{B}_a+4\,\mathfrak{B}_1\right]~.
\end{equation}
Here the easy blocks come entirely from the sectors without 't~Hooft flux, and the block \(\mathfrak{B}_1\) comes entirely from the 't~Hooft flux sector. That the result~\eqref{ZSO3 blocks} is identical to the $SU(2)$ formula~\eqref{Z blocks} is a non-trivial check of $S$-duality between the $SU(2)$ and $SO(3)_+$ $\CN=4$ SYM theories.  

\medskip
\noindent
{\bf $\boldsymbol{S^1\times \CM_{g,p}}$ partition function.} 
With $p\neq 0$, the same analysis goes through using the results from the previous section, and we obtain%
\footnote{For $p$ even, the sum over $B$ and its normalisation are the same as for $p=0$. For $p$ odd, the backgrounds $\sflux$ and $\tflux$ are absent, since the torus fibre is trivial in homology with $\Z_2$ coefficients. We then have $|H^2(S^1\times\CM_{g,p},\Z_2)|=2^{4g}$, corresponding to the choices of $(\bm\delta_A,\bm\delta_B)$, and the normalisation $|H^0(S^1\times\CM_{g,p},\Z_2)|/|H^1(S^1\times\CM_{g,p},\Z_2)|$ is equal to $2^{-2g}$ instead of $2^{-(2g+1)}$.}
\begin{equation}\label{ZSO3 fibered vacua}
\begin{gathered}
    Z^{SO(3)}_{S^1\times \CM_{g,p}} = \frac{1}{2^{2g}}\biggl( \sum_{\hat u \in \CS_{BE}^{\varepsilon=1}} \CH(\hat u)^{g-1}\,\CF(\hat u)^p
    +(2^{2g}-1)\sum_{\hat u \in \CS^{\varepsilon=1}_{BE}\cap \CS_{BE}^{\rm Fix}}\CH(\hat u)^{g-1}\,\CF(\hat u)^p \biggr)\\+\,4\, \delta_{p\bmod 2,0}\;\tilde{\CF}^{\,p}\left(16\, e^{2\pi i \tilde{\Omega}}\right)^{g-1}~,
\end{gathered}
\end{equation}
where for \(p\) odd we used the fact that the hard vacua cancel out of the sum over \(\CS_{BE}\). In terms of the building blocks, this reads
\begin{equation}\label{ZSO3 fibered blocks}
    Z^{SO(3)}_{S^1 \times \CM_{g,p}}=(-1)^{g-1}\left[\,2\sum_{a=2}^4\mathfrak{F}_a^{\,p}\,\mathfrak{B}_a+4\,\delta_{p\bmod 2,0}\,\mathfrak{F}_1^{\,p}\,\mathfrak{B}_1\right]~,
\end{equation}
which is again identical to the $SU(2)$ result~\eqref{Z fibered blocks}.

\subsection{Intrinsic 4d \texorpdfstring{$A$}{A}-model for \texorpdfstring{$SO(3)$}{SO(3)}}\label{subsec: SO3 intrinsic}

Let us now discuss how to understand the Bethe vacua obtained above by gauging more directly, by defining the intrinsic $A$-model of the $SO(3)$ theory. This also fixes the notation for the discussion of $S$-duality with surface operators in~\cite{Cheng:partII}. The key fact is that the $SO(3)$ path integral sums over 't~Hooft flux sectors, which are distinguished by their charge under the magnetic one-form symmetry $\widehat\Z_2^{(1)}$.

\medskip
\noindent {\bf 't~Hooft flux sectors.} Let $P$ be an $SO(3)$ bundle on $T^2\times\Sigma_g$. Its restriction to $T^2$ is characterised by the 't~Hooft flux
\be\label{tflux def}
\tflux=\int_{T^2}w_2(P)\in H^2\big(T^2,\pi_1(SO(3))\big)\cong\Z_2~,
\ee
which is constant along $\Sigma_g$. The $SO(3)$ path integral sums over both topological types, so the $SO(3)$ $A$-model on $\Sigma_g$ is {\it the direct sum of two distinct 2d theories}, one for each value of $\tflux$. This is the intrinsic counterpart of the sum over $\tflux$ in~\eqref{ZSO3 def}. The two sectors are distinguished by the magnetic one-form symmetry of $SO(3)$, whose symmetry group is the Pontryagin dual of $\pi_1(SO(3))$ --- more precisely, by $\widehat\Gamma^{(1)}$, as we will explain shortly. In each sector, we denote by $U,V\in SO(3)$ the holonomies%
\footnote{Supersymmetry only requires the connection to be flat along $T^2$, $F_{z\b z}=0$, which is a sufficient condition for $U$ and $V$ to commute.}
along the $A$- and $B$-cycles of $T^2$:
\be\label{eq: so3 holonomies}
 U=  P\exp\left(i\oint_A A_{SO(3)}\right),\qquad
 V=  P\exp\left(i\oint_B A_{SO(3)}\right).
\ee
They commute,
\be
\label{eq: SO3 holonomies commute}
UV=VU~,
\ee
but their lifts $\widetilde U, \widetilde V$ to $SU(2)$ only commute up to the centre:
\be
\label{eq: non commuting su2}
 \widetilde U\widetilde V=(-1)^\tflux\, \widetilde V\widetilde U~.
\ee

\medskip
\noindent {\bf Residual gauge symmetry at Bethe solutions.} In the $SU(2)$ theory, we discarded the Weyl-fixed solutions $2\h u\in\Z+\tau\Z$ of the Bethe equations, as indicated in~\eqref{Bethe equation}, since the holonomies there preserve the full $SU(2)$ gauge group and the $W$-bosons are massless~\cite{Hori:2006dk}. For $SU(2)$, being Weyl-fixed and having massless $W$-bosons are one and the same condition, but that is not the case for $SO(3)$. Here the relevant object is the centraliser $C_{SO(3)}(U,V)$ of the holonomies, with identity component $C^0_{SO(3)}(U,V)$. If the latter is non-abelian, the $W$-bosons are massless and the configuration is discarded. Otherwise, it is either a maximal torus $T\cong SO(2)$, in which case the abelianised description of the $A$-model applies, or it is trivial, in which case the holonomies have no continuous moduli. In both cases, the component group survives as a residual discrete gauge symmetry
\be\label{K def from C}
K= 
\pi_0\big(C_{SO(3)}(U,V)\big) = C_{SO(3)}(U,V)\big/C^0_{SO(3)}(U,V)
\ee
of the 2d theory on $\Sigma_g$. A 2d gauge theory with a finite abelian gauge group $K$ and no discrete torsion has $|K|$ ground states on a circle, one for each holonomy around it, as we now recall.

To count the ground states, we quantise on $\R\times S^1_s$ with $S^1_s\subset\Sigma_g$. In 4d terms, this means that we quantise on the spatial $T^3=S^1_s\times T^2$, where the classical vacua are the flat $SO(3)$ connections. These are labelled by the commuting triples $(W_s,U,V)$, up to simultaneous conjugation, with $W_s$ the holonomy around $S^1_s$~\cite{Witten:2000nv}:
\be\label{eq: so3 holonomies on T3}
W_s=  P\exp\left(i\oint_{S^1_s} A_{SO(3)}\right)~.
\ee
Hence $W_s\in C_{SO(3)}(U,V)$, and only its class in the component group $K$ matters. We thus have $|K|$ states $\ket{W_s}$ of definite holonomy, with $W_s\in K$. 
The Bethe vacua are different states, however, since by definition they diagonalise all the local operators of the 2d theory. Among these are defects around which the $SO(3)$ holonomy lies in a non-trivial class $W\in K$. They are not topological in 4d, but in the residual gauge theory they act as twist fields, shifting the holonomy as $\ket{W_s}\rightarrow\ket{W\,W_s}$ up to a coefficient. The states that diagonalise them are the discrete Fourier transforms
\be\label{K characters}
\ket{\chi}=\frac{1}{\sqrt{|K|}}\sum_{W_s\in K}\chi(W_s)\,\ket{W_s}~,
\ee
so that the Bethe vacua are labelled by the characters $\chi$ of $K$. These twist fields will be identified with $T^2$-wrapped surface defects of the $SO(3)$ theory in~\cite{Cheng:partII}.

\medskip
\noindent
Like $\tflux$ defined in~\eqref{tflux def}, the 't~Hooft fluxes through the two other 2-cycles of $T^3$,
\be
\label{eq: mixed thooft fluxes}
 f_A=\int_{S_A^1\times S_s^1}w_2(P)~,\qquad\quad
 f_B=\int_{S_B^1\times S_s^1}w_2(P)~,
\ee
are detected by the $SU(2)$ lifts, in the same way as in~\eqref{eq: non commuting su2}: 
\be\label{eq: Ws lifts}
 \widetilde W_s\widetilde U\widetilde W_s^{-1}
 =(-1)^{f_A}\widetilde U~,\qquad\quad
 \widetilde W_s\widetilde V\widetilde W_s^{-1}
 =(-1)^{f_B}\widetilde V~.
\ee
In the gauging point-of-view subsection~\ref{subsec: SO3 gauging}, they are created by the 2d topological lines crossing $S^1_s$ --- a line $\CU_{(0)}(\ell)$ (respectively $\CV_{(0)}(\ell)$) crossing $S^1_s$ once inserts the flux $f_B$ (respectively $f_A$), since $S^1_A\times\ell$ intersects $S^1_B\times S^1_s$ once. We package~\eqref{eq: mixed thooft fluxes} into the half-period
\be\label{eq: omega Ws}
\omega(W_s) = \half \left( \tau\, f_A - f_B \right)~, \qquad \omega(W_s) \sim \omega(W_s) +1 \sim \omega(W_s) + \tau~,
\ee
in the same way that a change of sign of $\widetilde U$ or $\widetilde V$ shifts $u$ by a half-period. It coincides with the shift $\omega^{(i)}$ of~\eqref{UV blocks} for the line crossing $S^1_s$. 

Having set this notation, we can now consider the $SO(3)$ Bethe vacua in each 't~Hooft flux sector $\tflux \in \widehat{\Gamma}^{(1)}\cong \Z_2$ in turn. The general formalism to determine the Bethe vacua for non-simply-connected gauge groups will be explained elsewhere~\cite{Cheng:toappear}.

\subsubsection{\texorpdfstring{$SO(3)$ Bethe vacua in the $\tflux=0$ sector}{SO(3) Bethe vacua in the trivial 't Hooft flux sector}}

When $\tflux=0$, we can simultaneously diagonalise $\widetilde{U}$ and $\widetilde{V}$ in $SU(2)$. In the conventions of~\eqref{eq: holonomies} and~\eqref{eq: u def}, we have
\be
\label{eq: UtildeVtilde epsilon0}
 \widetilde U=\exp \left(2\pi i a_1\sigma_3\right),\qquad
 \widetilde V=\exp \left(2\pi i a_2\sigma_3\right),\qquad u=\tau a_1-a_2~.
\ee
Since $e^{i\theta\sigma_3}\mapsto e^{2\theta J_z}$ under the double cover $SU(2)\rightarrow SO(3)$, the $SO(3)$ holonomies are\footnote{Here $z$ denotes the Cartan direction in the $SO(3)$ vector bundle, with the fibre $\R^3\cong\{(x,y,z)\}$, not the complex coordinate on $T^2$. Which is which should be clear from the context.}
\be
\label{eq: UV varepsilon0 in terms of Rz}
 U=e^{2\pi v_A J_z}=R_z(2\pi v_A)~,\qquad V=e^{2\pi v_B J_z}=R_z(2\pi v_B)~,\qquad
 J_z=\begin{pmatrix}
 0&1&0\\
 -1&0&0\\
 0&0&0
 \end{pmatrix}~,
\ee
with $v_A=2a_1\sim v_A+1$ and $v_B=2a_2\sim v_B+1$. They combine into the complexified $SO(3)$ holonomy
\be
\label{eq: SO3 holonomy v}
 v=\tau v_A-v_B=2u~, \qquad v \sim v+1 \sim v+ \tau~,
\ee
so that $v\in E_\tau^{(v)}$ is precisely the variable of subsection~\ref{subsec: SU2 Bethe vacua}. Changing the sign of $\widetilde{U}$ or $\widetilde{V}$ shifts $u$ by a half-period and leaves $v$ invariant. The Weyl group of $SO(3)$ acts as $(v_A,v_B)\rightarrow(-v_A,-v_B)$, hence as $v\rightarrow -v$.

The $SO(3)$ magnetic fluxes through $\Sigma_g$ can be half-integer in units of the $SU(2)$ fluxes, so that the $SO(3)$ gauge flux operator is $\Pi_{SO(3)}(v) = \Pi^{\half}(u)$, as defined in~\eqref{Pihalf def}. Hence the $SO(3)$ Bethe equation in the $\tflux=0$ sector reads
\be\label{SO3 Pi12}
\Pi_{SO(3)}(v)\equiv \prod_{j=1}^3
 \frac{\theta_1(v-\nu_j)}{\theta_1(v+\nu_j)}= 1~.
\ee
This is the reduced Bethe equation of~\cite{Lezcano:2021qbj,Benini:2021ano}, $s_+(v)=0$ from~\eqref{def sec spm}, whose three solutions are the half-periods~\eqref{period sols sp}:
\be
v=\omega_a~,\qquad a=2,3,4~.
\ee
In particular, the hard solutions $\pm v_\ast$ of $\Pi^{\half}=-1$ do not appear in this sector; they will reappear in the $\widehat\CX_{(-1)}$-twisted sector discussed below.

Geometrically, the Weyl quotient $E_\tau^{(v)}/\Z_2\cong\mathbb{P}^1_v$ of subsection~\ref{subsec: SU2 algebraic}, which was an auxiliary object for $SU(2)$, is the Coulomb branch of the $SO(3)$ $A$-model in the $\tflux=0$ sector, and the three Bethe vacua sit precisely at three of its four orbifold points, $X_v=e_a$. All three solutions are fixed by the Weyl group, since $-\omega_a\sim\omega_a$. If we applied the naive $SU(2)$ rule and discarded them, the $\tflux=0$ sector would have no vacua at all. They should be kept instead, because they are not points of enhanced non-abelian gauge symmetry. The $W$-bosons have charge $\alpha(v)=v$, so they are massive at $v=\omega_a\notin\Z+\tau\Z$. Concretely, the holonomies at $v=\omega_a$ are the identity or a rotation by $\pi$ around the $z$-axis:
\be
\label{eq:  UV for half periods}
 \begin{array}{c|ccc}
 v&\omega_2&\omega_3&\omega_4\\ \hline
 U&\mathbf 1_3&R_z(\pi)&R_z(\pi)\\
 V&R_z(\pi)&R_z(\pi)&\mathbf 1_3
 \end{array}
\ee
In all three cases, $C_{SO(3)}(U,V)$ is the centraliser of $R_z(\pi) = \mathrm{diag}(-1,-1,1)$, which consists of the matrices
\be
\label{eq: g O2 invariant }
g= \begin{pmatrix}
 A&0\\
 0&\det A
 \end{pmatrix}~, \qquad  A\in O(2)~.
\ee
Its identity component is the maximal torus $SO(2)$, so the abelianised description applies. The other component contains $R_x(\pi)$, which acts as $v\rightarrow -v$. Thus, at $v=\omega_a$, the Weyl reflection does not identify two distinct points of the Coulomb branch. Instead, it is an unbroken gauge transformation, which leaves a residual gauge symmetry $K=O(2)/SO(2)=\Z_2$,%
\footnote{There is no such enhancement for $SU(2)$. At the easy vacua, the centraliser of $\widetilde U,\widetilde V$ in $SU(2)$ is the maximal torus $U(1)$. The lift of $R_x(\pi)$ anticommutes with $\widetilde U$ or $\widetilde V$, for instance $(i\sigma_1)(i\sigma_3)(i\sigma_1)^{-1}=-i\sigma_3$, so it preserves the holonomies only up to the centre of $SU(2)$. This is why the corresponding $SU(2)$ vacua are exchanged by the global symmetry $\Gamma^{(0)}$ instead.} 
in agreement with~\eqref{K def from C}.

The resulting $\Z_2$ gauge theory has two ground states at each $v=\omega_a$, labelled by the class of the holonomy $W_s$ in $K=O(2)/SO(2)$ --- the untwisted state with $W_s=\mathbf 1_3$, and the twisted state with $W_s=R_x(\pi)$. These correspond to two distinct topological types of $SO(3)$ bundles on $T^3$, which are distinguished by the 't~Hooft fluxes~\eqref{eq: mixed thooft fluxes}. For the untwisted state, the bundle lifts to an $SU(2)$ bundle and $f_A=f_B=0$. For the twisted state, the lift $\widetilde W_s=i\sigma_1$ of $R_x(\pi)$ commutes with $\widetilde U=\pm\mathbf 1_2$ and anticommutes with $\widetilde U=\pm i\sigma_3$, and similarly for $\widetilde V$. By~\eqref{eq: Ws lifts}, we then have $f_A=1$ if and only if $U=R_z(\pi)$, and $f_B=1$ if and only if $V=R_z(\pi)$. Comparing with~\eqref{eq:  UV for half periods}, we find
\be\label{eq: easy twisted fluxes}
(f_A,f_B)=(0,1)~,\;\;(1,1)~,\;\;(1,0)\qquad\text{at}\qquad v=\omega_2~,\;\;\omega_3~,\;\;\omega_4~,
\ee
respectively. In the notation of~\eqref{eq: omega Ws}, this is the statement that the twisted state at $v=\omega_a$ carries the 't~Hooft flux $\omega(W_s)=\omega_a$. The sector with $f_A=f_B=0$ therefore contains three states, one at each $v=\omega_a$, while each of the three sectors with non-trivial fluxes contains a single state, which sits at the half-period equal to its flux. This matches the gauging picture of subsection~\ref{subsec: SO3 gauging}. There, the 't~Hooft flux $\omega_a$ arises from a topological line of $\Gamma^{(0)}$ wrapped along the time direction, across which the $SU(2)$ holonomy jumps as $u\rightarrow u+\omega_a$. In the presence of this line, the states on $S^1_s$ are the $SU(2)$ Bethe vacua left invariant by the shift. This selects the two easy vacua of the orbit $E_a$, which both sit at $v=\omega_a$. The gauging then keeps one linear combination of the two, which is the twisted state at $v=\omega_a$ found above.

The states of definite 't~Hooft flux are not the $SO(3)$ Bethe vacua, however. By~\eqref{K characters}, the latter are labelled by the characters of the residual gauge group $K\cong\Z_2$, with $\rho=\pm1$ the value of the character on its generator $R_x(\pi)$. This gives us six Bethe vacua in the $\tflux=0$ sector:
\be\label{eq: SO3 easy vacua}
 \ket{\omega_a,\rho}=\frac{1}{\sqrt{2}}\left(
 \ket{\omega_a}_{\rm untwisted}+\rho\,\ket{\omega_a}_{\rm twisted}
 \right),\qquad \rho=\pm1~, \quad a=2,3,4~,
\ee
in agreement with the weight $2$ of each easy block in~\eqref{ZSO3 blocks}. 
Each Bethe vacuum is thus an equal superposition of the sector without 't~Hooft flux and of the sector with flux $\omega_a$. The two vacua $\ket{\omega_a,\pm}$ are permuted by the magnetic zero-form symmetry $\widehat\Gamma^{(0)}$ of the $A$-model generated by $(-1)^{f_A}$ and $(-1)^{f_B}$, as explained in more detail in section~\ref{subsec: SO3 magnetic}.

\subsubsection{\texorpdfstring{$SO(3)$ Bethe vacua in the $\tflux=1$ sector}{SO(3) Bethe vacua in the non-trivial 't Hooft flux sector}}

When $\tflux=1$, the $SU(2)$ lifts anticommute, and up to conjugation $\widetilde U=i\sigma_1$ and $\widetilde V=i\sigma_3$, as in~\eqref{thooft flux tU tV}. The $SO(3)$ holonomies are then rotations by $\pi$ around two perpendicular axes:
\be\label{eq: SO3 holonomies epsilon1}
 U=R_x(\pi)=\begin{pmatrix}1&0&0\\0&-1&0\\0&0&-1\end{pmatrix}~,
 \qquad
 V=R_z(\pi)=\begin{pmatrix}-1&0&0\\0&-1&0\\0&0&1\end{pmatrix}~.
\ee
They do not lie in a common maximal torus, so there is no continuous holonomy variable and no Coulomb branch, as for $SU(2)$ in subsection~\ref{subsec: SU2 Bethe vacua}. The centraliser of $V$ is again~\eqref{eq: g O2 invariant }, and commuting with $U$ as well requires $A$ to be diagonal. Hence
\be
\label{eq: z2xz2 varep1 generators}
 C_{SO(3)}(U,V)=\{\mathbf 1_3,U,UV,V\}=\{\mathbf 1_3,R_x(\pi),R_y(\pi),R_z(\pi)\}\cong\Z_2\times\Z_2~.
\ee
This group is finite, so all $W$-bosons are massive and the whole centraliser is a residual gauge symmetry. For $SU(2)$, the centraliser of~\eqref{thooft flux tU tV} is only the centre $\Z_2$, which gave two states. Here, instead, the 2d theory on $\Sigma_g$ is a $\Z_2\times\Z_2$ gauge theory, with four ground states $\ket{\psi}_{W_s}$, one for each spatial holonomy $W_s\in C_{SO(3)}(U,V)$. By~\eqref{eq: Ws lifts}, their 't~Hooft fluxes are:
\be
\label{eq: h half periods}
 \begin{array}{c|cccc}
 W_s&\mathbf 1_3&U&UV&V\\ \hline
 (f_A,f_B)&(0,0)&(0,1)&(1,1)&(1,0)\\
 \omega(W_s)&0&\omega_2&\omega_3&\omega_4
 \end{array}
\ee
Thus the twisted sectors are labelled by the half-periods \(\omega(W_s)\in\{0,\omega_2,\omega_3,\omega_4\}\). We label the characters of \(C_{SO(3)}(U,V)\cong\Z_2\times\Z_2\) by half-periods as well, using the intersection pairing on \(H^1(T^2,\Z_2)\), or equivalently the Weil pairing on the 2-torsion points of \(E_\tau\). Writing \(\omega_n=\half(\tau\,f_A^{(n)}-f_B^{(n)})\), we set
\be\label{eq: SO3 characters}
\chi_n(\omega)=(-1)^{f_A^{(n)}f_B+f_B^{(n)}f_A}~,\qquad \omega=\half(\tau\,f_A-f_B)~,
\ee
which are also the characters that grade the surface defects under \(\Gamma^{(0)}\) in~\cite{Cheng:partII}. The four Bethe vacua of the $\tflux=1$ sector are then given in the character basis~\eqref{K characters} as:
\be\label{eq: SO3 hard vacua}
 \ket{\chi_n}=\frac12
 \sum_{W_s\in\Z_2\times\Z_2}
 \chi_n\big(\omega(W_s)\big)\ket{\psi}_{W_s}~,
 \qquad n=1,2,3,4~,
\ee
in agreement with the weight $4$ of the block $\mathfrak{B}_1$ in~\eqref{ZSO3 blocks}.

\medskip
\noindent {\bf Handle-gluing and fibering operators.} The above discussion can be summarised as follows. In the abelianised $A$-model for $SU(2)$ SYM, the gauge group left unbroken by the holonomies is the Cartan torus $U(1)$, at every Bethe vacuum. The corresponding 2d vector multiplet is massive there, since the Bethe vacua are isolated critical points of the effective twisted superpotential $\CW$, and each such point gives a single gapped state. For $SO(3)$, the unbroken gauge group is instead the centraliser $C_{SO(3)}(U,V)$ of the holonomies. Its identity component is at most the Cartan $SO(2)$, which is lifted by the twisted superpotential in the same way. Depending on the vacuum, $C_{SO(3)}(U,V)$ extends or replaces the Cartan in one of three ways: 
\be\label{SO3 centralisers}
C_{SO(3)}(U,V)=\begin{cases}
O(2)=SO(2)\rtimes\Z_2 & \tflux=0~,\quad v=\omega_a~,\\
\Z_2\times\Z_2 & \tflux=1~,\\
SO(2) & \tflux=0~,\quad v\neq0,\omega_a~.
\end{cases}
\ee
The component group \eqref{K def from C} 
is then a residual discrete gauge symmetry in two dimensions --- $\Z_2$, $\Z_2\times\Z_2$ or  trivial, respectively. 
Only the first two cases in~\eqref{SO3 centralisers} are realised by the Bethe vacua of the $SO(3)$ $A$-model. The third case appears in the presence of the magnetic operator $\widehat\CX_{(-1)}$, see subsection~\ref{subsec: SO3 magnetic} below. 

The $A$-model rules to compute observables then apply, with two modifications. First, the $SO(3)$ fluxes are normalised with respect to $v$, so that the Hessian is taken with respect to $v$, and $\partial_v^2\CW=\frac14\partial_u^2\CW$. Secondly, each ground state of a 2d gauge theory with finite abelian gauge group $K$ has handle-gluing operator $|K|^2$, since its partition function on $\Sigma_g$ is $|K|^{2g-1}$~\cite{Dijkgraaf:1989pz}. This gives us explicit expressions for the handle-gluing operators in the 10 $SO(3)$ Bethe vacua:
\be\label{H SO3}
\CH\big(\ket{\omega_a,\pm}\big)=4\cdot\tfrac14\,\CH\big|_{v=\omega_a}=\CH\big|_{v=\omega_a}~,\qquad\qquad
\CH\big(\ket{\chi_n}\big)=16\,e^{2\pi i\tilde\Omega}=\CH\big|_{\rm hard}~,
\ee
in terms of~\eqref{H easy}, \eqref{Omega tilde} and~\eqref{H hard}. In the $\tflux=0$ sector, the one-loop determinants are the same functions of $v$ as for $SU(2)$, while in the $\tflux=1$ sector they are those of the $\tflux=1$ sector of the $SU(2)$ theory, computed in section~\ref{T2Sg}. In particular, the flavour flux operators take the values $\prod_jF_a(\nu_j)^{-\mathfrak{n}_j}$ at $\ket{\omega_a,\pm}$ and $\prod_jF_1(\nu_j)^{-\mathfrak{n}_j}$ at $\ket{\chi_n}$. The fibering operator $\CF=\mathfrak{F}_0\,G(v)$ is well-defined on the $\tflux=0$ vacua, where $\Pi^\half=1$ in~\eqref{G props}, and it takes the value $\mathfrak{F}_a$ at both $\ket{\omega_a,\pm}$. In the $\tflux=1$ sector, the one-loop computation~\eqref{F tilde} only determines $\CF^2=\mathfrak{F}_1^{\,2}$. The relative signs can be fixed from the action of the magnetic symmetry (see~\eqref{F Gammahat} in subsection~\ref{subsec: SO3 magnetic} below), and one finds:
\be\label{F SO3}
\CF\big(\ket{\omega_a,\pm}\big)=\mathfrak{F}_a~,\qquad\qquad \CF\big(\ket{\chi_n}\big)=\chi_n(\omega_2)\,\mathfrak{F}_1~.
\ee
The $SO(3)$ partition functions are then given by the usual sum over Bethe vacua,
\be\label{Z SO3 Bethe sum}
Z^{SO(3)}_{S^1\times\CM_{g,p}}=\sum_{a=2}^4\sum_{\pm}\CH^{g-1}\,\CF^{\,p}\,\prod_j\Pi_j^{\mathfrak{n}_j}\Big|_{\ket{\omega_a,\pm}}+\sum_{n=1}^4\CH^{g-1}\,\CF^{\,p}\,\prod_j\Pi_j^{\mathfrak{n}_j}\Big|_{\ket{\chi_n}}~,
\ee
which reproduces~\eqref{ZSO3 fibered blocks} term by term. In particular, the factor $\delta_{p\bmod 2,0}$ now follows from the orthogonality of characters, $\sum_n\chi_n(\omega_2)^p=4\,\delta_{p\bmod 2,0}$. This is the $SO(3)$ counterpart of the cancellation of the hard vacua in pairs in~\eqref{Z fibered blocks}.

\subsection{\texorpdfstring{$S$}{S}-duality and the magnetic symmetry of the \texorpdfstring{$SO(3)$}{SO(3)} \texorpdfstring{$A$}{A}-model}\label{subsec: SO3 Sduality}

Let us now compare the $SU(2)$ and $SO(3)$ $A$-models directly. In this subsection, we first match the Bethe vacua across $S$-duality. We then introduce the magnetic higher-form symmetries of the $SO(3)$ $A$-model, which are $S$-dual to the symmetries~\eqref{2d symmetries} of the $SU(2)$ theory. Finally, we compute the $SO(3)$ correlators with arbitrary insertions of the magnetic topological surfaces, and show that they agree with the $SU(2)$ correlators of section~\ref{T2Sg}.

\medskip
\noindent
{\bf The $S$-duality map on Bethe vacua.} On the $SU(2)$ side, we group the easy vacua~\eqref{easy Bethe} into their three $\Gamma^{(0)}$ orbits and denote the four hard vacua~\eqref{hard vac} by $H$. On the $SO(3)_+$ side, we group the vacua by their holonomies $U,V$. $S$-duality then maps vacua as follows:
\be\label{eq: allbethevacua SO3}
\begin{array}{c||c}
SU(2) & SO(3)_+\\ \hline\hline
E_a=\{\ket{\h u}\,|\,2\h u=\omega_a\}\; &\; E_a^\vee=\{\ket{\omega_a,+},\ket{\omega_a,-}\}\\
H=\{\ket{\h u_\ast+\omega_n}\}_{n=1}^4 \; &\; H^\vee=\{\ket{\chi_n}\}_{n=1}^4
\end{array}
\ee
with $a=2,3,4$. This map is fixed by two facts. Firstly, $S$-duality exchanges the electric one-form symmetry of $SU(2)$ with the magnetic one-form symmetry of $SO(3)_+$~\cite{Aharony:2013hda,Gaiotto:2014kfa}. On $T^2$, it maps $\Pi_{(1)}$ to the operator $(-1)^{\tflux}$ that measures the 't~Hooft flux, as we discuss below. Hence the universes $\varepsilon=1$ and $\varepsilon=-1$ map to the sectors $\tflux=0$ and $\tflux=1$, respectively, consistently with the counting $6+4$. Secondly, by~\eqref{H SO3} and~\eqref{F SO3}, the vacua in $E_a^\vee$ have the same handle-gluing operators, flavour flux operators and fibering operators as the vacua in $E_a$, namely those of~\eqref{H easy} and~\eqref{F easy}. Likewise, the vacua in $H^\vee$ have those of the hard vacua, \eqref{H hard} and~\eqref{F hard orbit}, with $\ket{\h u_\ast+\omega_n}\leftrightarrow\ket{\chi_n}$. 
The map therefore matches the handle-gluing, flavour flux and fibering operators vacuum by vacuum, so that the equality of the $S^1\times\CM_{g,p}$ partition functions follows from the Bethe-sum formula. 
Within each $E_a$, and for the choice of base point $\h u_\ast\leftrightarrow\ket{\chi_1}$, the map is fixed up to the action of the symmetry $\Gamma^{(0)}$.%
\footnote{This identification of the individual hard vacua is only local on the flavour parameter space. Near $\nu_j=\omega_a$, for $a=2,3,4$, the chord relation~\eqref{chord relation} gives $X_\ast-e_a\approx\frac{\kappa_3}{\kappa_2}\,\wp''(\omega_a)\,(\nu_j-\omega_a)$. Since the map $\phi$ is ramified over $X_v=e_a$, as shown in~\eqref{dup square}, the four hard vacua are permuted by the shift $\h u\rightarrow\h u+\omega_a$ as we go around the locus $\nu_j=\omega_a$, where a component of $\Phi_j$ becomes massless. Correspondingly, the square root $\mathfrak{F}_1$ in~\eqref{F hard} changes sign for $a=3,4$, in agreement with~\eqref{F hard orbit} and as is manifest in~\eqref{hard closed forms}.}

\subsubsection{Magnetic higher-form symmetries}\label{subsec: SO3 magnetic}

The $SO(3)_+$ theory has a magnetic one-form symmetry $\widehat\Z_2^{(1)}$, which is the Pontryagin dual of $\pi_1(SO(3))$. It is generated by the topological surface operators
\be
\label{Uhat def}
\widehat\CU(\CC)=(-1)^{\int_\CC w_2(P)}~,
\ee
for $\CC$ a closed surface, and $S$-duality maps it to the electric one-form symmetry of the $SU(2)$ theory~\cite{Aharony:2013hda,Gaiotto:2014kfa}. In the 2d description on $\Sigma_g$, we have higher-form symmetries mirroring~\eqref{2d symmetries},
\be\label{2d symmetries hat}
\widehat\Gamma^{(1)}\cong \Z_2~, \qquad\quad \widehat\Gamma^{(0)} \cong \Z_2 \times \Z_2~, \qquad\quad
\widehat\Gamma^{(-1)} \cong \Z_2~,
\ee
generated by the topological operators
\bea\label{2d top ops hat}
&\widehat\Pi_{(1)}\equiv \widehat\CU\big(T^2\times\{w\}\big)~,\qquad
&&\widehat\CU_{(0)}(\ell)\equiv \widehat\CU\big(S^1_A\times \ell\big)~,\\
&\widehat\CX_{(-1)}\equiv \widehat\CU\big(\{z\}\times \Sigma_g\big)~,\qquad
&&\widehat\CV_{(0)}(\ell)\equiv\widehat\CU\big(S^1_B\times \ell\big)~,
\eea
in the notation of~\eqref{2d top ops}. Since $S$-duality maps the surface operator $\CU(\CC)$ to $\widehat\CU(\CC)$ for every surface $\CC$, it maps the 2d topological operators as
\be\label{Sdual top ops}
\Pi_{(1)}\;\leftrightarrow\;\widehat\Pi_{(1)}~,\qquad
\CU_{(0)}\;\leftrightarrow\;\widehat\CU_{(0)}~,\qquad
\CV_{(0)}\;\leftrightarrow\;\widehat\CV_{(0)}~,\qquad
\CX_{(-1)}\;\leftrightarrow\;\widehat\CX_{(-1)}~.
\ee
Unlike their electric counterparts, the magnetic operators do not act on the holonomies. Indeed, the $SU(2)$ electric one-form symmetry acts on the fundamental Wilson lines, while the $SO(3)_+$ magnetic one-form symmetry acts on the minimal 't~Hooft lines~\cite{Aharony:2013hda}. 
In the $A$-model for $SU(2)$ SYM, a fundamental Wilson line wrapping a curve $\gamma\subset\Sigma_g$ is a domain wall between the universes $\varepsilon=\pm1$, while wrapping $S^1_A$ at a point of $\Sigma_g$ it is a local operator odd under $\CV_{(0)}$. Likewise, a minimal 't~Hooft line wrapping $\gamma$ is a domain wall across which $\tflux$ jumps by one, while wrapping $S^1_A$ (respectively $S^1_B$) at a point of $\Sigma_g$ it is a local operator odd under $\widehat\CV_{(0)}$ (respectively $\widehat\CU_{(0)}$). 
The magnetic surface operators themselves simply measure $w_2(P)$ on the corresponding surfaces, namely the 't~Hooft fluxes $\tflux$ and $f_{A,B}$ and the parity of the $SO(3)$ gauge flux through $\Sigma_g$. They are therefore diagonal on the sectors of subsection~\ref{subsec: SO3 intrinsic} and on the twisted-sector states, and they permute the Bethe vacua only because the latter are characters of the residual gauge group $K$.

\medskip
\noindent {\bf The magnetic one-form symmetry $\widehat\Gamma^{(1)}$.} The local operator 
\be
\widehat\Pi_{(1)}=(-1)^\tflux
\ee
measures the 't~Hooft flux through $T^2$. Its two universes are therefore the two sectors $\tflux=0$ and $\tflux=1$, with six and four Bethe vacua, respectively, mirroring the two universes $\varepsilon=\pm1$ of $\Gamma^{(1)}$ in the $SU(2)$ theory. In the $SO(3)$ theory, this decomposition is manifest --- since $\tflux$ is constant along $\Sigma_g$, the path integral for every supersymmetric observable splits into these two flux sectors, which are only connected by the 't~Hooft-line domain walls described above.

\medskip
\noindent {\bf The magnetic zero-form symmetry $\widehat\Gamma^{(0)}$.} Wrapped on the spatial circle, the topological lines measure the 't~Hooft fluxes~\eqref{eq: mixed thooft fluxes},
\be
\widehat\CU_{(0)}(S^1_s)=(-1)^{f_A}~,\qquad
\widehat\CV_{(0)}(S^1_s)=(-1)^{f_B}~.
\ee
Hence $\widehat\Gamma^{(0)}$ is the quantum symmetry of the residual discrete gauge theories, which is diagonal on the twisted-sector states and permutes the Bethe vacua. Using the characters~\eqref{eq: SO3 characters}, we have $(-1)^{f_A}=\chi_2(\omega(W_s))$ and $(-1)^{f_B}=\chi_4(\omega(W_s))$. 
We may therefore identify $\widehat\Gamma^{(0)}\cong E[2]$ as in~\eqref{Gamma0 E2}, with $\widehat\CU_{(0)}\leftrightarrow\omega_2=\half$ and $\widehat\CV_{(0)}\leftrightarrow\omega_4=\frac\tau2$. We denote by $\widehat\CU^\gamma_{(0)}$ the topological line of $\widehat\Gamma^{(0)}$ associated with $\gamma\in E[2]$,
\be\label{Uhat gamma def}
\widehat\CU^{\omega_2}_{(0)}\equiv\widehat\CU_{(0)}~,\qquad\quad \widehat\CU^{\omega_4}_{(0)}\equiv\widehat\CV_{(0)}~,\qquad\quad \widehat\CU^{\omega_3}_{(0)}\equiv\widehat\CU_{(0)}\widehat\CV_{(0)}~,
\ee
in parallel with the lines $\CU^\gamma_{(0)}$ of $\Gamma^{(0)}$ in the $SU(2)$ theory. Wrapped on the spatial circle, $\widehat\CU^\gamma_{(0)}$ acts on $\ket{\psi}_{W_s}$ by the sign $\chi_\gamma(\omega(W_s))$. On the $SO(3)$ Bethe vacua, this gives
\be\label{Gammahat action}
\widehat\CU^\gamma_{(0)}\ket{\chi_n}=\ket{\chi_{n+\gamma}}~,\qquad\qquad \widehat\CU^\gamma_{(0)}\ket{\omega_a,\pm}=\ket{\omega_a,\pm\chi_\gamma(\omega_a)}~,
\ee
where $\chi_{n+\gamma}\equiv\chi_n\chi_\gamma$ is the character labelled by $\omega_n+\gamma$. Thus $\widehat\Gamma^{(0)}$ acts freely on the four vacua of the $\tflux=1$ sector. The pair $E_a^\vee$ of $\tflux=0$ vacua at $v=\omega_a$ has stabiliser $\{0,\omega_a\}$, and the two other elements exchange $\ket{\omega_a,+}$ and $\ket{\omega_a,-}$. Comparing with~\eqref{Ugamma action ket}, the $S$-duality map~\eqref{eq: allbethevacua SO3} intertwines the actions of $\Gamma^{(0)}$ and $\widehat\Gamma^{(0)}$.

The magnetic topological lines have the same commutators with the fibering operator as their electric counterparts. Away from the insertion point $x\in \Sigma_g$ of $\CF$, the circle bundle $\CM_{g,p}\rightarrow\Sigma_g$ is trivialised, and its degree $p$ is concentrated in the gluing over a small disk around $x$. Moving the line $\widehat\CV_{(0)}(\ell)$ across $x$ changes $\ell$ by a small loop $c_x$ around $x$, and hence the surface $S^1_B\times\ell$ by $S^1_B\times c_x$. In $\CM_{g,p}$, the loop $c_x$ is homologous to $p$ times the fibre $S^1_A$, so the surface changes by $p\,T^2$. By contrast, $S^1_A\times\ell$ changes by $p\,S^1_A\times S^1_A=0$. Hence
\be\label{F Gammahat}
\widehat\CU_{(0)}\,\CF\,\widehat\CU_{(0)}^{-1}=\CF~,\qquad\qquad \widehat\CV_{(0)}\,\CF\,\widehat\CV_{(0)}^{-1}=\widehat\Pi_{(1)}\,\CF~,
\ee
which is the magnetic version of~\eqref{G props}. On the $\tflux=1$ vacua, where $\widehat\Pi_{(1)}=-1$, this fixes $\CF(\ket{\chi_n})=\chi_n(\omega_2)\,\CF(\ket{\chi_1})$, which gives~\eqref{F SO3}. The overall sign is the choice of square root $\mathfrak{F}_1$ in~\eqref{F tilde}.

\medskip
\noindent {\bf The magnetic $(-1)$-form symmetry $\widehat\Gamma^{(-1)}$.} The operator 
\be
\widehat\CX_{(-1)}=(-1)^{\int_{\Sigma_g}w_2(P)}
\ee 
weighs each $SO(3)$ flux through $\Sigma_g$ by its parity. As a result, the background for the magnetic $(-1)$-form symmetry is a discrete 2d $\theta$-angle, corresponding again to a $(-1)$-form symmetry. 
In the $\tflux=0$ sector, this changes the Bethe equation to $\Pi_{SO(3)}(v)=\Pi^\half(u)=-1$, whose solutions are $v=0$ and $v=\pm v_\ast$. At $v=0$ the holonomies preserve the full $SO(3)$, so this solution is discarded. The Weyl orbit $\{v_\ast,-v_\ast\}$ is a single vacuum, with centraliser $SO(2)$ and no residual discrete gauge symmetry. Its handle-gluing operator is therefore
\be\label{H vstar SO3}
\CH\big(\ket{+;\widehat\CX_{(-1)}}\big)=\tfrac14\,\CH\big|_{\rm hard}=4\,e^{2\pi i\tilde\Omega}~,
\ee
by~\eqref{H hard}. In the $\tflux=1$ sector, there is no continuous flux, and $\int_{\Sigma_g}w_2$ is determined by the $\Z_2\times\Z_2$ bundle on $\Sigma_g$. A pair of holonomies $(W,W')$ around two curves that intersect once contributes $0$ or $1$ to $\int_{\Sigma_g} w_2$, according to whether the $SU(2)$ lifts of $W$ and $W'$ commute or anticommute. 
Hence $\widehat\CX_{(-1)}$ turns on the discrete torsion
\be
\epsilon(W,W')=(-1)^{f_A(W)f_B(W')+f_B(W)f_A(W')}=\chi_{\omega(W)}\big(\omega(W')\big)~,
\ee
which is the commutator of the $SU(2)$ lifts of $W$ and $W'$. In terms of $\omega(W),\omega(W')\in E[2]$, it is the Weil pairing on the 2-torsion points of $E_\tau$ --- that is, the intersection form on $H^1(T^2,\Z_2)$. Since this pairing is non-degenerate, the $\Z_2\times\Z_2$ gauge theory with discrete torsion has a single vacuum, from the untwisted sector, with handle-gluing operator $|K|^2/d^2=4$ in terms of the dimension $d=2$ of its unique projective representation~\cite{Dijkgraaf:1989pz}. Hence
\be\label{H torsion SO3}
\CH\big(\ket{-;\widehat\CX_{(-1)}}\big)=4\,e^{2\pi i\tilde\Omega}~.
\ee
The $\widehat\CX_{(-1)}$-twisted $SO(3)$ $A$-model thus has two vacua, $\ket{\pm;\widehat\CX_{(-1)}}$, one in each universe $\widehat\Pi_{(1)}=\pm1$. The $\widehat\Gamma^{(0)}$ lines act trivially on both, since $W_s$ lies in the identity component at $v=\pm v_\ast$, and only the untwisted sector survives the discrete torsion. The counting of $SO(3)$ vacua is therefore given by table~\ref{tab:bethe-counting} again, now with $\varepsilon$ replaced by $(-1)^{\tflux}$ and $\tflux$ replaced by the insertion of $\widehat\CX_{(-1)}$. The map~\eqref{eq: allbethevacua SO3} extends to this sector as
\be\label{Sdual X vacua}
\ket{\pm;\CX_{(-1)}}\;\longleftrightarrow\;\ket{\pm;\widehat\CX_{(-1)}}~,
\ee
and it again preserves the handle-gluing operators, since $\CH(\ket{\pm;\CX_{(-1)}})=4\,e^{2\pi i\tilde\Omega}$ by~\eqref{X blocks}. Note that the hard solution $v_\ast$ reappears here, while it is absent from the counting of vacua in the $SO(3)$ $A$-model. Accordingly, the identities~\eqref{H hard} and~\eqref{F hard} are used on the $SO(3)$ side to evaluate the $\widehat\CX_{(-1)}$-twisted sector, for instance $\CF(\ket{+;\widehat\CX_{(-1)}})^p=\CF_\ast^{\,p}=\mathfrak{F}_1^{\,p}$ for $p$ even.

\subsubsection{Topological surface defect insertions and \texorpdfstring{$S$}{S}-dual correlators}\label{subsec: SO3 correlators}

As in~\eqref{b components}, we denote a magnetic background gauge field by $\widehat B=(\widehat\sflux,\widehat{\bm\delta}_A,\widehat{\bm\delta}_B,\widehat\tflux)$, and the corresponding correlation function of topological defects by
\be\label{ZSO3 Bhat}
Z^{SO(3)}_{T^2\times \Sigma_g}[\widehat B]=\Big\langle \widehat\Pi_{(1)}^{\widehat\sflux}\,\widehat{\bm{\CU}}_{(0)}^{\widehat{\bm{\delta}}_A}\,\widehat{\bm{\CV}}_{(0)}^{\widehat{\bm{\delta}}_B}\,\widehat\CX_{(-1)}^{\widehat\tflux}\Big\rangle^{SO(3)}_{\Sigma_g}~.
\ee
It can be computed in two ways. Intrinsically, we use the vacua above. For $\widehat\tflux=0$, cutting along the curves supporting the lines shows that only the vacua fixed by all the shifts contribute, exactly as for~\eqref{UV blocks}. For $\widehat\tflux=1$, we evaluate the operators~\eqref{Uhat def} directly on the bundles that contribute to each vacuum. At $\ket{+;\widehat\CX_{(-1)}}$, the bundle reduces to the maximal torus, with $v$ constant on $\Sigma_g$, so that $w_2$ has no component on $S^1_{A,B}\times\ell$. Hence the lines act trivially and $\widehat\Pi_{(1)}=1$. In the $\tflux=1$ sector, a flat $\Z_2\times\Z_2$ bundle on $\Sigma_g$ is specified by the two classes $f_A, f_B\in H^1(\Sigma_g,\Z_2)$, with $f_{A,B}(\ell)=\int_{S^1_{A,B}\times\ell}w_2$, and $\int_{\Sigma_g}w_2=f_A\cdot f_B$ is the discrete torsion. Summing over these bundles with the normalisation $1/|K|$ of the discrete gauge theory, the magnetic insertions give a Gauss sum,
\be\label{Xhat Gauss sum}
\frac14\sum_{f_A,f_B}(-1)^{f_A\cdot f_B+\sum_i\widehat\delta_{A,i}f_A(\ell_i)+\sum_i\widehat\delta_{B,i}f_B(\ell_i)}=2^{2g-2}\,(-1)^{\widehat{\bm\delta}_A\cdot\widehat{\bm\delta}_B}~,
\ee
where the sign follows by completing the square. It is the intersection number of the curves that support $\widehat{\bm\CU}_{(0)}^{\widehat{\bm\delta}_A}$ and $\widehat{\bm\CV}_{(0)}^{\widehat{\bm\delta}_B}$. Together with $\widehat\Pi_{(1)}=-1$ and the one-loop determinants, we thus find
\be\label{Xhat correlators}
\Big\langle \widehat\Pi_{(1)}^{\widehat\sflux}\,\widehat{\bm{\CU}}_{(0)}^{\widehat{\bm{\delta}}_A}\,\widehat{\bm{\CV}}_{(0)}^{\widehat{\bm{\delta}}_B}\,\widehat\CX_{(-1)}\Big\rangle^{SO(3)}_{\Sigma_g}=\big(4\,e^{2\pi i\tilde\Omega}\big)^{g-1}\Big[1+(-1)^{\widehat\sflux+\widehat{\bm\delta}_A\cdot\widehat{\bm\delta}_B}\Big]~,
\ee
which vanishes unless $\widehat\sflux=\widehat{\bm\delta}_A\cdot\widehat{\bm\delta}_B$ mod 2, as required by the selection rule. The crossing rule is therefore a consequence of the discrete torsion. In the vacuum $\ket{-;\widehat\CX_{(-1)}}$, a single line acts trivially, but two lines that cross once give a sign. Without $\widehat\CX_{(-1)}$, the same sum gives $2^{4g-2}\,\delta_{\widehat{\bm\delta},0}$, and we recover the contribution $4\,(16\,e^{2\pi i\tilde\Omega})^{g-1}(-1)^{\widehat\sflux}\,\delta_{\widehat{\bm\delta},0}$ of the four vacua $\ket{\chi_n}$, on which $\widehat\Gamma^{(0)}$ acts freely. Alternatively, by the definition~\eqref{Uhat def}, the magnetic background couples as $(-1)^{\int B\cup\widehat B}$ to the electric background $B=w_2(P)$ that is summed over in~\eqref{ZSO3 def}, so that
\be\label{ZSO3 Bhat gauging}
Z^{SO(3)}_{T^2\times \Sigma_g}[\widehat B]=\frac{1}{2^{2g+1}}\sum_{B}(-1)^{\tflux\widehat\sflux+\sflux\widehat\tflux+\bm\delta_A\cdot\widehat{\bm\delta}_B+\bm\delta_B\cdot\widehat{\bm\delta}_A}\;Z_{T^2\times \Sigma_g}[B]~,
\ee
where we used the intersection numbers of the surfaces in~\eqref{2d top ops} and~\eqref{2d top ops hat}. The two computations agree.

\medskip
\noindent {\bf $S$-dual correlators.} $S$-duality maps the electric one-form symmetry of $SU(2)$ to the magnetic one-form symmetry of $SO(3)_+$, and therefore predicts
\be\label{S duality B}
Z^{SO(3)}_{T^2\times \Sigma_g}[\widehat B]=Z_{T^2\times \Sigma_g}[B]\Big|_{B=\widehat B}
\ee
for every background. Intrinsically, this follows from the map of Bethe vacua~\eqref{eq: allbethevacua SO3} and~\eqref{Sdual X vacua}, which preserves the handle-gluing and fibering operators and intertwines the action of the topological operators. By~\eqref{ZSO3 Bhat gauging}, it is also the statement that the $SU(2)$ correlators are invariant under the discrete Fourier transform on $H^2(T^2\times\Sigma_g,\Z_2)$. We can check this directly using~\eqref{Pi1 blocks}, \eqref{UV blocks} and~\eqref{XUV blocks}. The easy blocks are separately invariant: each $\mathfrak{B}_a$ multiplies the indicator function of $\tflux=0$ and of the backgrounds whose shifts all lie in $\{0,\omega_a\}$. The latter form a subgroup $L_a\cong H^1(\Sigma_g,\Z_2)$ of the zero-form backgrounds, which is Lagrangian for the pairing $\bm\delta_A\cdot\widehat{\bm\delta}_B+\bm\delta_B\cdot\widehat{\bm\delta}_A$, so that the Fourier transform maps this indicator function to itself. The hard block appears in two terms:
\be
(-1)^{g-1}\mathfrak{B}_1\Big[\,4\,(-1)^{\sflux}\,\delta_{\tflux,0}\,\delta_{\bm\delta,0}\;+\;2^{3-2g}\,\delta_{\tflux,1}\,\delta_{\sflux,\bm\delta_A\cdot\bm\delta_B}\Big]~,
\ee
from the hard vacua and from the $\tflux=1$ sector, respectively. The Fourier transform mixes the two terms, just as the map~\eqref{eq: allbethevacua SO3} and~\eqref{Sdual X vacua} exchanges the roles of $v_\ast$ and of the $\Z_2\times\Z_2$ gauge theory. 
For the first term, the sum over $\sflux$ gives $\delta_{\widehat\tflux,1}$. For the second, the sum over $(\bm\delta_A,\bm\delta_B)$ is a Gauss sum for the quadratic form $\bm\delta_A\cdot\bm\delta_B$, which gives $2^{2g}(-1)^{\widehat{\bm\delta}_A\cdot\widehat{\bm\delta}_B}$ if $\widehat\tflux=1$ and $2^{4g}\,\delta_{\widehat{\bm\delta},0}$ if $\widehat\tflux=0$. 
Hence, the two terms in the bracket are mapped to:
\bea
& 4\,(-1)^{\sflux}\,\delta_{\tflux,0}\,\delta_{\bm\delta,0} && \longrightarrow\quad 2^{2-2g}\,\delta_{\widehat\tflux,1}~,\\
& 2^{3-2g}\,\delta_{\tflux,1}\,\delta_{\sflux,\bm\delta_A\cdot\bm\delta_B} && \longrightarrow\quad 4\,(-1)^{\widehat\sflux}\,\delta_{\widehat\tflux,0}\,\delta_{\widehat{\bm\delta},0}+2^{2-2g}\,(-1)^{\widehat\sflux+\widehat{\bm\delta}_A\cdot\widehat{\bm\delta}_B}\,\delta_{\widehat\tflux,1}~.
\eea
For $\widehat\tflux=1$, the two contributions are equal if $\widehat\sflux=\widehat{\bm\delta}_A\cdot\widehat{\bm\delta}_B$, and they cancel otherwise, in agreement with the selection rule. Their sum is therefore the same bracket evaluated at $\widehat B$. 
This establishes~\eqref{S duality B} on $T^2\times\Sigma_g$ for all $g$ and all backgrounds. 
We have also verified~\eqref{S duality B} explicitly for all $2^{4g+2}$ backgrounds for $g\leq 5$. 
It is essential here that the $\tflux=1$ term in the bracket carries the same factor $(-1)^{g-1}$ as the contribution of the hard vacua, since the Fourier transform mixes the two. This is the sign fixed by the choice of regularisation discussed above~\eqref{Ztilde blocks}; without it, \eqref{S duality B} fails for all even $g$. 

On $S^1\times\CM_{g,p}$ with topological surface insertions, the same argument applies for $p$ even with $\mathfrak{B}_a\rightarrow\mathfrak{F}_a^{\,p}\mathfrak{B}_a$ and $\mathfrak{B}_1\rightarrow\mathfrak{F}_1^{\,p}\mathfrak{B}_1$, while for $p$ odd only the easy blocks survive on both sides.\footnote{For $p\neq0$, the surface $S^1_B\times\ell$ that supports $\CV_{(0)}(\ell)$ is defined by a lift of $\ell\subset\Sigma_g$ to $\CM_{g,p}$, and two lifts that differ by one unit of the fibre give operators that differ by $\Pi_{(1)}$. This is immaterial for $p$ odd, and in sums over $\sflux$ such as~\eqref{XUV fibered}. For $p$ even, the statement with insertions assumes the same choice of lifts on both sides of the duality. 
Similarly, there is no canonical choice of $\CX_{(-1)}$ for $p\neq 0$, since the circle bundle has no global section: a background with $\tflux=1$ is only defined up to $\sflux\rightarrow\sflux+1$. For $p$ even and with the lifts of the curves $\ell$ fixed, we choose $\CX_{(-1)}$ to be the insertion with $\half\int\mathfrak{P}(B)=0$ mod $2$, so that the selection rule takes the same form~\eqref{selection rule} as for $p=0$, and similarly for $\widehat\CX_{(-1)}$. If we instead define $\sflux$ by the lift of the holonomy along the fibre, $\t U^p=(-1)^{\sflux}$ in the absence of zero-form insertions, the almost-commuting pair~\eqref{thooft flux tU tV} has $\t U^p=(-1)^{p\ov 2}$, and the $\tflux=1$ background that contributes has $\sflux={p\ov 2}$ mod $2$~\cite{Razamat:2013opa}. The two conventions are related by $\sflux\rightarrow\sflux+{p\ov2}\tflux$ and $\widehat\sflux\rightarrow\widehat\sflux+{p\ov2}\widehat\tflux$, which leaves the pairing $\int B\cup\widehat B$ invariant mod $2$.}

\medskip
\noindent {\bf Gauging the magnetic symmetry.} Since the pairing $\int B\cup\widehat B$ is non-degenerate on $H^2(T^2\times\Sigma_g,\Z_2)$, the transform~\eqref{ZSO3 Bhat gauging} squares to one. Gauging the magnetic one-form symmetry of $SO(3)_+$ therefore gives back the $SU(2)$ theory:
\be\label{SU2 from SO3}
Z_{T^2\times \Sigma_g}[B]=\frac{1}{2^{2g+1}}\sum_{\widehat B}(-1)^{\int B\cup\widehat B}\;Z^{SO(3)}_{T^2\times \Sigma_g}[\widehat B]~.
\ee
Together with~\eqref{S duality B}, this says that $S$-duality acts on the $A$-model correlators as the discrete Fourier transform on $H^2(T^2\times\Sigma_g,\Z_2)$. In 2d terms, \eqref{SU2 from SO3} is the computation of subsection~\ref{subsec: SO3 gauging} with the roles of the two theories exchanged. The sum over $\widehat\sflux$ projects onto the universe $\widehat\Pi_{(1)}=1$, that is, onto the $\tflux=0$ sector, and the sum over $\widehat{\bm\delta}_{A,B}$ undoes the residual $\Z_2$ gauge symmetry of the vacua $E_a^\vee$, which gives back the easy $SU(2)$ vacua. The sum over $\widehat\tflux$ adds the $\widehat\CX_{(-1)}$-twisted sector, and the $2^{4g}$ zero-form backgrounds turn its vacuum $\ket{+;\widehat\CX_{(-1)}}$, at $v=\pm v_\ast$, into the four hard vacua of $SU(2)$, with total contribution $2^{2g-1}\langle\widehat\CX_{(-1)}\rangle_{\Sigma_g}=4\,(16\,e^{2\pi i\tilde\Omega})^{g-1}$. Thus the transcendental solution $v_\ast$ is carried by the $(-1)$-form symmetry sector on either side of the duality, just as the $\Z_2\times\Z_2$ gauge theory of the $\tflux=1$ sector arises from the electric $\CX_{(-1)}$-twisted sector in subsection~\ref{subsec: SO3 gauging}.

\subsection*{Acknowledgments}

The authors would like to thank Marco Fazzi, Jaume Gomis and Kuba Krawczyk for useful discussions. 
P.C. and R.I.G. would also like to thank the University of Birmingham for its hospitality during the course of this work.

\medskip
\noindent
The work of P.C. is supported by the Cluster of Excellence PRISMA++ (EXC 2118/2, Project
ID 390831469). R.I.G. acknowledges the support of Perimeter Institute for
Theoretical Physics. Research at Perimeter Institute is
supported in part by the Government of Canada through the
Department of Innovation, Science and Economic Development
Canada and by the Province of Ontario through the Ministry
of Colleges and Universities. R.I.G. acknowledges the support
of a fellowship from ``la Caixa'' Foundation (ID 100010434).
The fellowship code is LCF/BQ/EU23/12010100.
R.I.G. acknowledges the support of the Natural Sciences
and Engineering Research Council of Canada (NSERC),
[CGRS D-611733-2026].
R.I.G. remercie le Conseil de recherches en sciences
naturelles et en g\'enie du Canada (CRSNG) de son soutien,
[CGRS D-611733-2026].

\subsection*{AI use disclosure}
The initial goal of this project was to use surface operators to study the Bethe vacua of the 4d $A$-model --- as we will discuss in~\cite{Cheng:partII}. The project proceeded the old way throughout a full year of fruitful online and in-person meetings, without any use of AI at first. We obtained the key results about isomorphism of Bethe vacua and twisted chiral rings (see~\cite{Cheng:partII}) under $S$-duality before the Rise of the Robots. Starting in August 2026, we then used ChatGPT (Astra 6.3) and Claude (Opus 5.5 and Fable 5.2) extensively to help conduct the research eventually presented in this paper, including to revise and improve our computations. Our original approach to this problem was to compute supersymmetric indices on geometries for which a direct localisation computation is relatively straightforward, such as $S^2\times T^2$, and to investigate numerically the contribution of the hard Bethe vacua to these indices. In particular, while the idea that the elliptic Bethe equations must be approachable algebraically was ours, the use of elementary algebraic geometry to evaluate observables on the Bethe vacua without explicitly solving the Bethe equations, leading in particular to the
chord and pencil lemmas, was suggested by Claude. The physical ideas and conjectures were all first proposed by the authors. We used AI extensively to check our expectations numerically and analytically, as well as to prove \eqref{H hard}--\eqref{H easy} in particular. We also used AI to review the manuscript, create figures, and generally to help edit and improve the exposition. The authors take full responsibility for the scientific content of this work.

%%%%%%%%%%%%%%%%%%%%%%%%%%%%%%%%%%%%%%%%%%%%%%%%%%%%%%%%%%%%%%%%%%%%%%%%%%%%%%%%%%%%
\appendix

\section{Definitions and useful identities for quasi-elliptic functions}

We collect here the definitions and identities for the elliptic and quasi-elliptic special functions used in this work. 

\subsection{Elliptic and quasi-elliptic functions} 
\label{app: elliptic defs}
We take $u\in\C$ to be a coordinate in the complex plane obeying periodic boundary conditions
\be \label{eq: periodicity}
u \sim u + 1 \sim u + \tau ,
\ee
where the modular parameter of the torus $\tau$ lies in the upper half-plane $\mathbb H$:
\be \label{eq: def Etau}
E_\tau\cong\C/\Lambda~,\qquad \Lambda=\Z+\tau\Z~.
\ee
The identifications \eqref{eq: periodicity} apply to both gauge holonomies $u$ defined in \eqref{eq: u def} and flavour holonomies $\nu_j$ in \eqref{eq: nu def}, and arise from large gauge transformations along the $T^2$ on which we compactify the 4d $\CN=1$ theory.

\medskip
\noindent {\bf Elliptic and modular transformations.} A meromorphic function $f(u;\tau)$ is called   elliptic if it is invariant under~\eqref{eq: periodicity}, and quasi-elliptic
if it transforms as
\be\label{eq: def quasielliptic}
f(u+\lambda;\tau)=\varphi_\lambda(u;\tau)\,f(u;\tau)~,
\qquad \lambda\in\{1,\tau\}~,
\ee
where the multipliers $\varphi_\lambda$ obey the cocycle condition.
Physically, the cancellation of gauge anomalies ensures that the
flux operators are elliptic in $u$, while flavour 't Hooft anomalies
give rise to quasi-ellipticity in the flavour holonomies $\nu_j$,
as discussed in section \ref{subsec: anomalies modularity}. We use the fugacities $q\equiv e^{2\pi i\tau}$ and $x\equiv e^{2\pi i u}$ interchangeably with $(u;\tau)$ throughout this work.

\medskip
\noindent
The generators $S,T$ of the modular group $SL(2,\Z)$ of the torus act on a function $f(u;\tau)$ as 
\be \label{eq: def ST}
S[f](u;\tau) \equiv f\Big(\frac u\tau;-\frac1\tau\Big), \qquad T[f](u;\tau) \equiv f(u;\tau+1).
\ee
This $SL(2,\Z)$ is a redundancy in the description of the space-time torus, which should not be confused with the $S$-duality group of 4d $\CN=4$ SYM.

\medskip
\noindent {\bf Half-periods.} We denote the four half-periods by
\be 
\label{eq: half periods}
\omega_1 = 0, \quad \omega_2 = \half, \quad \omega_3 = \frac{1+\tau}{2}, \quad \omega_4 = \frac{\tau}{2},
\ee
which form the two-torsion subgroup of $E_\tau$,
\be 
\label{eq: E2}
E[2]:= \{u\in E_\tau:\;2u=0\}=\{\omega_1,\omega_2,\omega_3,\omega_4\}.
\ee

\medskip
\noindent {\bf The Dedekind eta function.} In terms of the Pochhammer symbol $(x;q)_\infty $, the Dedekind eta function is given by
\be \label{eq: def eta}
\eta(\tau) \equiv q^{\frac{1}{24}}\prod_{k=1}^\infty(1-q^k) = q^{\frac{1}{24}}(q;q)_\infty,
\ee
with modular transformations
\be \label{eq: eta modular}
S[\eta](\tau) = \sqrt{-i\tau}\,\eta(\tau), \qquad T[\eta](\tau) = e^{\frac{\pi i}{12}}\eta(\tau).
\ee

\medskip
\phantomsection\label{app: theta}%
\noindent {\bf Theta functions.} We use two different normalisations of the theta function, related by
\be \label{eq: def theta}
\theta(u;\tau) \equiv e^{\pi i\left(\frac{\tau}{6}-u\right)}\theta_0(u;\tau) = q^{\frac{1}{12}}x^{-\half}\prod_{k=0}^\infty(1-q^kx)(1-q^{k+1}x^{-1}),
\ee
where the \textbf{reduced theta function} is given by
\be \label{eq: def theta0}
\theta_0(u;\tau) \equiv \prod_{k=0}^\infty (1-q^kx)(1-q^{k+1}x^{-1}) = (x;q)_\infty\,(qx^{-1};q)_\infty .
\ee
The theta function $\theta(u)$ transforms under $S,T$ as 
\be \label{eq: theta modular}
S[\theta](u;\tau) = -i\,e^{\frac{\pi i}{\tau} u^2}\,\theta(u;\tau), \qquad T[\theta](u;\tau) = e^{\frac{\pi i}{6}}\theta(u;\tau).
\ee
In addition, $\theta$ is an odd function:
\be \label{eq: theta odd}
\theta(u;\tau) = - \theta (-u; \tau),
\ee
and it is a quasi-elliptic function:
\be \label{eq: theta quasiperiod}
\theta(u+n+m\tau;\tau) = (-1)^{n+m}e^{-2\pi imu-\pi im^2\tau}\,\theta(u;\tau), \qquad \forall\, n,m\in\Z.
\ee
In particular 
\be 
\theta(u+\tau;\tau) = -x^{-1}q^{-\half}\theta(u;\tau).
\ee
The reduced theta function obeys
\be \label{eq: theta0 quasiperiod}
\theta_0(u+n+m\tau;\tau) = (-1)^m x^{-m} q^{-\frac{m(m-1)}{2}}\,\theta_0(u;\tau), \qquad \forall\, n,m\in\Z,
\ee
and $\theta_0(-u;\tau) = -x^{-1}\theta_0(u;\tau)$.

\medskip
\noindent {\bf Zeros and residues.} The theta function $\theta(u)$ is a holomorphic section of a degree-one line bundle over $E_\tau$, with one simple zero at $u=0$. The residues of $1/\theta$ and $1/\theta_0$ at the origin follow from
\be \label{eq: theta prime zero}
\theta'(0;\tau) = -2\pi i\,\eta(\tau)^2, \qquad \theta_0'(0;\tau) = -2\pi i\,(q;q)_\infty^2,
\ee
where the prime denotes the derivative with respect to $u$.

\medskip
\noindent {\bf Jacobi theta functions.} In our conventions, the four Jacobi theta functions read
\bea \label{eq: jacobi theta relations}
\theta_1(u;\tau) &= i\,\eta(\tau)\,\theta(u;\tau),\\
\theta_2(u;\tau) &= i\,\eta(\tau)\,\theta(u+\half;\tau), \\
\theta_3(u;\tau) &= (q;q)_\infty\,\theta_0\big(u+\half+\tfrac{\tau}{2};\tau\big), \\
\theta_4(u;\tau) &= (q;q)_\infty\,\theta_0\big(u+\tfrac{\tau}{2};\tau\big).
\eea
They obey 
\bea\label{eq: theta half-period shifts}
\theta_1(u+\omega_2)&=\theta_2(u)~,\\
\theta_1(u+\omega_3)&=q^{-1/8}e^{-\pi i u}\,\theta_3(u)~,\\
\theta_1(u+\omega_4)&=i\,q^{-1/8}e^{-\pi i u}\,\theta_4(u)~.
\eea
Since $\theta_1$ has only one simple zero at the origin, each $\theta_a$ has a simple zero at the corresponding half-period:
\be
\label{eq: theta zeros}
\theta_a (\omega_a;\tau) = 0, \quad a = 1,\ldots,4.
\ee

\medskip
\noindent {\bf Duplication and addition formulae.} We use the duplication formula
\be \label{eq: theta duplication}
\theta_2(0)\,\theta_3(0)\,\theta_4(0)\,\theta_1(2u) = 2\,\theta_1(u)\,\theta_2(u)\,\theta_3(u)\,\theta_4(u).
\ee
Jacobi's derivative formula is
\be\label{eq: theta1 prime zero}
\theta_1'(0) = \pi\,\theta_2(0)\,\theta_3(0)\,\theta_4(0)
= 2\pi\,\eta(\tau)^3~.
\ee

\medskip
\phantomsection\label{app: elliptic gamma}%
\noindent {\bf The elliptic gamma function.} For $\tau,\sigma\in\mathbb H$, the elliptic gamma function is defined by the convergent product
\be \label{eq: def Gamma e}
\Gamma_e(u;\tau,\sigma) \equiv \Gamma_e(x;p,q) \equiv \prod_{j,k=0}^\infty \frac{1-x^{-1}p^{j+1}q^{k+1}}{1-xp^jq^k},
\ee
where $q=e^{2\pi i\tau}$ and $p=e^{2\pi i\sigma}$. The contribution of a chiral multiplet to the fibering operator involves the specialisation where $\sigma = \tau$:
\be \label{eq: def elliptic gamma}
\Gamma_0(u;\tau) \equiv \Gamma_e(u+\tau;\tau,\tau) = \prod_{n=0}^\infty \frac{(1-x^{-1}q^{n+1})^{n+1}}{(1-xq^{n+1})^{n+1}},
\ee
which satisfies the reflection property
\be \label{eq: elliptic gamma reflection}
\Gamma_0(-u;\tau) = \Gamma_0(u;\tau)^{-1},
\ee
and the difference equations
\be \label{eq: elliptic gamma difference}
\Gamma_0(u-\tau;\tau) = \frac{\Gamma_0(u;\tau)}{\theta_0(u;\tau)}, \qquad \Gamma_0(u+\tau;\tau) = -x^{-1}\,\theta_0(u;\tau)\,\Gamma_0(u;\tau). 
\ee
It is a quasi-elliptic function:
\be \label{eq: elliptic gamma quasiperiod}
\Gamma_0(u+n+m\tau;\tau) = (-x)^{-\frac{m(m+1)}{2}}\, q^{-\frac{1}{6} m(m^2-1)}\,\theta_0(u;\tau)^m\,\Gamma_0(u;\tau), \quad \forall\, n,m\in\Z.
\ee

\subsection{The Weierstrass function and the Weyl quotient}
\label{app: weierstrass p}

The Weierstrass function
\be \label{eq: def wp}
\wp(u;\tau) \equiv \frac1{u^2} + \sum_{\lambda\in\Lambda\setminus\{0\}}\left(\frac1{(u-\lambda)^2}-\frac1{\lambda^2}\right) ,
\ee
is an even elliptic function whose only pole on $E_\tau$ is a double pole at $u=0$. Its Laurent expansion reads
\bea\label{eq: wp laurent}
\wp(u) &= \frac1{u^2} + \frac{g_2}{20}\,u^2 + \frac{g_3}{28}\,u^4 + O(u^6)~,\\
g_2 &= 60\sum_{\lambda\in\Lambda\setminus\{0\}}\frac1{\lambda^4}~, \qquad g_3 = 140\sum_{\lambda\in\Lambda\setminus\{0\}}\frac1{\lambda^6}~.
\eea
In particular, $\wp(u)$ has no constant term at $u=0$. The derivative of the Weierstrass function is given by
\be \label{eq: wp prime}
\wp'(u) = -2\sum_{\lambda\in\Lambda}\frac1{(u-\lambda)^3},
\ee
which is an odd and elliptic function, with a triple pole at $u=0$. It has three simple zeros at the non-zero half-periods $\omega_2,\omega_3,\omega_4$ of \eqref{eq: half periods}. We use the notation
\be \label{eq: ea def}
e_a\equiv\wp(\omega_a), \quad a=1,2,3,4,
\ee
with $e_1=\infty$.

\medskip
\noindent {\bf The Weierstrass cubic.} From the Laurent expansion~\eqref{eq: wp laurent}, we find
\be\label{eq: wp cubic}
\wp'(u)^2 = 4\wp(u)^3 - g_2\,\wp(u) - g_3 = 4\prod_{a=2}^4\big(\wp(u)-e_a\big)~, \qquad \sum_{a=2}^4 e_a = 0~.
\ee
Thus $(X_u,Y_u)=(\wp(u),\wp'(u))$ identifies $E_\tau$ with the cubic
\be
Y_u^2=4X_u^3-g_2X_u-g_3~,
\ee
with $u=0$ mapped to the point at infinity. 

\medskip
\noindent {\bf The Weyl quotient.} On the cubic, the $SU(2)$ Weyl reflection $u\to -u$ acts by $Y_u\to -Y_u$ at fixed $X_u$. Since $\wp$ is even and has degree two, $\wp(u)=\wp(u')$ if and only if $u'=\pm u$ modulo $\Lambda$. Thus the map
\bea 
\wp: E_\tau &\to \C\BP^1 \\
u &\mapsto \wp(u)
\eea
induces the isomorphism $E_\tau/\Z_2\cong\mathbb P^1$ of~\eqref{quotient map u}. It is generically two-to-one since $\wp(u)=\wp(-u)$, except at the four half-periods $\omega_a$ of \eqref{eq: half periods}, where the two preimages coincide. Their images are the four branch values of the map.

\medskip
\noindent {\bf Addition formula.}
The Weierstrass addition formula reads
\be\label{eq: wp addition}
\wp(u+v)=-\wp(u)-\wp(v)+\frac14
\left(\frac{\wp'(u)-\wp'(v)}{\wp(u)-\wp(v)}\right)^2.
\ee

\medskip
\noindent {\bf Relations to the Jacobi theta functions.} The difference $\wp(u)-\wp(v)$ can be written as
\be\label{eq: wp difference}
\wp(u)-\wp(v) = -\theta_1'(0)^2\,\frac{\theta_1(u+v)\,\theta_1(u-v)}{\theta_1(u)^2\,\theta_1(v)^2}~.
\ee
Setting $v=\omega_a$ and using~\eqref{eq: theta half-period shifts}, we obtain
\be\label{eq: wp minus e}
\wp(u) - e_a = \left(\frac{\theta_1'(0)\,\theta_a(u)}{\theta_a(0)\,\theta_1(u)}\right)^2~, \qquad a=2,3,4~,
\ee
with 
\bea\label{eq: e omega}
e_2&=\frac{\pi^2}3\big(\theta_3(0)^4+\theta_4(0)^4\big)~,\\
e_3&=\frac{\pi^2}3\big(\theta_2(0)^4-\theta_4(0)^4\big)~,\\
e_4&=-\frac{\pi^2}3\big(\theta_2(0)^4+\theta_3(0)^4\big)~.
\eea
Dividing~\eqref{eq: wp difference} by $u-v$ and taking $v\to u$, we find
\be\label{eq: wp prime theta}
\wp'(u) = -\theta_1'(0)^3\,\frac{\theta_1(2u)}{\theta_1(u)^4}~.
\ee
Equivalently, by the duplication formula~\eqref{eq: theta duplication},
\be\label{eq: wp prime theta234}
\theta_1(u)^3\,\wp'(u) = -2\,\theta_1'(0)^3\,\frac{\theta_2(u)\theta_3(u)\theta_4(u)}{\theta_2(0)\theta_3(0)\theta_4(0)}~.
\ee

\medskip
\noindent {\bf The Weierstrass zeta function.} We define $\zeta$ by
\be \label{eq: def zeta}
\zeta(u;\tau) \equiv \frac1u + \sum_{\lambda\in\Lambda\setminus\{0\}}\left(\frac1{u-\lambda}+\frac1\lambda+\frac{u}{\lambda^2}\right) , \qquad \zeta'(u) = -\wp(u) .
\ee
It is an odd function with a simple pole at each lattice point, and it is quasi-elliptic. In terms of $\theta_1$, it reads
\be \label{eq: zeta theta}
\zeta(u) = \frac{\theta_1'(u)}{\theta_1(u)} + 2\,\zeta\big(\tfrac12\big)\,u ,
\ee
so that $\zeta$ and $\theta_1'/\theta_1$ only differ by a term linear in $u$. 

\medskip
\noindent {\bf Logarithmic derivative of the elliptic gamma function.}
From the infinite products~\eqref{eq: def theta0}
and~\eqref{eq: def elliptic gamma}, we have
\be
\partial_u\log\Gamma_0(u;\tau)
=-\partial_\tau\log\theta_0(u;\tau)
=-\partial_\tau\log\theta(u;\tau)+\frac{\pi i}{6}.
\ee
Using the heat equation and Jacobi's derivative formula,
\be
4\pi i\,\partial_\tau\theta_1(u;\tau)=\theta_1''(u;\tau),
\qquad
4\pi i\,\partial_\tau\log\eta(\tau)
=\frac{\theta_1'''(0)}{3\theta_1'(0)}
=-2\zeta\big(\tfrac12\big),
\ee
together with~\eqref{eq: zeta theta}, we obtain
\be\label{eq: Gamma0 log derivative}
\partial_u\log\Gamma_0(u;\tau)
=\frac{1}{4\pi i}\left[
\wp(u)-\left(\frac{\theta_1'(u)}{\theta_1(u)}\right)^2
\right]+\frac{\pi i}{6}.
\ee

\addcontentsline{toc}{section}{References}
\bibliography{references} 
\bibliographystyle{JHEP}

\end{document}